\documentclass[manuscript=review]{achemso}
\usepackage[T1]{fontenc}
\usepackage{booktabs, array, amsmath, makecell, threeparttable}
\usepackage{graphicx}
\usepackage[colorlinks,urlcolor=black,linkcolor=black,anchorcolor=black,citecolor=black]{hyperref}

\author{Ruizhi Qiu}
\affiliation{National Key Laboratory of Surface Physics and Chemistry, Mianyang, 621908, China}
\email{qiuruizhi@caep.cn}

\author{Rui Song}
\affiliation{National Key Laboratory of Surface Physics and Chemistry, Mianyang, 621908, China}

\author{Fuzhu Liu}
\affiliation{State Key Laboratory for Mechanical Behavior of Materials, Xi'an Jiaotong University, Xi'an 710049, China}

\author{Jingkun Xu}
\affiliation{Institute of Materials, China Academy of Engineering Physics, Mianyang 621907, China}

\author{Rui Gao}
\affiliation{Institute of Materials, China Academy of Engineering Physics, Mianyang 621907, China}

\author{Hongkuan Yuan}
\affiliation{School of Physical Science and Technology, Southwest University, Chongqing, 400715, China}
\email{yhk10@swu.edu.cn}

\author{Kezhao Liu}
\affiliation{Institute of Materials, China Academy of Engineering Physics, Mianyang 621907, China}
\email{liukezhaonsaf@163.com}

\author{Daqiao Meng}
\affiliation{National Key Laboratory of Surface Physics and Chemistry, Mianyang, 621908, China}
\email{mengdaqiao@caep.cn}

\title{Oxidation and Corrosion of Uranium Nitrides: A Comprehensive Review}

\abbreviations{UN, U2N3, UN2-x, ATF, LWR, TD, TGA, XRD}

\SectionNumbersOn
\begin{document}
\begin{abstract}
The oxidation and corrosion of uranium nitrides directly determine their safety in service, both as advanced nuclear fuels and as protective layers on metallic uranium. This review systematically summarises the oxidation, hydrolysis and hydriding behaviour of uranium nitrides, together with the atomistic simulations that unravel the underlying mechanisms. It covers the mononitride, the sesquinitride and the sub-stoichiometric dinitride, across corrosive media including air or oxygen, steam, liquid water, aqueous solutions and hydrogen, and across sample forms including powders, microspheres, pellets, single crystals, thin films and nitride-modified layers. The final products of the oxidation and hydrolysis of uranium mononitride are determined by the oxygen chemical potential of the medium: high-temperature oxidation in air or oxygen produces triuranium octoxide, releasing nitrogen, whereas reaction in water produces uranium dioxide, releasing ammonia and hydrogen. No consensus has yet been reached on the composition and structure of the intermediate products, which include uranium sesquinitride, uranium trioxide, nitrogen-containing uranium trioxide, nitrogen-containing uranium dioxide and oxygen-containing uranium sesquinitride, mainly because the extent and form of nitrogen retention vary. Oxidation and hydrolysis at room temperature or at low partial pressures very likely stop at these intermediate compounds, yielding a passivated nitride surface. Building on the fine characterisation under vacuum and low partial pressures, a layered structure model of the oxide scale is proposed that extends beyond the classical sandwich model and is composed of these U-N-O ternary compounds. Similar layered structures may likewise develop in the oxidation and hydrolysis of uranium sesquinitride and uranium dinitride owing to nitrogen retention. Hydriding corrosion can be markedly suppressed by a nitride-modified layer, although the underlying mechanism remains to be clarified.

\end{abstract}

\section{Introduction}\label{sec:1}

Uranium nitrides possess excellent physical properties that make them attractive for nuclear engineering applications, serving both as advanced nuclear fuels \cite{Watkins2021,Andersson2023} and as corrosion-resistant nitride-modified layers on metallic uranium surfaces \cite{Liu2018}. As a fuel, uranium mononitride (UN) has a uranium density as high as 13.5 g$\cdot$U/cm$^{3}$ (compared with 9.7 g$\cdot$U/cm$^{3}$ for the prevailing uranium dioxide (UO$_{2}$) fuel), a thermal conductivity of about 16.6 W/(m$\cdot$K) at 300 $^{\circ}$C, about 2.5 times that of UO$_{2}$ (6.5 W/(m$\cdot$K)), and a melting point of about 2847 $^{\circ}$C, comparable to that of UO$_{2}$ \cite{Watkins2021}. These properties make UN a popular candidate material for sodium-cooled fast reactors \cite{Zhang2016}, lead-cooled fast reactors \cite{Andersson2023}, lead-bismuth fast reactors \cite{Troyanov2022}, gas-cooled high-temperature reactors \cite{Luhaib2026}, space reactors \cite{DeCrescente1965} and accident-tolerant fuel (ATF) for light water reactors \cite{Watkins2021}. On the other hand, metallic uranium readily oxidises and corrodes in ambient atmospheres, which causes failure of working components and can even contaminate the environment. Constructing nitride-modified layers on uranium surfaces by ion implantation, plasma nitriding or laser nitriding therefore provides an important route to improving corrosion resistance without compromising nuclear performance \cite{Liu2018}.

Whether uranium nitrides serve as nuclear fuels or as anticorrosion coatings on metallic uranium, their interaction with oxygen- or water-containing media directly determines their service safety and lifetime. As a fuel, UN faces oxidation hazards during fabrication, storage, in-reactor operation and accident conditions, since the volume expansion caused by oxidative corrosion can lead to fuel fragmentation, cladding failure and the release of radioactive species. In particular, the compatibility of the fuel with the light-water-reactor (LWR) coolant, in both its liquid-water and steam forms, has become a key issue in ATF development. UN has been shown to degrade and pulverise readily under simulated LWR off-normal conditions, namely exposure to pressurised water and high-temperature steam, which characterise a cladding breach during normal operation or a loss-of-coolant accident \cite{Watkins2021}. For coating applications, a thorough understanding of how the composition, structure and fabrication process of the nitride layer govern its corrosion behaviour in air, humid air, water vapour and hydrogen atmospheres is the key to designing long-lived protective layers \cite{Liu2018}. In addition, the oxidation of uranium nitrides can be actively exploited. During spent nuclear fuel reprocessing, voloxidation, which is based on oxidation in a gaseous medium such as dry NO$_{x}$-air, almost completely removes $^{3}$H and the radioactive noble gases, and partially removes other radionuclides such as I, Cs and Ru \cite{Kulyukhin2019}. Alternatively, the fuel can be converted directly to a uranyl solution by dissolution in nitric acid without voloxidation, facilitating subsequent separation \cite{Ferris1968}. The choice of the reprocessing route directly affects the recovery of the expensive isotope $^{15}$N \cite{Ustinov2015}.

Research on the oxidation and corrosion of uranium nitrides spans a variety of environments, including the gas phase and the liquid phase. In the gas phase, corrosive media include dry air \cite{Xu2026}, humid air \cite{Zhang2010}, oxidising atmospheres of various oxygen partial pressures and vacuum \cite{Dehadraya1997,Zhong2020}, carbon dioxide \cite{Antill1966}, nitrogen oxides \cite{Kulyukhin2019}, steam \cite{Sooby2022} and hydrogen \cite{Speidel1963,Bin2012}. In the liquid phase, corrosive media include liquid water and high-pressure water \cite{GonzalezFonseca2021}, hydrogen peroxide \cite{Bright2019}, nitric acid and other acid, base and salt solutions \cite{Ferris1968} and neutral salt solutions \cite{Chen2019}. Uranium nitrides also display compositional and structural diversity, encompassing UN, cubic uranium sesquinitride ($\alpha$-U$_{2}$N$_{3}$), hexagonal uranium sesquinitride ($\beta$-U$_{2}$N$_{3}$) and sub-stoichiometric dinitride (UN$_{2-x}$) \cite{Tagawa1974}, and their oxidation behaviour differs markedly depending on composition and structure. Correspondingly, the sample forms employed in studies of uranium nitrides are equally varied, including single crystals \cite{Dell1966}, thin films \cite{Bright2022}, pellets \cite{Johnson2017}, powders \cite{Paljevic1975}, microspheres \cite{Costa2021} and nitride-modified layers on metallic uranium surfaces \cite{Liu2018}, and the significant differences in geometry and specific surface area among these forms strongly influence their oxidation behaviour \cite{Qiu2026}. The diversity of corrosive media, compositions, structures and sample forms, together with the coupling of multiple factors such as reaction temperature, partial pressure, porosity and grain size, renders the oxidation and corrosion mechanisms of uranium nitrides exceptionally complex, and thus a systematic review is urgently needed.

Since Katz and Rabinowitch's classic monograph \emph{The Chemistry of Uranium} first treated the chemistry of uranium and its nitrides systematically \cite{Katz1951}, the field of uranium nitrides has accumulated a number of reviews. Allbutt and Dell summarised uranium nitride/phosphide/ sulfide fuels from a chemical perspective, covering crystal chemistry, preparation and processing, thermodynamic stability and stoichiometry, solid solutions, oxidation and hydrolysis, compatibility with metals and radiation-chemistry effects \cite{Allbutt1967}. Matthews compiled a database of the irradiation performance of nitride fuels \cite{Matthews1993}. Streit and Ingold reviewed the progress made at the Paul Scherrer Institute on nitride fabrication processes \cite{Streit2005}. Ekberg et al. discussed the production and recycling potential of nitride fuels within Generation IV reactor systems \cite{Ekberg2018}. For nitride-modified layers on metallic uranium surfaces, Liu et al. reviewed the relationship between the nitriding process, the composition/structure of the nitride layer and its corrosion resistance \cite{Liu2018}. Watkins et al. focused on mitigating the oxidation of UN fuel under cladding-failure conditions in water-cooled reactors through alloying and composite architectures \cite{Watkins2021}. Overall, these reviews either emphasise fuel fabrication or focus on specific applications, and none provides a systematic account of the oxidation and corrosion mechanisms of uranium nitrides across corrosive media and sample forms.

Compared with the existing reviews, this review makes four distinctive contributions. First, with oxidation and corrosion as the central theme, it covers the full range of corrosive media, sample phases and forms. Second, it summarises the oxidation and corrosion behaviour from the perspectives of kinetics, morphology and product analysis, and attempts to develop mechanistic insights comparable to those represented by the sandwich structure model (UN/U$_2$N$_3$/UO$_2$). Third, it systematically compiles quantitative data accumulated over more than six decades, tabulating the oxidation/hydrolysis onset temperatures and activation energies for different compounds, sample forms and corrosive media. Fourth, atomistic simulations, such as the interaction of the nitrides with oxygen, water and hydrogen, are also brought into the discussion as mechanistic support.

The remainder of this paper is organised as follows. Section~\ref{sec:2} introduces the phases, sample forms and corrosive media of uranium nitrides, together with the relevant experimental techniques. Section~\ref{sec:3} discusses oxidation in the gas phase, covering oxidation in air and oxygen, at low oxygen partial pressure and in vacuum, in humid air, and in carbon dioxide and nitrogen oxides. Section~\ref{sec:4} discusses hydrolysis in steam. Section~\ref{sec:5} discusses corrosion in liquid water and aqueous solutions. Section~\ref{sec:6} discusses corrosion in hydrogen atmospheres. Section~\ref{sec:7} outlines theoretical and computational studies. Section~\ref{sec:8} gives a summary and outlook.

\section{Uranium Nitrides and Corrosive Media}\label{sec:2}

\subsection{Phases of Uranium Nitrides}\label{sec:2.1}

\begin{figure}[t!]
\centering
\includegraphics[width=0.85\textwidth,height=0.6\textheight,keepaspectratio]{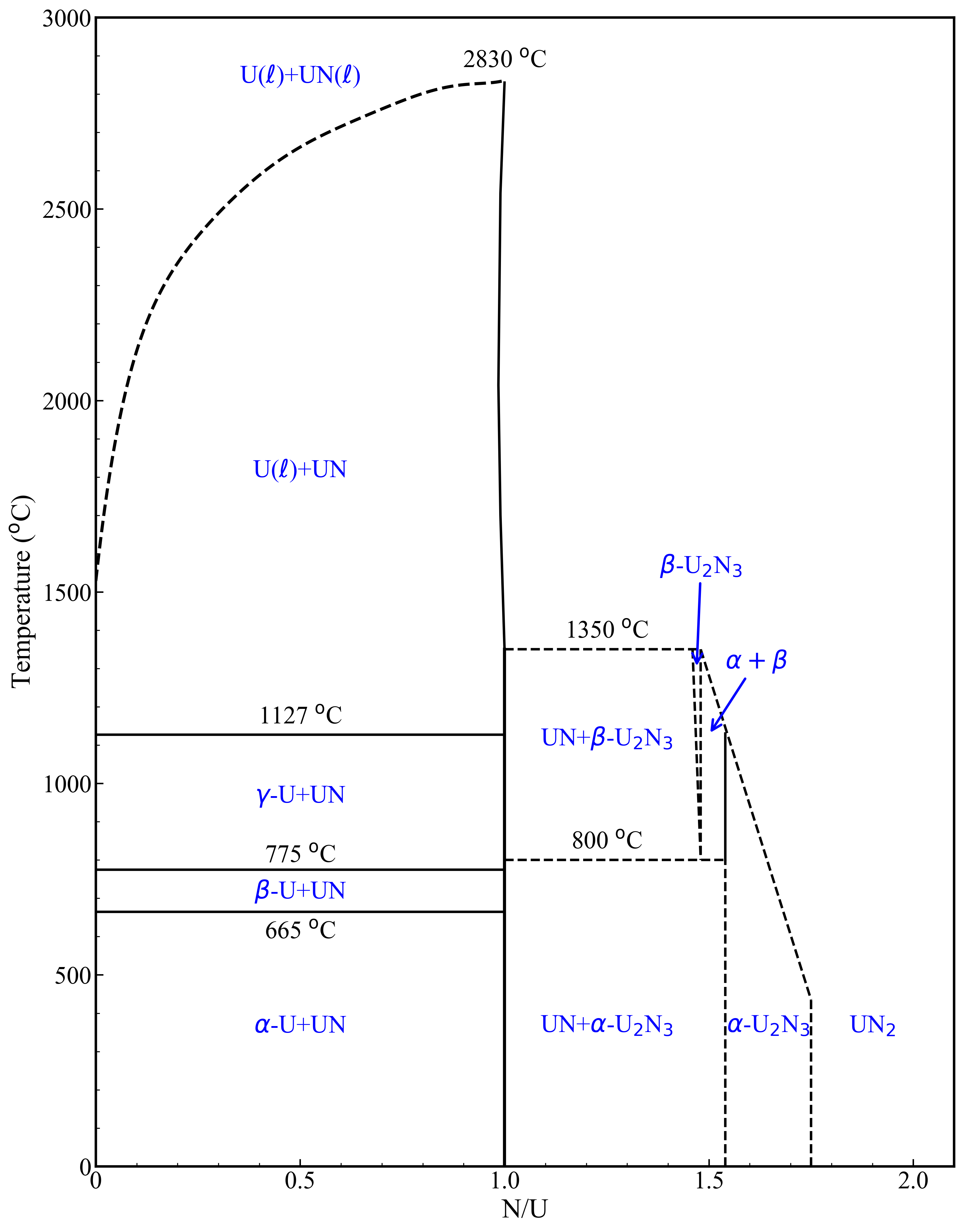}
\caption{Uranium-nitrogen binary phase diagram, redrawn after Tagawa \cite{Tagawa1974}.}\label{fig:1}
\end{figure}

Research on uranium nitrides dates back to the nineteenth century. In 1896, the Nobel laureate in chemistry H. Moissan first reported that metallic uranium combines with free nitrogen at about 1000 $^{\circ}$C to form a yellow nitride \cite{Moissan1896}. In the following decades, however, the stoichiometry and phase constitution of uranium nitrides remained uncertain \cite{Katz1951}. Early studies disagreed on the number of nitrides in the system and on the composition ranges of the individual phases, and the N/U ratios of the products obtained under different preparation conditions also differed substantially. The phase diagram of the uranium-nitrogen system was progressively clarified only after the advent of nuclear fuel research. Bugl and Bauer determined the decomposition behaviour and melting point of UN under controlled nitrogen pressure, established its equilibrium with liquid uranium and produced the first phase diagram of the system \cite{Bugl1964}. Benz et al. established several further phase equilibria and made important updates to the diagram \cite{Benz1966,Benz1970}. Laugier \cite{Laugier1968}, Scarbrough \cite{Scarbrough1968} and Sasa et al. \cite{Sasa1970} refined the phase-boundary and phase-transition data. Tagawa, building on earlier work, proposed a complete equilibrium phase diagram and systematically assessed the thermodynamic properties of the individual phases \cite{Tagawa1974}. Silva et al. later presented an updated diagram in the course of studying the decomposition sequence and kinetics of uranium nitrides \cite{Silva2009}, and Grenthe et al. systematically summarised the thermodynamic and structural data of the system in a monograph on actinide chemistry \cite{Grenthe2011}. Fig.~\ref{fig:1} shows the phase diagram adopted in this review, which is a redrawn version of the diagram of Tagawa \cite{Tagawa1974}.

\begin{figure}[t!]
\centering
\includegraphics[width=0.95\textwidth,height=0.6\textheight,keepaspectratio]{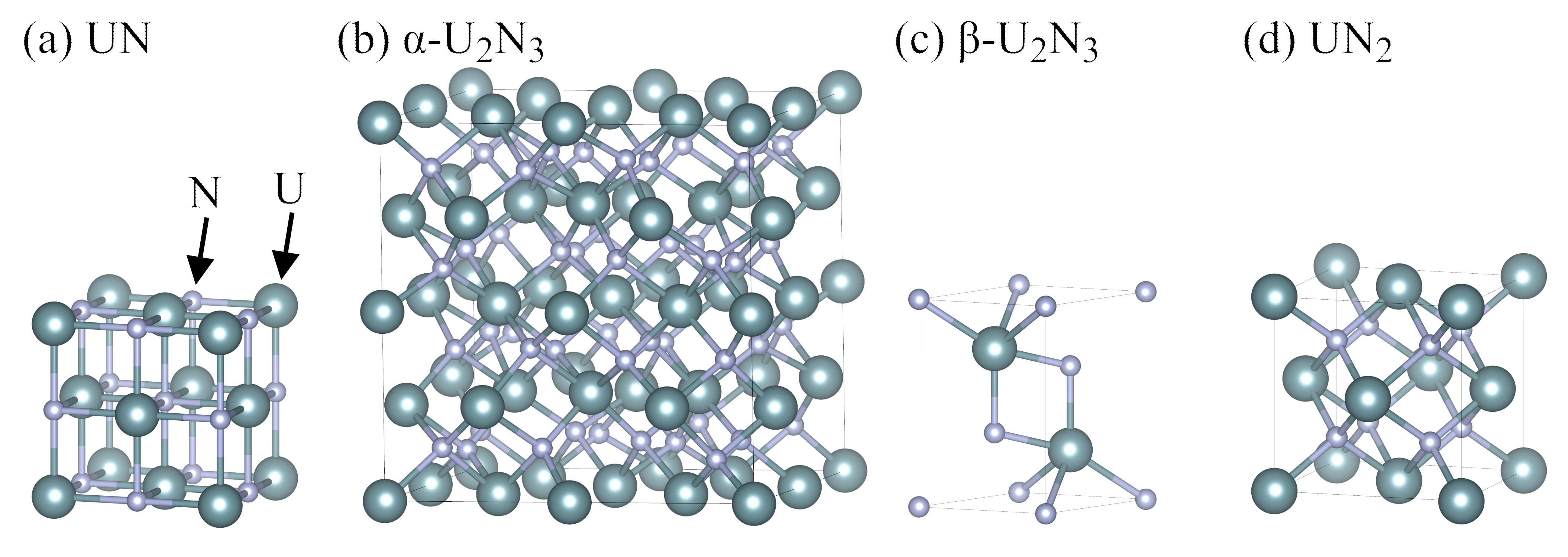}
\caption{Crystal structures of the four uranium nitrides: (a) UN with the NaCl-type structure, (b) $\alpha$-U$_{2}$N$_{3}$ with the Mn$_{2}$O$_{3}$-type structure, (c) $\beta$-U$_{2}$N$_{3}$ with the La$_{2}$O$_{3}$-type structure and (d) UN$_{2-x}$ with the CaF$_{2}$-type structure.}\label{fig:2}
\end{figure}

The phase diagram in Fig.~\ref{fig:1} shows that the system contains four phases, namely the mononitride UN, the cubic sesquinitride $\alpha$-U$_{2}$N$_{3}$, the hexagonal sesquinitride $\beta$-U$_{2}$N$_{3}$ and the sub-stoichiometric dinitride UN$_{2-x}$, whose crystal structures are displayed in Fig.~\ref{fig:2}. First, the mononitride UN remains stable from room temperature up to its melting point \cite{Bugl1964}. Second, the cubic and hexagonal sesquinitrides are not polymorphs of the same compound, although by convention they are still denoted $\alpha$-U$_{2}$N$_{3}$ and $\beta$-U$_{2}$N$_{3}$. The $\alpha$ phase has a very wide composition range from UN$_{1.54}$ to UN$_{1.75}$ and should strictly be written $\alpha$-U$_{2}$N$_{3+x}$, whereas the $\beta$ phase lies in the hypostoichiometric region from UN$_{1.45}$ to UN$_{1.49}$ and should strictly be written $\beta$-U$_{2}$N$_{3-x}$. The transition from the $\alpha$ phase to the $\beta$ phase occurs above 1073 K. The $\beta$ phase can be obtained either by heat treatment of the $\alpha$ phase \cite{Masaki1975a} or by the high-temperature reaction of UN with nitrogen gas, and it remains stable down to room temperature and even to liquid-helium temperature \cite{Matsui1982}. Third, the dinitride phase appears when the N/U ratio exceeds 1.75, although a stoichiometric dinitride has not yet been obtained, the highest reported N/U ratio being only about 1.90 \cite{Berthold1969}, so that the phase should strictly be written UN$_{2-x}$.

The structural parameters of the four uranium nitrides are given as follows.

\begin{itemize}
\item UN adopts the NaCl-type structure in space group $Fm\bar{3}m$ (No. 225), with U occupying the $4a$ (0, 0, 0) site and N the $4b$ ($\frac{1}{2}$, $\frac{1}{2}$, $\frac{1}{2}$) site. After correcting for the effects of carbon and oxygen impurities, its experimental lattice constant at room temperature is $a = 4.8883$ \AA \cite{Muromura1979}.
\item $\alpha$-U$_{2}$N$_{3}$ adopts the Mn$_{2}$O$_{3}$-type bixbyite structure in space group $Ia\bar{3}$ (No. 206), in which U$_{\rm I}$ occupies the $8b$ ($\frac{1}{4}$, $\frac{1}{4}$, $\frac{1}{4}$) site, U$_{\rm II}$ the $24d$ ($u$, 0, $\frac{1}{4}$) site, N the $48e$ ($x$, $y$, $z$) site and the excess nitrogen atoms the $16c$ ($v$, $v$, $v$) site. According to the room-temperature X-ray and neutron diffraction characterisation of UN$_{1.55 \pm 0.02}$ \cite{Tobisch1967}, $a = 10.682 \pm 0.005$ \AA, with internal parameters $u = -0.018 \pm 0.002$, $x = 0.383 \pm 0.001$, $y = 0.145 \pm 0.001$, $z = 0.381 \pm 0.004$ and $v = 0.117 \pm 0.013$.
\item $\beta$-U$_{2}$N$_{3}$ adopts the La$_{2}$O$_{3}$-type structure in space group $P\bar{3}m1$ (No. 164), with U occupying the $2d$ ($\frac{1}{3}$, $\frac{2}{3}$, $u$) site and N the $1a$ (0, 0, 0) and $2d$ ($\frac{1}{3}$, $\frac{2}{3}$, $v$) sites. According to the room-temperature X-ray and neutron diffraction characterisation \cite{Masaki1975a}, $a = 3.700 \pm 0.002$ \AA and $c = 5.825 \pm 0.03$ \AA, with internal coordinates $u = 0.250$ and $v = 0.641$.
\item UN$_{2-x}$ adopts the CaF$_{2}$-type fluorite structure in space group $Fm\bar{3}m$ (No. 225), with U occupying the $4a$ (0, 0, 0) site and N the $8c$ ($\frac{1}{4}$, $\frac{1}{4}$, $\frac{1}{4}$) site. Its lattice constant decreases as the N/U ratio increases. The value estimated by Tagawa through extrapolation is about 5.210 \AA \cite{Tagawa1974}.
\end{itemize}

As concerns this review, UN is the central subject of oxidation and corrosion research, followed by $\alpha$-U$_{2}$N$_{3}$, which is both a key intermediate in the synthesis of UN and a key intermediate phase in the oxidation and hydrolysis of UN. The sub-stoichiometric dinitride UN$_{2-x}$ is commonly found in surface nitride-modified layers and thin films. $\beta$-U$_{2}$N$_{3}$ is only occasionally mentioned as a minor reaction product, so that for brevity, unless otherwise stated, U$_{2}$N$_{3}$ refers to $\alpha$-U$_{2}$N$_{3}$ in what follows.

Uranium nitrides also display many unusual physical properties of fundamental interest. At low temperatures, both UN and $\alpha$-U$_{2}$N$_{3}$ exhibit antiferromagnetic ordering \cite{Curry1965,Troc1975}. Neutron diffraction shows that UN is a type-I antiferromagnet whose uranium atomic moment is only about 0.75 $\mu_{\rm B}$ \cite{Curry1965}, far below its effective magnetic moment of 2.66 $\mu_{\rm B}$ \cite{Doorn1977}. The N\'eel temperature of $\alpha$-U$_{2}$N$_{3+x}$ decreases with increasing nitrogen content, from about 94 K for UN$_{1.55}$ to about 8 K for UN$_{1.80}$ \cite{Troc1975}. In contrast, $\beta$-U$_{2}$N$_{3}$ exhibits ferromagnetic ordering \cite{Matsui1982}. Most strikingly, UN lies close to the critical point of the Hill criterion for the localisation-itinerancy transition of the 5f electrons, combining a very small ordered moment with a large effective moment, a behaviour that has yet to receive a satisfactory theoretical explanation \cite{Li2025}. Recent first-principles studies further show that the magnetic state of the UN(100) surface affects the onset of corrosion \cite{Sikorski2021}, suggesting that magnetism and electronic structure may indirectly influence the surface reactivity of UN. Fundamental research on uranium nitrides is therefore also of some engineering relevance.

\subsection{Sample Forms of Uranium Nitrides}\label{sec:2.2}

\begin{figure}[t!]
\centering
\includegraphics[width=0.85\textwidth,height=0.75\textheight,keepaspectratio]{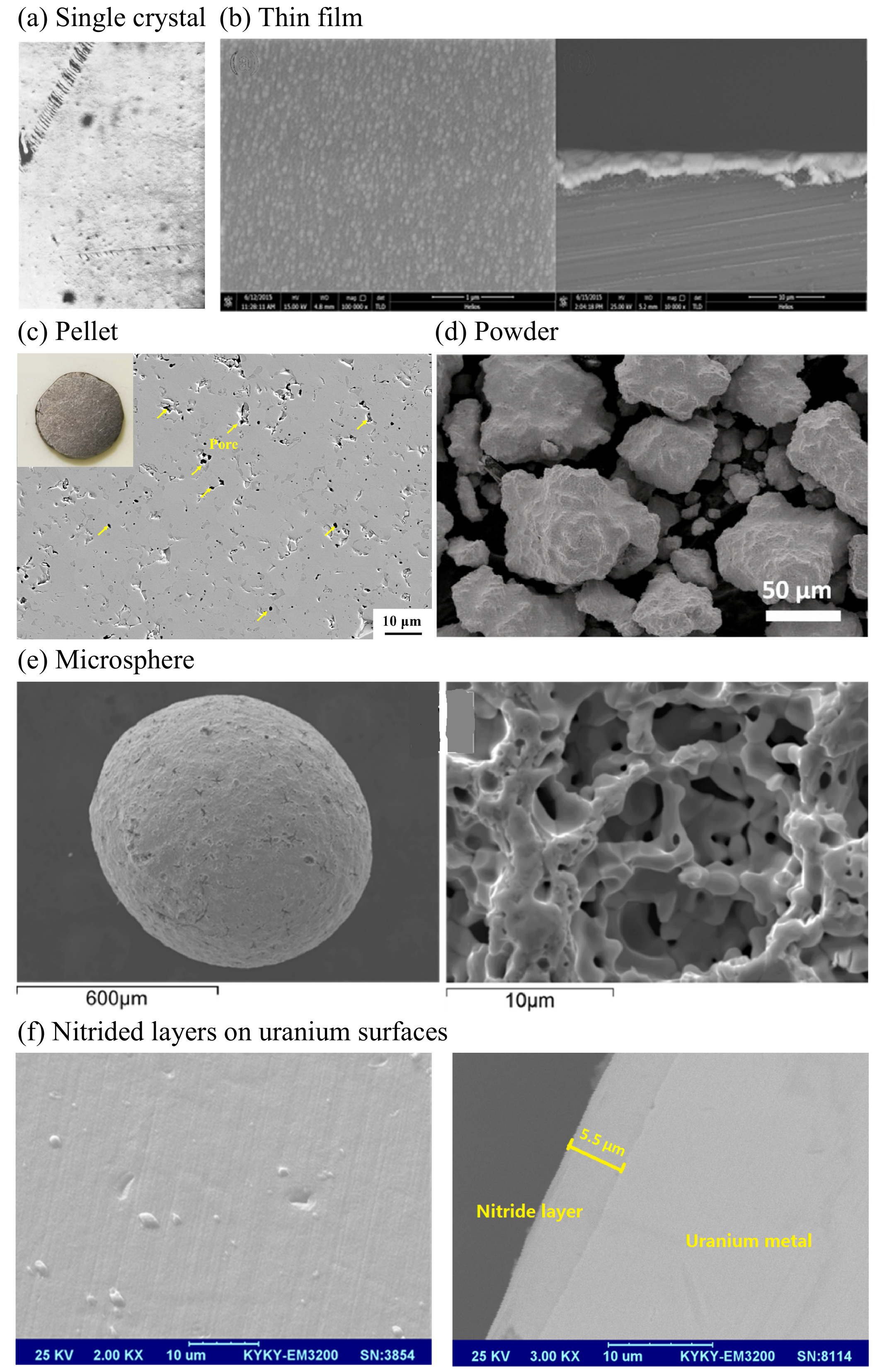}
\caption{Six typical sample forms of uranium nitrides: (a) optical micrograph of a UN single crystal \cite{Dell1966}, (b) surface and cross-sectional SEM images of a thin film \cite{Lu2016}, (c) photograph and SEM image of a pellet \cite{Xu2026}, (d) SEM image of a powder \cite{Yang2021}, (e) SEM image of a microsphere \cite{Costa2021}, and (f) surface and cross-sectional SEM images of a nitride-modified layer \cite{Long2015}.}\label{fig:3}
\end{figure}

The sample forms of uranium nitrides can be grouped into six kinds, namely single crystals, thin films, pellets, powders, microspheres and nitride-modified layers. The surface and/or cross-sectional morphologies of these sample forms are illustrated in Fig.~\ref{fig:3}. The differences among these forms in size, porosity, grain size, specific surface area and surface state directly determine their oxidation/corrosion behaviour, and also dictate their respective applications. Single crystals and thin films serve mechanistic investigations, pellets, powders and microspheres are tied to fuel engineering, and nitride-modified layers target the corrosion protection of metallic uranium.

Single crystals were first prepared by arc melting at the Battelle Memorial Institute \cite{Keller1961b}, and the samples used in many subsequent physical-property studies \cite{Curry1965} and oxidation studies \cite{Dell1966,Sole1968} came from that institute. To the best of our knowledge, no single crystals of the other uranium nitride phases, U$_{2}$N$_{3}$ or UN$_{2-x}$, have been reported in the literature. Although UN single crystals can also be grown by other methods, such as the Bridgman method \cite{Ito2001}, oxidation studies on crystals grown in this way have not yet been reported. Single crystals contain very few impurities and have well-defined orientations, which makes them ideal objects for mechanistic studies. Their oxidation studies therefore focus on face-dependent oxidation and epitaxial orientation relationships \cite{Dell1966,Dell1967}.

Thin films are deposited by reactive direct-current sputtering \cite{Black2001}, hollow-cathode sputtering \cite{Long2016} or magnetron sputtering \cite{Lu2016,Bright2022}, with metallic uranium as the target. Deposition takes place in a mixed Ar + N$_{2}$ atmosphere, on substrates such as Si and Nb/Al$_{2}$O$_{3}$ and at various substrate temperatures. Depending on the nitrogen partial pressure, polycrystalline or epitaxial films of UN, U$_{2}$N$_{3}$ or UN$_{2-x}$ can be obtained. In some cases the nitrogen content appears to be continuously adjustable below N/U = 1, but the film is in fact a two-phase mixture of U and UN \cite{Lu2016,Luo2018}. Compared with single crystals, thin films are mostly polycrystalline, with grains that often show a preferred orientation rather than a single orientation, and even epitaxial films carry an orientation texture imposed by the substrate constraint. Differences in crystal-plane orientation directly influence their oxidation behaviour. Such films are prepared in controlled atmospheres, contain few impurities and have low roughness, which makes them convenient for surface-sensitive characterisation. They are the samples of choice for studying initial oxidation and surface oxidation behaviour and for constructing idealised models of UN surfaces.

Pellets are high-density compacts prepared by cold pressing and sintering \cite{McLaren1965}, spark plasma sintering (SPS) \cite{Johnson2017}, dynamic compaction \cite{Osawa1969} and other methods. They are representative of the true in-service form of nuclear fuel and are the focus of oxidation and corrosion research. Related studies concentrate on how density, porosity and grain size influence oxidation and on the tuning of the fabrication process. The density and porosity of pellets can be controlled through the sintering temperature, pressure and time, thereby directly altering their oxidation onset temperature and rate \cite{Johnson2017,Costa2021}. Some references \cite{Mishchenko2021a,Yang2021,WidgeonPaisner2026} use the term compact for such samples, but here they are uniformly referred to as pellets. In addition, UN-based composites \cite{Lopes2017,Watkins2019,Costa2021,Mishchenko2021a,Yang2022,Turner2022,Xu2026,Yan2026} can improve the oxidation resistance, although composite effects are not the topic of this review. In Sections 3-5 we therefore cite only the control data of the pure UN samples from these works and exclude the rest from the discussion.

For the synthesis of powders, Katz and Rabinowitch listed nine methods \cite{Katz1951}, and Taylor and McMurtry reduced these to three \cite{Taylor1961}. Of these, hydriding-dehydriding-nitriding and carbothermic-reduction-nitriding became the mainstream, the former giving a low carbon-impurity content and the latter being compatible with the established UO$_{2}$ fuel process and economically attractive. Powders are usually obtained initially as U$_{2}$N$_{3}$ and are converted to UN powder by heat treatment in vacuum or an inert atmosphere. Powder particles are of micrometre to sub-micrometre size, with a large specific surface area and high activity. They were the main object of early kinetic studies \cite{Dell1966,Ohmichi1968,Paljevic1975} and have recently attracted renewed attention \cite{SalataBarnett2023}.

Microspheres are prepared by sol-gel processing combined with carbothermic reduction and nitriding, and have a porous structure. They can be used to fabricate tri-structural isotropic (TRISO) advanced fuels, and can also be cold-pressed and sintered into fuel pellets \cite{RamaRao1991,Dehadraya1997,Costa2021,GonzalezFonseca2020}. Being porous, with cracks on the surface and a low actual density, microspheres are also a common focus of both early and recent kinetic studies.

Modified layers are thin layers of UN, U$_{2}$N$_{3}$ or UN$_{2-x}$, of the order of a micrometre in thickness, formed on metallic uranium surfaces by ion implantation \cite{Arkush2002,Long2010}, glow or radio-frequency plasma nitriding \cite{Raveh1996,Liu2013}, pulsed laser nitriding \cite{Zhang2010}, fast-atom-beam bombardment \cite{Allen1988} and other methods. Combining a graded transition-layer structure with good adhesion to the substrate, they are the main object of research on corrosion-protective coatings. Corrosion studies on these layers usually focus on low temperatures and are often extended to water-vapour- or hydrogen-containing environments.

\subsection{Corrosive Media}\label{sec:2.3}

The corrosive media can be divided into the following four categories.

The first category comprises gas-phase environments, and the related studies are discussed in Section~\ref{sec:3}. The main oxidising atmospheres studied are air, synthetic air or oxygen at close to 1 atm. These atmospheres are distinguished from humid air by a relative humidity (RH) not exceeding 60\% and an oxygen partial pressure above 20 kPa. Dry air and synthetic air are closest to storage and accident conditions, whereas oxygen generally reacts faster than air because it lacks the shielding effect of nitrogen. Such studies essentially cover all sample forms except thin films, at temperatures up to 1173 K \cite{Goncharov2022}, with non-isothermal and isothermal studies described in Sections~\ref{sec:3.1} and~\ref{sec:3.2}, respectively. The next oxidising atmosphere of interest is oxygen at low partial pressure, or residual oxygen and residual water under vacuum, with sample forms covering powders \cite{McLaren1965,Javed1972}, pellets \cite{Osawa1969}, single crystals \cite{Sole1968}, thin films \cite{Lu2016} and nitride-modified layers \cite{Zhong2020}, as described in Section~\ref{sec:3.3}. Here the oxidation reaction is greatly slowed and intermediate products are more readily discerned, with studies on powders and thin films usually conducted at room temperature, while powders and pellets also involve oxygen solution and decomposition behaviour at high temperature and low oxygen partial pressure. The next oxidising atmosphere of interest is humid air, which involves the coupled action of oxygen and water, with nitride-modified layers as the main sample form, as discussed in Section~\ref{sec:3.4}. The final oxidising atmospheres of interest are carbon dioxide \cite{Antill1966} and nitrogen oxides \cite{Kulyukhin2019}, with pellets as the main sample form, as discussed in Section~\ref{sec:3.5}.

The second category comprises steam environments, and the related studies are discussed in Section~\ref{sec:4}. Water vapour and superheated steam correspond to the late-accident conditions of LWR coolant and are the most studied media in research on the hydrolysis of uranium nitrides, with temperatures typically as high as 1473 K \cite{Sooby2022}. It should be noted that water vapour is generally not introduced alone in experiments, but is carried and diluted by a carrier gas. Water vapour at atmospheric pressure condenses very easily in the tubing and its partial pressure is difficult to control directly, so argon, helium or nitrogen is usually used as the carrier gas, passed through a temperature-controlled water bubbler or fed into the reaction zone in a controlled flow-rate ratio. Steam-hydrolysis studies are organised by sample form, covering powders in Section~\ref{sec:4.1}, microspheres in Section~\ref{sec:4.2}, pellets in Section~\ref{sec:4.3}, single crystals in Section~\ref{sec:4.4} and surface nitride-modified layers in Section~\ref{sec:4.5}. Powders and single crystals were the main objects of early studies, microsphere studies provide a particle-level view of hydrolysis, pellets, as the true in-service form of fuel, have been studied most extensively and are further divided into non-isothermal and isothermal hydrolysis in Sections~\ref{sec:4.3.1} and~\ref{sec:4.3.2}, and surface nitride-modified layers are studied for their low-temperature protectiveness.

The third category comprises liquid-water and aqueous-solution environments, and the related studies are discussed in Section~\ref{sec:5}. Liquid water and high-pressure water come closest to the fuel-coolant contact scenario after in-reactor cladding failure. Studies of these environments cover temperatures up to about 573 K and pressures as high as 8.5 MPa \cite{GonzalezFonseca2021}. Powders, pellets and single crystals can all serve as the object of study \cite{Dell1967,GonzalezFonseca2021}, as described in Section~\ref{sec:5.1}. Nitric acid and other acid, base and salt solutions correspond to wet reprocessing of spent fuel and the action of acid or base reagents, typically at about 298--363 K, with powders or pellets as the usual object \cite{Ferris1968,BradleySears1970}, as discussed in Section~\ref{sec:5.2}. The water-radiolysis product hydrogen peroxide (H$_{2}$O$_{2}$) is used at room temperature to simulate radiolytic oxidation, mostly with thin-film or powder samples \cite{Bright2019,ElJamal2023}, as discussed in Section~\ref{sec:5.3}. Neutral salt solutions are used at room temperature for corrosion studies of nitride-modified layers \cite{Zhong2020,Chen2019}, as discussed in Section~\ref{sec:5.4}.

The fourth category comprises hydrogen environments, and the related studies are discussed in Section~\ref{sec:6}. Corrosion in hydrogen atmospheres involves two levels. The first is the hydrogen solubility and compatibility of UN fuel itself, mainly for pellets \cite{Keller1961}, as described in Section~\ref{sec:6.1}. The second is the ability of nitride-modified layers on metallic uranium surfaces to protect against hydriding corrosion in hydrogen atmospheres, which is the core assessment indicator for nitride layers as anticorrosion coatings \cite{Ayral1992,Raveh1996,Bin2012}, as discussed in Section~\ref{sec:6.2}.

\subsection{Experimental Techniques}\label{sec:2.4}

Research on the oxidation and corrosion of materials centres mainly on the reaction rate and on the morphological changes before and after reaction, the former being kinetics and the latter morphology. To understand the behaviour of kinetics and morphology more deeply, the underlying microscopic mechanisms must also be investigated, which requires analysing the composition, electronic structure, atomic structure and microstructure of the final and intermediate products. The following three subsections therefore introduce the experimental techniques for kinetics, morphology and product analysis.

\subsubsection{Kinetics}\label{sec:2.4.1}

Kinetics describes how a reaction progresses with time, and can in principle be followed by measuring the consumption of uranium nitrides, the consumption of the corrosive medium, or the accumulation of corrosion products.

Thermogravimetric analysis (TGA) is the most commonly used technique for studying the macroscopic kinetics of gas-phase oxidation and steam hydrolysis of uranium nitrides. The sample is usually placed in an inert crucible and heated according to a temperature programme or held at constant temperature in a controlled atmosphere, while the mass change is recorded in real time. A weight-gain curve is thus obtained, as exemplified in Fig.~\ref{fig:4}. From such a curve, the oxidation or hydrolysis onset temperature and the reaction progress are derived, and the reaction products can even be inferred from the weight-gain ratio \cite{Dell1966,Paljevic1975,Johnson2017,Costa2021,Xu2026}. The onset temperature may be defined at the moment of a detectable reaction \cite{RamaRao1991}, at a weight gain of 1\% \cite{SalataBarnett2023}, at 5\% of the total weight gain \cite{Xu2026}, or at the turning point of the heat-flow curve obtained from a subsequent differential thermal analysis \cite{Yang2021}. TGA usually operates in an open flowing atmosphere at atmospheric pressure and cannot be applied directly to liquid-phase environments.

Differential scanning calorimetry (DSC) supplements the macroscopic kinetics with exothermic information, and can identify ignition or rapid reaction from strong exothermic peaks and determine the reaction stages. The exothermic curve is exemplified in Fig.~\ref{fig:4}. Differential thermal analysis (DTA) measures the temperature change of the sample and is semi-quantitative or qualitative relative to DSC. The two techniques are usually coupled with TGA to form the more powerful kinetic techniques TGA-DSC \cite{Kulyukhin2019} and TGA-DTA \cite{Yang2021}. In addition, mass spectrometry (MS) and gas chromatography (GC) of the gaseous reaction products can be coupled to form hyphenated techniques such as TGA-DSC-MS \cite{Goncharov2022} and TGA-GC \cite{Dehadraya1997}.

In cases where in situ measurement is not possible, such as corrosion in liquid-phase environments, the macroscopic kinetics can be obtained by discontinuous gravimetry. The sample is taken out and weighed after being exposed to the corrosive medium for a certain time, and the mass change is accumulated point by point \cite{McLaren1965,Speidel1963,Shibasaki2026}, or the surface corrosion products are removed to measure the mass loss \cite{Newkirk1959,Speidel1963}. An autoclave can also provide a sealed high-pressure environment with pressures up to tens of MPa \cite{GonzalezFonseca2021}. Although gravimetry, being an ex situ measurement, has a larger error than TGA, it can reproduce the real conditions of high-temperature, high-pressure liquid water in the reactor and reveal the macroscopic morphology of the products, i.e., fragmentation or pulverisation.

Reflectance spectroscopy monitors the evolution of the thickness of an oxide layer on a thin film through the reflection interference of ultraviolet-visible light or X-rays at the surface and interface of the film, thereby allowing the macroscopic oxidation kinetics to be constructed \cite{Li2018,Bright2019}. Ultraviolet-visible reflectance spectroscopy determines the oxide-layer thickness from the extrema of the optical interference, as exemplified in Fig.~\ref{fig:11}(c), with a measurement range of the order of 30--300 nm \cite{Li2018}. X-ray reflectometry (XRR) models the scattering-length density and yields the thickness of each layer and even the interfacial roughness, with sub-nanometre precision \cite{Bright2019,Bright2022}, as exemplified in Fig.~\ref{fig:29}.

For gas-phase corrosive media, the macroscopic reaction kinetics can be derived from the change in the number of moles of gas. Sieverts' method, also known as the constant-volume manometric method, follows the progress of gas-solid reactions by measuring the change in gas pressure in a sealed constant-volume system, and can be used to study hydrogen dissolution \cite{Keller1961} and the adsorption and oxidation kinetics of oxygen \cite{Dell1966,Ikawa1970,Paljevic1975}. Sieverts' method is particularly suited to low pressures and trace amounts of gas.

For liquid-phase corrosive media, the macroscopic reaction kinetics can also be constructed from periodic sampling of the suspension combined with chemical analysis. For example, ultraviolet-visible spectrophotometry (UV-Vis) based on the Arsenazo III method can measure the evolution curve of hexavalent uranium ions (U(VI)) in solution, as exemplified in Fig.~\ref{fig:27}, and UV-Vis based on the Ghormley triiodide method can measure the consumption curve of H$_{2}$O$_{2}$ in solution \cite{ElJamal2023}. Furthermore, in neutral chloride solutions, electrochemical tests use the corrosion potential to reflect the thermodynamic corrosion tendency and convert the corrosion current density into a corrosion rate via Faraday's law, thereby reflecting the corrosion kinetics \cite{Zhong2020,Chen2019}.

In addition to macroscopic kinetics, microscopic kinetics can be constructed by combining in situ or intermittent microscopic characterisation of the solid products, described in Section~\ref{sec:2.4.3}, such as in situ X-ray diffraction \cite{Zhang2018,Yaw2025}, in situ neutron diffraction \cite{Liu2023,Stansby2024} and in situ Raman spectroscopy \cite{Yaw2025}.

\subsubsection{Morphology}\label{sec:2.4.2}

Morphology, which describes the external appearance and mesoscopic-scale structure of the sample before and after reaction, can be recorded by direct observation or imaging and can reveal the failure mode of oxidation and corrosion.

Visual observation combined with photographs records the macroscopic morphology of the sample by direct observation or optical imaging, reflecting its fragmentation, pulverisation and colour changes \cite{Newkirk1959,Speidel1963,Dell1966,Xu2026,Shibasaki2026}. This constitutes the first-hand evidence for judging the macroscopic failure mode. Visual observation was a common means of studying the solution corrosion of uranium nitrides in early studies and has recently been presented through photographs, as exemplified in Fig.~\ref{fig:10}. It reflects only the macroscopic morphology qualitatively, cannot provide quantitative data or reveal the microstructure, and depends on the observer's subjective judgement.

Optical microscopy (OM) uses visible light reflected from the sample surface or cross-section to image grains, grain boundaries, etching and phase distribution \cite{McLaren1965,Dell1966,Osawa1969,Lopes2017}. OM is often used together with cross-sectional polishing for metallographic observation, as illustrated in Fig.~\ref{fig:3}(a), and is an important intermediate means connecting macroscopic morphology and microstructure. However, its resolution is limited by the wavelength of visible light to about several hundred nanometres.

Scanning electron microscopy (SEM) scans the sample with a focused electron beam and collects secondary electrons and backscattered electrons to form images. Secondary electrons reflect the surface and cross-sectional morphology, pores and cracks, whereas backscattered electrons reflect compositional contrast, as exemplified in Figs.~\ref{fig:8} and~\ref{fig:21} \cite{Costa2021,Mishchenko2021a}. Modern SEM can achieve sub-nanometre resolution and is often coupled with energy-dispersive X-ray spectroscopy (EDS), also called EDX, to obtain elemental distributions. Backscattered electrons can also be used for electron backscatter diffraction (EBSD) to analyse grain orientations, presented as inverse pole figures or pole figures. Focused ion beam (FIB) milling can be combined with SEM to prepare cross-sections in situ. Environmental or heated SEM can observe oxidation and corrosion processes in situ. SEM is therefore the most powerful technique for morphological characterisation.

\begin{figure}[t!]
\centering
\includegraphics[width=0.85\textwidth,height=0.6\textheight,keepaspectratio]{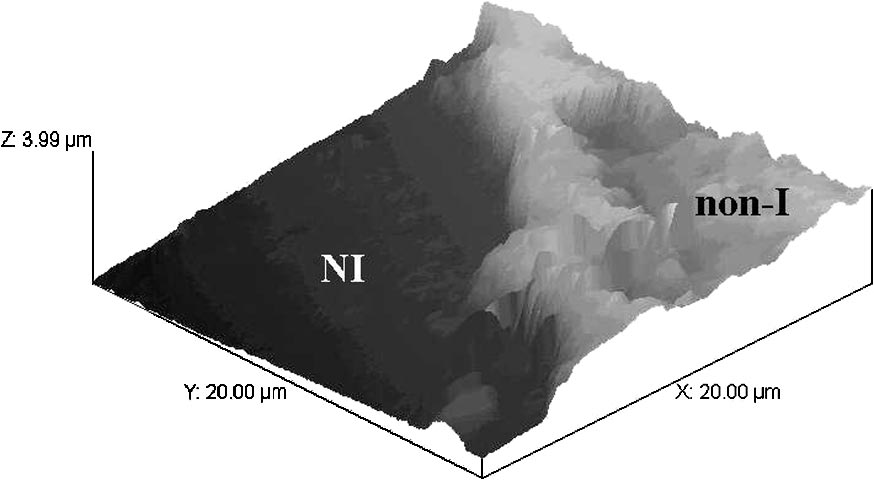}
\caption{AFM morphology of the interface between the N$_2^+$-ion-implanted (NI) and non-implanted (non-I) regions on a uranium surface after 5 years of storage in air, showing a height difference of about 1.5 $\mu$m between the two regions \cite{Arkush2000}.}\label{fig:16}
\end{figure}

Atomic force microscopy (AFM) scans the sample surface with a probe and, through the interaction between the probe and the surface, yields nanometre-scale surface morphology and roughness. It can be used to observe the evolution of the surface morphology of oxide layers \cite{Arkush2000}, as exemplified in Fig.~\ref{fig:16}.

In addition, XRR, through the reflection interference of X-rays at the surface and interface of thin films, yields the interfacial roughness in addition to the oxide-layer thickness \cite{Bright2019,Bright2022}.

\subsubsection{Product Analysis}\label{sec:2.4.3}

For gaseous products, the analytical techniques that have been applied include gas-phase MS, GC, ammonia titration and infrared spectroscopy. Gas-phase MS, which converts molecules into charged ions and separates them by mass-to-charge ratio, is an important means for the online analysis of gaseous reaction products. It can identify and quantify products such as N$_{2}$, O$_{2}$, H$_{2}$, NH$_{3}$, NO and NO$_{2}$, and is used to discern the reaction steps and the release behaviour of nitrogen and oxygen \cite{Dell1966,Dell1967,Osawa1969,Jolkkonen2017,GonzalezFonseca2021,Goncharov2022}. GC, which separates the components on the basis of their different migration speeds in a chromatographic column and then detects them, is also used to quantify the gaseous composition of reaction products, and is particularly suited to distinguishing products such as N$_{2}$, H$_{2}$ and NH$_{3}$ \cite{Ferris1968,Sugihara1969,Osawa1969,BradleySears1970,Dehadraya1997}. Both techniques can be coupled with TGA. Ammonia titration, based on the basicity of NH$_{3}$, absorbs the NH$_{3}$ evolved during hydrolysis into water and then titrates it with hydrochloric acid, and is used to quantify gaseous NH$_{3}$, the principal nitrogen-containing product \cite{Dell1967,Sugihara1969}. Infrared spectroscopy, based on the characteristic absorption bands of different molecules, identifies and quantifies gaseous nitrogen oxides, such as N$_{2}$O, NO and NO$_{2}$ \cite{Kulyukhin2015,Kulyukhin2019,Kulyukhin2019a}.

For liquid-phase products and reactants, UV-Vis, based on the Lambert-Beer law, quantifies uranium and peroxide in the liquid phase through the absorbance at characteristic wavelengths. The Arsenazo III complex with U(VI) is measured at 653 nm to determine dissolved uranium, and the Ghormley triiodide signal is measured at 360 nm to determine H$_{2}$O$_{2}$, both being used to track the dissolution kinetics \cite{ElJamal2023}. The absorption of UO$_{2}$$^{2+}$ at 414 nm can also be measured directly to quantify dissolved uranium \cite{Kulyukhin2019}. Inductively coupled plasma mass spectrometry (ICP-MS) can likewise quantify uranium and thorium dissolved in the liquid phase \cite{GonzalezFonseca2021}. Chemical titration is usually combined with chromatography to quantify the nitrogen-containing species in the liquid phase. Ammonium, NH$_{4}$$^{+}$, is titrated with acid after distillation. Nitrite, NO$_{2}$$^{-}$, is back-titrated by cerimetry. Nitrate, NO$_{3}$$^{-}$, and acidity are titrated by acid-base titration. These liquid-phase determinations complement the gaseous nitrogen species, N$_{2}$, NO, N$_{2}$O and NO$_{2}$, quantified by GC, thereby closing the mass balance of nitrogen in the reaction \cite{Ferris1968,BradleySears1970}.

For solid products, the analytical and characterisation techniques are numerous and varied, and the characterisation of corrosion products makes combined use of techniques spanning the mesoscopic, atomic and electronic scales.

At the mesoscopic scale, in addition to imaging, SEM coupled with EDS can provide the elemental composition and spatial distribution at micrometre-to-nanometre scales, and is used to determine the elemental composition of oxidation products and the compositional gradient across sections, as exemplified in Fig.~\ref{fig:28} \cite{Lopes2017,Costa2021,Mishchenko2021a,GonzalezFonseca2021,Ye2025,Uhlemann2026,Xu2026}.

At the atomic scale, transmission electron microscopy (TEM), which images and diffracts an electron beam transmitted through a thin sample, can directly resolve local atomic-scale structure, phases, orientation relationships and interfaces. High-resolution TEM (HRTEM) and high-angle annular dark-field scanning TEM (HAADF-STEM) provide imaging of the atomic arrangement, electron diffraction (ED) and selected-area electron diffraction (SAED) give the crystal orientation and phase, and electron energy loss spectroscopy (EELS) gives the local composition and chemical state \cite{Sole1968,Long2018,Bright2022,Chang2026}. The HRTEM/EELS and HAADF-STEM/EELS images are exemplified in Figs.~\ref{fig:15} and~\ref{fig:26}, respectively. X-ray diffraction (XRD), which uses the Bragg diffraction of X-rays on the crystal lattice, identifies phases and lattice constants and yields the bulk, statistically averaged crystal structure. XRD is the most commonly used technique for characterising solid products \cite{Dell1966,Wang2016a}. Besides conventional powder XRD, layer-by-layer XRD on polished single-crystal surfaces can resolve the phase distribution of the epitaxial sandwich structure \cite{Dell1966}, grazing-incidence XRD (GIXRD) can characterise the outermost surface phase \cite{Ayral1992,Chang2026}, and in situ high-temperature XRD \cite{Zhang2018,Qin2019} and synchrotron XRD \cite{Goncharov2022,Bright2022}, as illustrated in Fig.~\ref{fig:17}, are used to track the phase evolution during oxidation. X-ray absorption spectroscopy (XAS) is divided into X-ray absorption near-edge structure (XANES) and extended X-ray absorption fine structure (EXAFS). XANES gives the oxidation state and chemical-bonding information of the elements \cite{Uhlemann2026}, whereas EXAFS measures the oscillations on the high-energy side of the absorption edge and probes the local atomic coordination and bond lengths around a specific element \cite{Goncharov2022}. Neutron diffraction, which uses the diffraction of a neutron beam, is sensitive to light elements, N, O and H, and highly penetrating. Neutron diffraction can track phase transitions, thermal expansion and the progress of steam oxidation in situ at high temperature, yielding quantitative bulk phase analysis, as exemplified in Fig.~\ref{fig:23} \cite{Liu2023,Stansby2024}.

At the electronic scale, Auger electron spectroscopy (AES) detects the Auger electrons emitted after the ionisation of atomic inner shells and gives the surface elemental composition. Combined with Ar$^{+}$ sputtering, AES can obtain the depth distribution of surface elements, giving the depth profile \cite{Arkush2000,Lu2016,Long2018,Zhong2020}. X-ray photoelectron spectroscopy (XPS) measures the kinetic energy of photoelectrons excited by X-rays, determines the chemical state and valence state of the elements, and gives chemical-bonding information \cite{Allen1988,Liu2013a,Long2018,Xu2026}. Raman spectroscopy measures the inelastic scattering of light and can identify surface species from their characteristic peaks, such as U$_{4}$O$_{9}$, UO$_{2+x}$ and $\beta$-U$_{2}$N$_{3}$ \cite{Luo2020,Yaw2025}. In addition, chemical analysis, such as a modified Dumas method, can quantify the residual nitrogen in solid products, complementing the nitrogen-containing phases identified by XRD and the gaseous NH$_{3}$ quantification, to close the mass balance of nitrogen in the reaction \cite{Dell1967}.

\subsection{Summary}\label{sec:2.5}

This section has reviewed the phases of uranium nitrides described in Section~\ref{sec:2.1}, the sample forms in Section~\ref{sec:2.2}, the corrosive media in Section~\ref{sec:2.3} and the experimental techniques in Section~\ref{sec:2.4}. These together constitute the framework for understanding Sections~\ref{sec:3} to~\ref{sec:6}. Sections~\ref{sec:3} to~\ref{sec:6} are organised by corrosive medium, following the division described in Section~\ref{sec:2.3}. Within each section, the paragraphs generally first distinguish the uranium nitride phases, UN, U$_{2}$N$_{3}$ and UN$_{2-x}$, following Section~\ref{sec:2.1}, and then proceed according to the results obtained with the experimental techniques of Section~\ref{sec:2.4}, presenting first the kinetics and then the morphology and product analysis.

\section{Oxidation in the Gas Phase}\label{sec:3}

Oxidation of uranium nitrides in oxygen-containing gas phases is among the most fundamental and most thoroughly studied reactions in their chemical behaviour, spanning the entire life cycle from room-temperature storage, fabrication and processing, and in-reactor operation to accidents and reprocessing. Research on gas-phase oxidation started as early as the 1960s. Moreau and Philippot first measured the isothermal oxidation kinetics of high-density sintered UN pellets in oxygen \cite{Moreau1961,Moreau1963}. This section discusses the gas-phase oxidation of uranium nitrides according to the atmosphere. Sections~\ref{sec:3.1} and~\ref{sec:3.2} cover non-isothermal and isothermal oxidation in air or oxygen, respectively. Section~\ref{sec:3.3} covers oxidation at low oxygen partial pressure and in vacuum. Section~\ref{sec:3.4} covers oxidation in humid air. Section~\ref{sec:3.5} covers carbon dioxide and nitrogen oxides.

\subsection{Non-isothermal Oxidation in Air or Oxygen}\label{sec:3.1}

Non-isothermal oxidation is usually carried out at a constant heating rate, and the weight-gain curve yields the oxidation onset temperature and the temperature of maximum reaction rate, which serve as common measures for assessing the oxidation resistance of uranium nitrides and for comparing different sample forms and preparation routes. These studies focus mainly on the UN compound, and only one concerned U$_{2}$N$_{3}$ microspheres \cite{RamaRao1990}. Non-isothermal oxidation studies mainly address bulk samples such as powders, microspheres, pellets and single crystals, and do not involve surface nitride-modified layers or thin films. The discussion below proceeds in turn through powders, microspheres, pellets and single crystals.

\subsubsection{Powders}\label{sec:3.1.1}

Techniques used to study the non-isothermal oxidation of UN powders include TGA-DSC-MS, the Sieverts method, XRD, chemical analysis, in situ XRD, in situ Raman spectroscopy and EXAFS \cite{Paljevic1975,Goncharov2022,SalataBarnett2023,Yaw2025,Uhlemann2026}.

\begin{figure}[t!]
\centering
\includegraphics[width=0.85\textwidth,height=0.45\textheight,keepaspectratio]{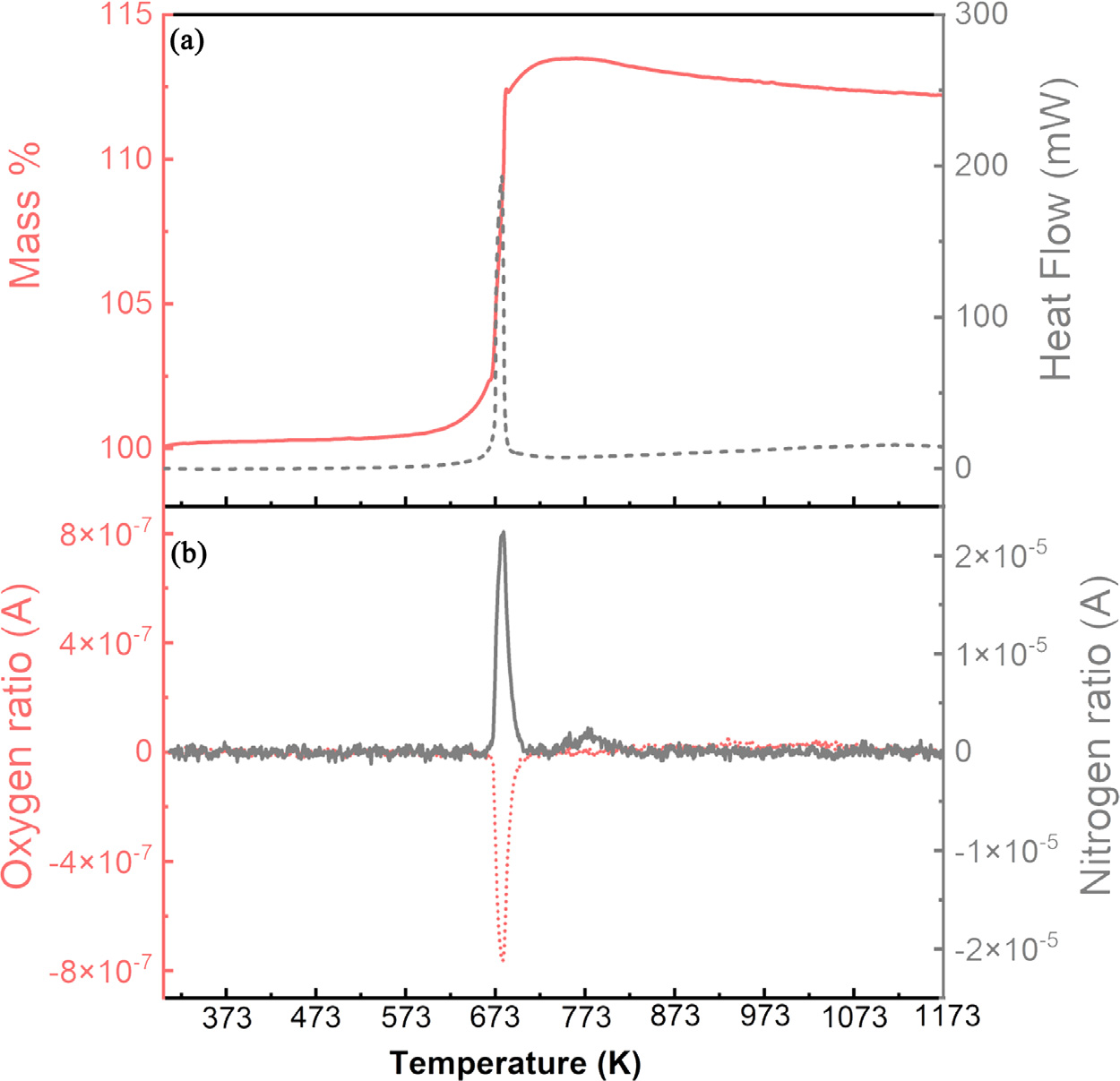}
\caption{TGA-DSC-MS curves for the oxidation of UN powder in synthetic air: (a) TGA weight-gain curve (red solid line) and DSC exothermic curve (grey dashed line), and (b) mass-spectrometric signals for N$_{2}$ (grey solid line) and O$_{2}$ (red dashed line) \cite{Goncharov2022}.}\label{fig:4}
\end{figure}

In terms of macroscopic kinetics, the typical TGA-DSC-MS curves \cite{Goncharov2022} are shown in Fig.~\ref{fig:4}. The weight-gain curve is sigmoidal, increasing slowly at first, then rising sharply and finally levelling off. The exothermic curve shows that oxidation is a multi-step exothermic process with intense heat release during the intermediate oxidation stage, and the MS curves show that O$_2$ is consumed in large quantities, with N$_{2}$ as the main gaseous product. From the weight-gain curve in Fig.~\ref{fig:4}, combined with the criterion of rapid bulk oxidation, an onset temperature of about 662 K is derived, and the main intense oxidation stage lies between 662 and 687 K, which corresponds to the strong DSC exothermic peak and to the N$_{2}$ release and O$_2$ consumption signals in the MS data. It should be noted that the theoretical weight gains for complete oxidation of UN to UO$_{3}$ and to U$_{3}$O$_{8}$ are 13.5\% and 11.4\%, respectively. The mass change shows that the oxidation proceeds through several intermediate steps, for example the formation of a nitrogen-containing UO$_{3}$ intermediate phase, and ultimately produces U$_3$O$_8$. The overall reaction can be written as:

\begin{equation}\label{for:1}
\mathrm{UN} + \tfrac{4}{3}\mathrm{O}_2 \rightarrow \tfrac{1}{3}\mathrm{U}_3\mathrm{O}_8 + \tfrac{1}{2}\mathrm{N}_2 \tag{1}
\end{equation}

In other TGA studies \cite{Paljevic1975,SalataBarnett2023,Uhlemann2026}, the weight-gain curves are likewise sigmoidal, although the oxidation onset temperature differs from one experiment to another. In air or synthetic air the onset temperature ranges from about 520 to 662 K \cite{Goncharov2022,SalataBarnett2023,Uhlemann2026}, whereas in pure oxygen it is about 523 K \cite{Paljevic1975}. The onset temperature is governed mainly by the specific surface area of the powder. This is especially evident in the studies of powder ignition discussed below. It is observed that fine-grained UN after denitriding self-ignites at room temperature and can be rendered non-self-igniting only by high-temperature annealing to coarsen the grains \cite{Paljevic1975}, whereas it is also found that whether the powder sample had been stored in air, in a glove box or in isolation had no significant effect on the onset temperature or the oxidation kinetics \cite{SalataBarnett2023}. The oxygen-uptake curves measured by the Sieverts method \cite{Paljevic1975} agree qualitatively with those obtained by MS, both showing stepwise oxygen uptake.

Regarding morphology, UN powders undergo slight agglomeration after oxidation in air \cite{SalataBarnett2023}. Microscopic morphological evidence is limited, and SEM/EDS characterisation comes mainly from room-temperature oxidation studies described in Section~\ref{sec:3.2.2}.

Concerning products, the final gaseous product is N$_2$, that is, nitrogen is released almost entirely as N$_2$. Although trace amounts of NO and NO$_2$ accompany it, they are negligible when quantifying the stoichiometry of the intermediate phases, so Eq.~\eqref{for:1} remains valid. As for the solid products, the final solid products of these studies all contain U$_{3}$O$_{8}$. Among them, synchrotron XRD and EXAFS confirmed that the product is a mixture of $\alpha$-U$_{3}$O$_{8}$ and $\beta$-U$_{3}$O$_{8}$ \cite{Goncharov2022}.

\begin{figure}[t!]
\centering
\includegraphics[width=0.85\textwidth,height=0.6\textheight,keepaspectratio]{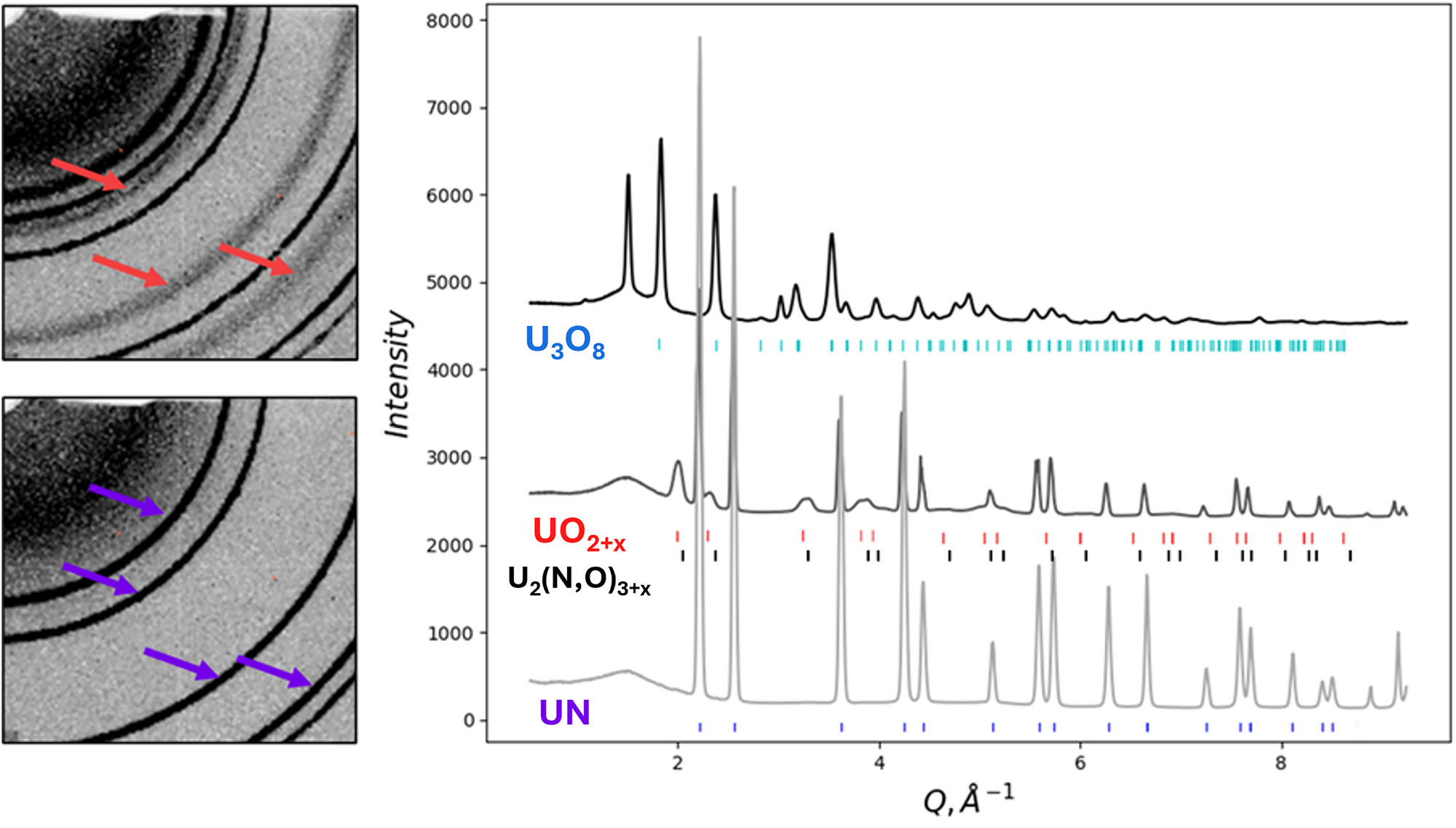}
\caption{In situ high-temperature XRD of UN powder: 2D diffraction patterns (left, purple arrows mark UN reflections and red arrows mark the gradually growing UO$_{2+x}$ reflections) and the corresponding 1D diffractograms (right). UO$_{3}$ was not detected throughout the heating \cite{Yaw2025}.}\label{fig:5}
\end{figure}

The identification of the intermediate phases is comparatively controversial. On the one hand, the intermediate phases can be inferred from the TGA curve: combining TGA-DSC-MS data, Goncharov inferred intermediate products that include UO$_3$-0.18N, UO$_3$-0.33N, UO$_2$ and U$_2$N$_3$ \cite{Goncharov2022}, whereas Uhlemann et al. inferred UO$_3$ as the intermediate phase but without U$_2$N$_3$ \cite{Uhlemann2026}. On the other hand, the intermediate phases can also be characterised by intermittent XRD, which identified U$_{2}$N$_{3}$, UO$_{2}$ and $\alpha$-UO$_{3}$ \cite{Paljevic1975}, whereas in situ XRD and in situ Raman spectroscopy identified UO$_{2+x}$, $\alpha$-U$_{2}$(N,O)$_{3+x}$ and a surface phase $\beta$-U$_{2}$N$_{3}$, as illustrated in Fig.~\ref{fig:5} \cite{Yaw2025}. The results from in situ XRD and in situ Raman are likely to be more reliable. However, in situ neutron diffraction, which could distinguish light atoms such as N and O, has not yet been applied to this system. Clarifying the true phases, composition ranges and formation and decomposition conditions of these intermediate phases is the key to accurately reconstructing the oxidation pathway of UN, and is one of the priority directions for future research.

\begin{figure}[t!]
\centering
\includegraphics[width=0.95\textwidth,height=0.6\textheight,keepaspectratio]{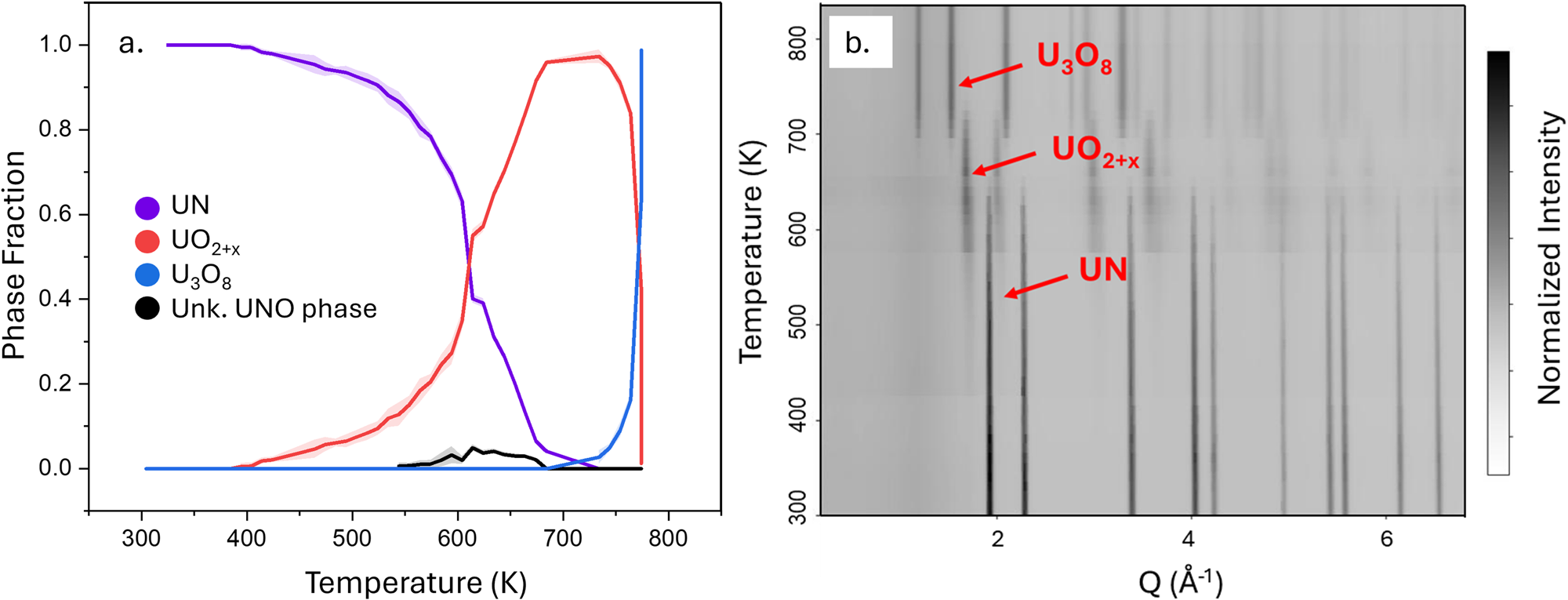}
\caption{(a) Evolution of the phase fractions of the various phases with temperature and (b) the diffraction patterns of the main phases during the non-isothermal oxidation of UN powder \cite{Yaw2025}.}\label{fig:6}
\end{figure}

Beyond the macroscopic kinetics, in situ XRD \cite{Yaw2025} also provides microscopic kinetic information. Fig.~\ref{fig:6} shows the evolution of the various phases with temperature. During oxidation, UN decreases slowly at first, then drops sharply, and finally falls to zero, mirroring the sigmoidal weight-gain curve described above. UN is first oxidised to UO$_{2+x}$ and then to $\alpha$-U$_3$O$_8$. The appearance of UO$_{2+x}$ is accompanied by the emergence of a ternary U-N-O compound, which was identified as U$_{2}$(N,O)$_{3+x}$. Moreover, the onset temperature of the microscopic kinetics is determined to be 473 K, i.e. the temperature at which UO$_{2+x}$ appears, which is lower than the bulk-oxidation onset temperature of 520 to 662 K defined by TGA.

Table~\ref{tab:1} summarises the key results of these powder studies.

\begin{table}[b!]
\centering
\caption{Summary of non-isothermal oxidation studies of UN powders in air or oxygen}\label{tab:1}
\resizebox{\textwidth}{!}{%
\begin{threeparttable}
\small
\begin{tabular}{l l l l l l l }
\toprule
Reference & Sample & Atmosphere & Onset temperature & Criterion & Final solid products & Intermediate solid products \\
\midrule
Ref.~\citenum{Paljevic1975} & UN powder & pure oxygen & $\sim$523 K & vigorous reaction & U$_{3}$O$_{8}$ & U$_{2}$N$_{3}$, UO$_{2}$, $\alpha$-UO$_{3}$ \\
Ref.~\citenum{Goncharov2022} & UN powder & synthetic air & 662 K & rapid bulk oxidation & $\alpha$-U$_{3}$O$_{8}$ + $\beta$-U$_{3}$O$_{8}$ & U$_{2}$N$_{3}$, UO$_2$, UO$_{3}$-0.33N, UO$_{3}$-0.18N \\
Ref.~\citenum{SalataBarnett2023} & UN powder & synthetic air & 520--530 K & 1\% weight gain $^a$ & U$_{3}$O$_{8}$ & --- $^b$ \\
Ref.~\citenum{Yaw2025} & UN powder & air & 473 K & appearance of UO$_{2+x}$ & $\alpha$-U$_{3}$O$_{8}$ & UO$_{2+x}$, $\alpha$-U$_{2}$(N,O)$_{3+x}$, surface $\beta$-U$_{2}$N$_{3}$ \\
Ref.~\citenum{Uhlemann2026} & UN powder & synthetic air & $\sim$565 K & 5\% of total weight gain & U$_{3}$O$_{8}$ & UO$_{3}$ \\
\bottomrule
\end{tabular}
\begin{tablenotes}
\item[a] Among the onset-temperature criteria, ``1\% weight gain'' means a 1\% increase in sample mass. ``5\% of the total weight gain'' means 5\% of the theoretical total weight gain. Since the theoretical total weight gain for complete oxidation of UN to U$_{3}$O$_{8}$ in air is about 11.4\%, this criterion corresponds to a weight gain of about 0.57\%. The two criteria are not directly comparable.
\item[b] In the table, ``---'' indicates that the original reference did not report this value. The same symbol in the subsequent tables has the same meaning.
\end{tablenotes}
\end{threeparttable}
}
\end{table}

During the non-isothermal process of UN powder in air or oxygen, besides the controlled oxidation described above, uncontrolled ignition may also occur when the rate of heat release from the reaction exceeds the rate of heat dissipation of the sample. Ignition of UN powder is a key safety issue in fabrication, storage and reprocessing. The quantity of greatest interest in the relevant studies is the ignition temperature, which is measured mainly by visual observation, TGA, DSC and the Sieverts method.

\begin{table}[b!]
\centering
\caption{Summary of ignition studies of uranium nitrides in air or oxygen}\label{tab:2}
\resizebox{\textwidth}{!}{%
\begin{threeparttable}
\small
\begin{tabular}{l l l l l l l }
\toprule
Reference & Sample & Characteristics/source & Atmosphere & Temperature & Ignition temperature & Criterion \\
\midrule
Refs.~\citenum{Dell1967a}, \citenum{Dell1966} & UN powder & surface area 0.2--0.4 m$^2$/g & air or oxygen (50/511 torr) & RT--673 K & 553--573 K & abrupt jump in weight-gain curve \\
Ref.~\citenum{Ohmichi1968} & UN powder & --- & air & RT--773 K & 553 K & abrupt jump in weight-gain curve \\
Ref.~\citenum{Ikawa1970} & UN powder & surface area 0.3 m$^2$/g, fresh & oxygen (0.48-760 mmHg) & RT & RT, $\geq$3 mmHg $^a$ & visual observation \\
Ref.~\citenum{Ikawa1970} & UN powder & after oxygen-saturated adsorption & oxygen & RT & no ignition & visual observation \\
Ref.~\citenum{Paljevic1975} & UN powder & --- & oxygen & RT--1173 K & 523 K & strong exotherm or rapid oxygen uptake \\
Ref.~\citenum{Dell1967a} & UN single crystal & --- & air or oxygen & RT--673 K & no ignition & visual observation \\
\bottomrule
\end{tabular}
\begin{tablenotes}
\item[a] The study of \cite{Ikawa1970} was carried out at room temperature. The value given here is the pressure threshold.
\end{tablenotes}
\end{threeparttable}
}
\end{table}

Table~\ref{tab:2} summarises the key results of these ignition studies. The ignition temperature can be as low as room temperature or as high as the oxidation onset temperature. It depends on the specific surface area, grain size, oxygen partial pressure and sample history \cite{Dell1967a,Ohmichi1968,Ikawa1970}. The larger the specific surface area, i.e. the finer the particles, the lower the ignition temperature. For example, UN powder with a high specific surface area self-ignites at room temperature (RT) \cite{Ikawa1970}, whereas powder with a low specific surface area has an ignition temperature about 573 K \cite{Dell1967a}. This is because a very large specific surface area produces an extremely high rate of heat release per unit mass, far exceeding the capacity for heat dissipation. Likewise, the smaller the grain size, the easier ignition becomes. In the extreme case, a UN single crystal, owing to its good internal heat conduction and low specific surface area, is hard to drive into thermal runaway even at 673 K \cite{Dell1967a}. In addition, the higher the oxygen partial pressure, the lower the ignition temperature \cite{Dell1967a,Ikawa1970}. The surface state is also critical: powder treated by oxygen-saturated adsorption resists ignition at room temperature, whereas vacuum preheating that removes the surface oxide film lowers the ignition temperature \cite{Ikawa1970,Dell1967a}. Overall, the ignition of UN powder exhibits zero-order reaction kinetics, during which the temperature remains roughly constant. This is because oxygen is almost insoluble in the UN lattice, so diffusion does not control the process and the reaction rate is determined by the surface chemical reaction \cite{Ohmichi1968}. In addition, Ohmichi extracted rate constants from the initial oxidation weight-gain curve before ignition and, using an Arrhenius relationship, derived an apparent activation energy of about 124 kJ/mol \cite{Ohmichi1968}.

Regarding the products of ignition, XRD confirms that the solid product is U$_3$O$_8$ \cite{Dell1967a,Dell1966,Ohmichi1968,Paljevic1975}, and the gaseous product is inferred from the stoichiometric balance to be N$_2$ \cite{Dell1967a,Ohmichi1968,Paljevic1975}, consistent with the overall reaction in Eq.~\eqref{for:1}.

\subsubsection{Microspheres}\label{sec:3.1.2}

Techniques used to study the non-isothermal oxidation of UN microspheres include TGA-DTA, XRD, GC and SEM/EDS.

\begin{figure}[t!]
\centering
\includegraphics[width=0.85\textwidth,height=0.6\textheight,keepaspectratio]{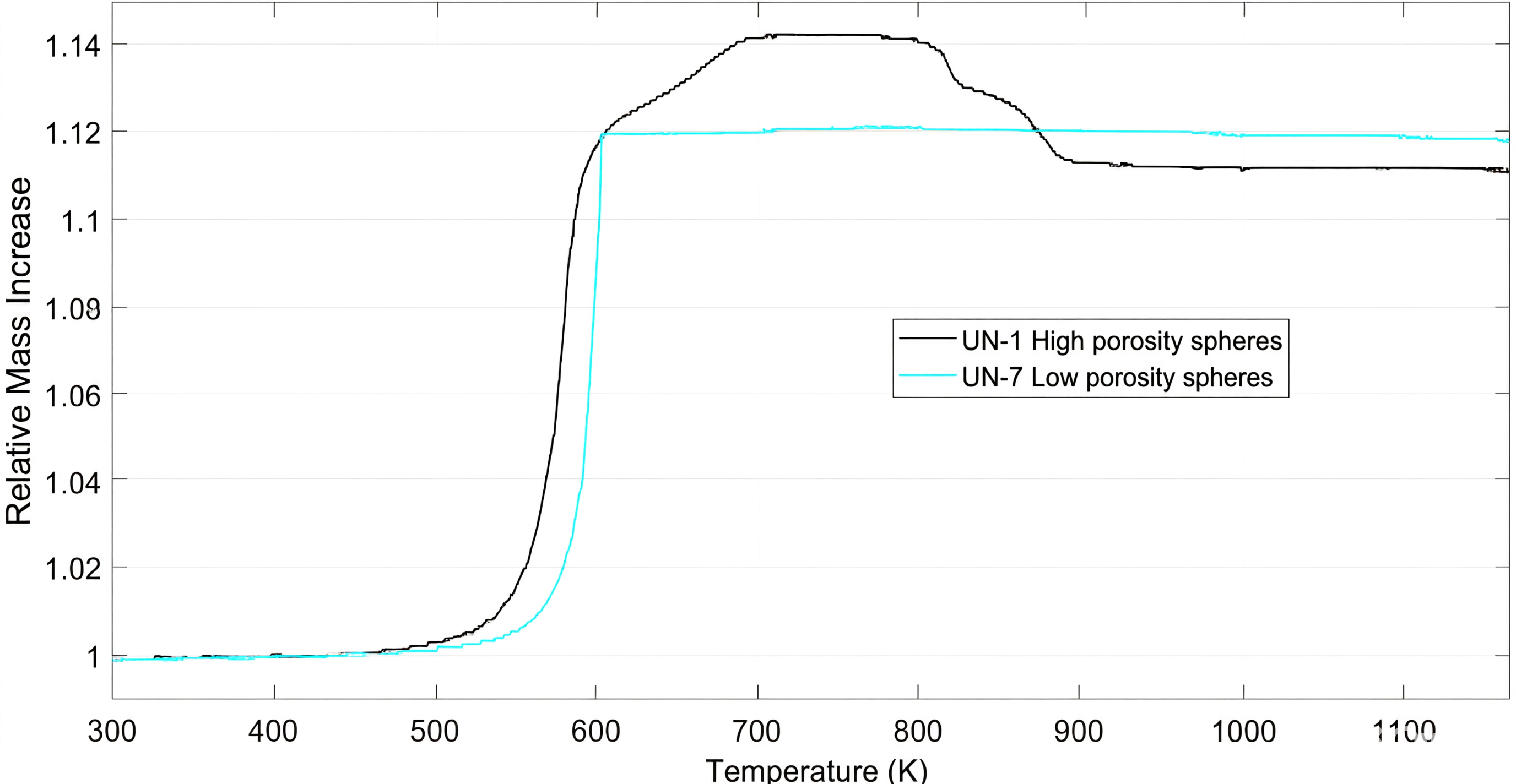}
\caption{The weight-gain curves for the oxidation of high-porosity (black line) and low-porosity (cyan line) UN microspheres in synthetic air \cite{GonzalezFonseca2021}.}\label{fig:7}
\end{figure}

In terms of macroscopic kinetics, a typical non-isothermal oxidation weight-gain curve is shown in Fig.~\ref{fig:7}. The weight-gain curve is broadly sigmoidal: as with powder samples, the weight gain accelerates sharply after the onset temperature. Once oxidation is complete, the curve for high-porosity microspheres levels off, whereas that for low-porosity microspheres continues to rise and then falls back somewhat. This fall-back was attributed to the slow release of nitrogen from the pores \cite{GonzalezFonseca2021}. The rapid-reaction temperature interval in the weight-gain curve of UN microspheres corresponds to the DSC exothermic interval \cite{RamaRao1991}, consistent with the powder case.

The oxidation onset temperature of UN microspheres is about 470--549 K, comparable to or slightly lower than that of powder samples, from 520 to 662 K. It depends on the porosity, the oxygen partial pressure and the definition of the onset temperature. Unlike powders, microspheres are hundreds of micrometres to millimetres in size and have a porous structure. The onset temperature rises as the porosity of the microspheres decreases \cite{GonzalezFonseca2021}, and it is strongly influenced by the oxygen partial pressure \cite{RamaRao1991}.

\begin{figure}[t!]
\centering
\includegraphics[width=0.95\textwidth,height=0.6\textheight,keepaspectratio]{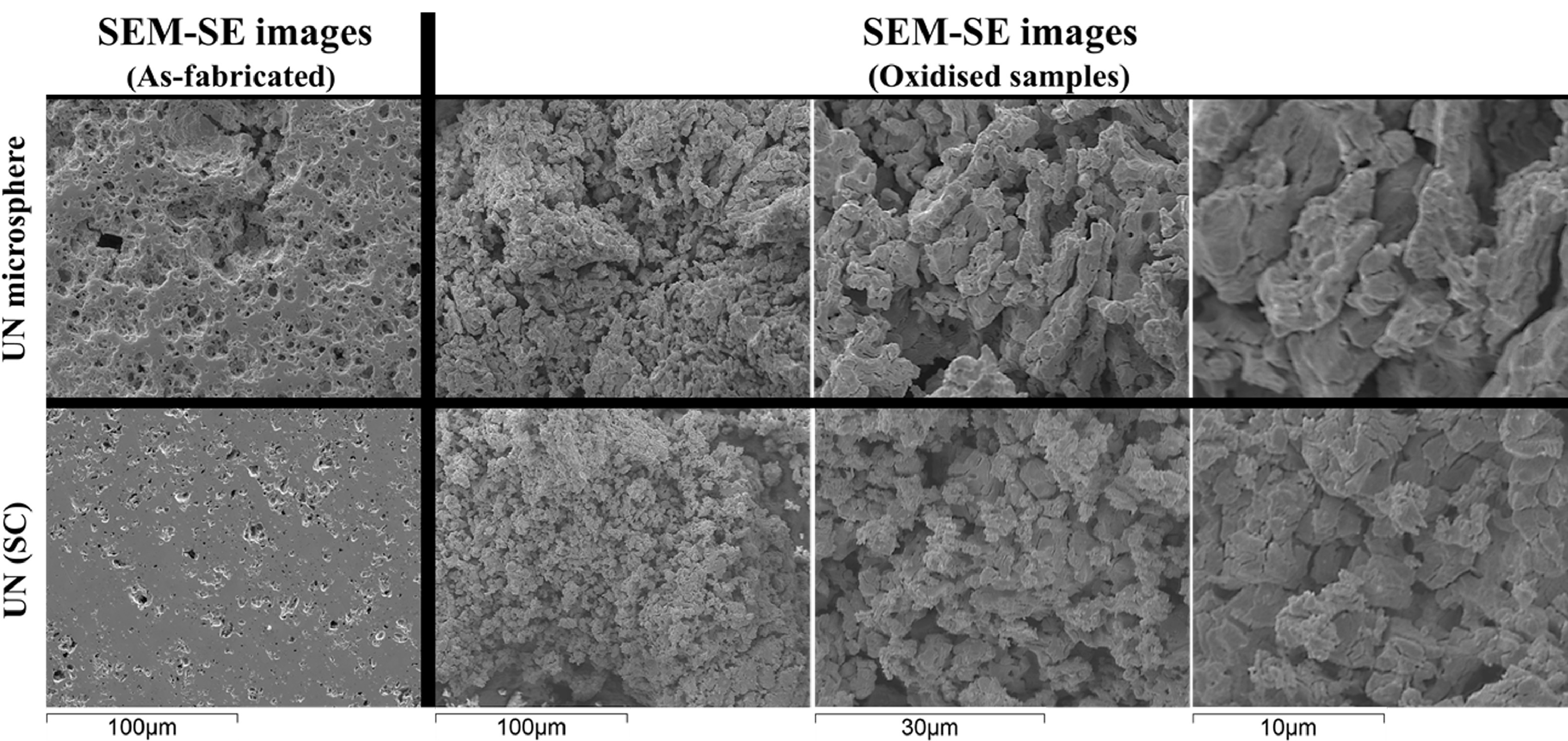}
\caption{SEM images of UN microspheres (top) and pellets (bottom) before and after oxidation: pronounced intergranular cracking and spallation appear on the surface after oxidation \cite{Costa2021}.}\label{fig:8}
\end{figure}

Regarding morphology, the microscopic appearance changes markedly after oxidation. The microspheres retain their spherical geometry after oxidation but crumble into powder under slight disturbance \cite{RamaRao1991,Dehadraya1997}. SEM studies \cite{Costa2021} show that the surfaces of oxidised UN microspheres develop intergranular cracking and spallation, as illustrated in Fig.~\ref{fig:8}.

GC analysis \cite{Dehadraya1997} confirms that the gaseous product is N$_2$. As for the solid products, XRD confirms that the final product of non-isothermal oxidation of UN microspheres is U$_{3}$O$_{8}$ \cite{RamaRao1991,Dehadraya1997,Costa2021,GonzalezFonseca2021}, in agreement with the powder studies. The non-isothermal oxidation of UN microspheres in air or oxygen can therefore also be described by Eq.~\eqref{for:1}. Notably, quantitative GC analysis found that at the end of the reaction at 710 K, about 44.7\% of the initial nitrogen content still remained in the solid product, forming a nitrogen-containing oxide \cite{Dehadraya1997}. This is not a sign of incomplete oxidation. Rather, the release of nitrogen lags behind the oxidation of uranium. The nitrogen thus trapped is fully released only at temperatures above 1173 K. This is mechanistically consistent with the mass fall-back observed in the high-temperature section of the TGA curve, which was attributed to the slow release of N$_2$ from the pores \cite{GonzalezFonseca2021}.

Unlike UN microspheres, U$_{2}$N$_{3}$ microspheres behave somewhat differently \cite{RamaRao1990}, mainly in the solid products. Kinetically, the initial stage of the TGA weight-gain curve resembles the usual sigmoidal curve, and the oxidation onset and completion temperatures were determined from the weight-gain curve. Both temperatures vary with the oxygen partial pressure. Under 200 ppm O$_{2}$ the onset temperature is lower, about 461--467 K, and the completion temperature higher, about 753--755 K, whereas in air the opposite holds, the onset being about 501--503 K and the completion about 614--617 K. In addition, an activation energy of 125 kJ/mol was derived from the TGA curve, comparable to that of UN powder \cite{Ohmichi1968}. Morphologically, the microspheres retain their spherical geometry after oxidation but crumble into powder even more readily. Concerning products, the gaseous product is inferred from the stoichiometric balance to be N$_2$, and XRD confirms that the solid product is UO$_2$, rather than the U$_3$O$_8$ usually obtained from UN. The overall reaction for the non-isothermal oxidation of U$_2$N$_3$ microspheres in air or oxygen is therefore:

\begin{equation}\label{for:2}
\mathrm{U}_2\mathrm{N}_3 + 2\mathrm{O}_2 \rightarrow 2\mathrm{UO}_2 + \tfrac{3}{2}\mathrm{N}_2 \tag{2}
\end{equation}

Table~\ref{tab:3} summarises the key results of the microsphere studies.

\begin{table}[b!]
\centering
\caption{Summary of non-isothermal oxidation studies of uranium nitride microspheres in air or oxygen}\label{tab:3}
\resizebox{\textwidth}{!}{%
\begin{threeparttable}
\small
\begin{tabular}{l l l l l l l l l l }
\toprule
Reference & Sample & Characteristics & Atmosphere & Onset temperature & Criterion & Temperature of maximum rate & Completion temperature & Final products & Intermediate products \\
\midrule
Ref.~\citenum{RamaRao1991} & UN microspheres & 0.78 mol\% UO$_{2}$ & air or oxygen (0.08-0.21 atm) & 470--475 K & detectable reaction & --- & 700--705 K & U$_{3}$O$_{8}$ & U$_{2}$N$_{3}$, UO$_{2}$ \\
Ref.~\citenum{Dehadraya1997} & UN microspheres & --- & oxygen (6.6 kPa) & 490 K & detectable reaction & --- & 710 K & U$_{3}$O$_{8}$ & U$_{2}$N$_{3}$, UO$_{2}$ \\
Ref.~\citenum{Costa2021} & UN microspheres & 52\% TD & synthetic air & 549 K & 5\% of total weight gain & 578 K & --- & U$_{3}$O$_{8}$ & --- \\
Ref.~\citenum{GonzalezFonseca2021} & UN microspheres & 90\%--98.2\% TD & synthetic air & 519--547 K & 5\% of total weight gain & 580--598 K & --- & U$_{3}$O$_{8}$ & --- \\
Ref.~\citenum{RamaRao1990} & U$_{2}$N$_{3}$ microspheres & 0.48 mol\% UO$_{2}$ & oxygen (200 ppm) & 461--467 K & detectable reaction & --- & 753--755 K & UO$_{2}$ & --- \\
Ref.~\citenum{RamaRao1990} & U$_{2}$N$_{3}$ microspheres & 0.48 mol\% UO$_{2}$ & air & 501--503 K & detectable reaction & --- & 614--617 K & UO$_{2}$ & --- \\
\bottomrule
\end{tabular}
\end{threeparttable}
}
\end{table}

\subsubsection{Pellets}\label{sec:3.1.3}

Non-isothermal oxidation studies of UN pellets are relatively numerous. The techniques used include TGA-DTA, TGA-DSC, XRD and SEM/EDS \cite{Keller1963b,Bugl1964b,Novoselov1982,Kulyukhin2019,Johnson2017,Costa2021,GonzalezFonseca2021,Mishchenko2021a,Yang2021,Xu2026,Yan2026}. Important indicators of the oxidation performance of UN pellets are the density, the porosity, the open porosity and the grain size. The density is usually expressed as a percentage of theoretical density and denoted \%TD, where TD stands for theoretical density.

\begin{figure}[t!]
\centering
\includegraphics[width=0.85\textwidth,height=0.45\textheight,keepaspectratio]{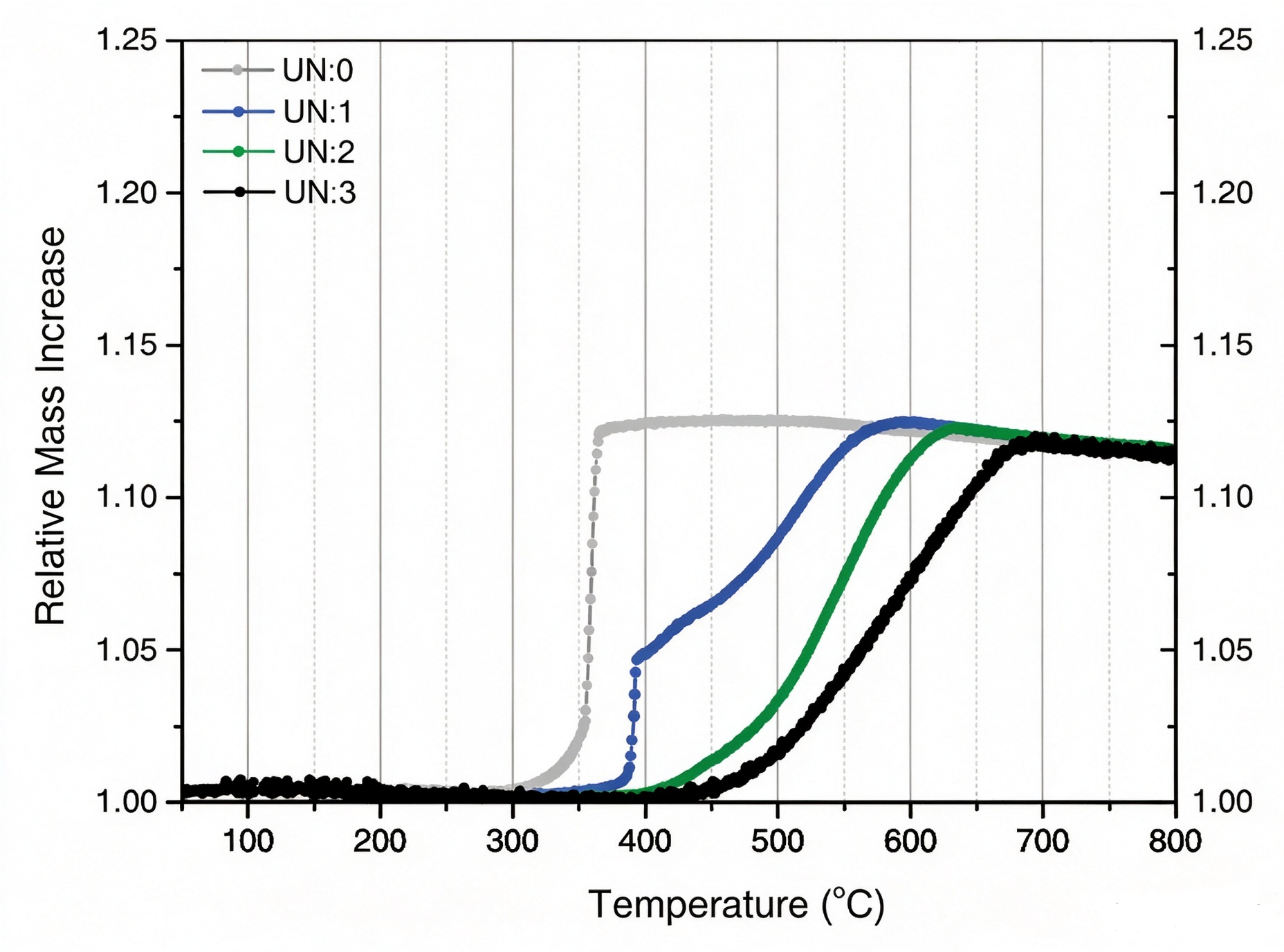}
\caption{Weight-gain curves for the oxidation of UN pellets with different porosities in air \cite{Johnson2017}. Here the measured density, open porosity (total porosity) and grain size of UN:0--UN:3 are, in order: UN:0 13.03 g/cm$^3$, 4.4\% (8.7\%), 6.0 $\mu$m. UN:1 13.73 g/cm$^3$, 2.0\% (3.8\%), 8.3 $\mu$m. UN:2 13.91 g/cm$^3$, 0.0\% (2.5\%), 8.3 $\mu$m. UN:3 14.24 g/cm$^3$, 0.0\% (0.2\%), 8.1 $\mu$m. The theoretical density is 14.27 g/cm$^3$ for all \cite{Johnson2017}.}\label{fig:9}
\end{figure}

Kinetically, typical non-isothermal oxidation weight-gain curves for UN pellets are shown in Fig.~\ref{fig:9}, which illustrates the effect of different porosities \cite{Johnson2017}. For high-porosity pellets (UN:0), the weight-gain curve closely resembles that of powders and microspheres: it is sigmoidal, with a very narrow rapid-reaction interval of only a few tens of kelvin. For low-porosity pellets (UN:2 and UN:3), the reaction interval is very wide and smooth, because oxidation proceeds gently from the external surface only. This is denoted here as a slowly varying sigmoidal curve. For pellets of intermediate porosity (UN:1), the weight-gain curve is two-stage: it first shows rapid reaction similar to that of powders and microspheres, and then a gentle reaction similar to that of dense pellets. This is because, during the rapid-reaction stage, oxidation not only occurs on the external surface but also advances deep into the pores within the particles. However, as the dense outer oxide layer thickens, the resistance to inward oxygen diffusion increases, and subsequent oxidation proceeds mainly from the external surface. The pellet weight-gain curves from other TGA studies fall essentially into these three categories. Sigmoidal curves appear in oxidation in oxygen \cite{Novoselov1982} and in the oxidation of low-density pellets \cite{GonzalezFonseca2021}. Two-stage sigmoidal curves appear in the oxidation in air of pellets of various densities, including 83.8\% TD \cite{Costa2021}, 92.7--95.4\% TD \cite{Yang2021} and 94.02\% TD \cite{Yan2026}. The slowly varying sigmoidal curve accounts for most of the weight-gain curves \cite{Kulyukhin2019,Costa2021,GonzalezFonseca2021,Mishchenko2021a,Xu2026}, indicating that the open porosity plays an important role in determining the type of weight-gain curve.

The oxidation onset temperature of UN pellets lies between about 533 and 743 K, generally higher than that of powders (520--662 K) and of microspheres (470--549 K).

As illustrated in Fig.~\ref{fig:9}, the main factor governing the oxidation onset temperature is the density or porosity: the onset temperature shifts markedly upward as the density increases and the porosity decreases \cite{Johnson2017,GonzalezFonseca2021}. The onset temperature of highly dense pellets can reach as high as 743 K \cite{Mishchenko2021a}. Larger grains generally correspond to a higher onset temperature \cite{Yang2021}. In addition, the onset temperature in pure oxygen is lower than in air, and the oxidation rate is about five times that in air \cite{Novoselov1982}, consistent with the value of oxygen partial pressure in air.

The exothermic intervals of the DTA \cite{Novoselov1982,Kulyukhin2019} and DSC \cite{Yang2021} curves both correspond to the reaction temperature interval of TGA, consistent with the powders and microspheres.

\begin{figure}[t!]
\centering
\includegraphics[width=0.85\textwidth,height=0.6\textheight,keepaspectratio]{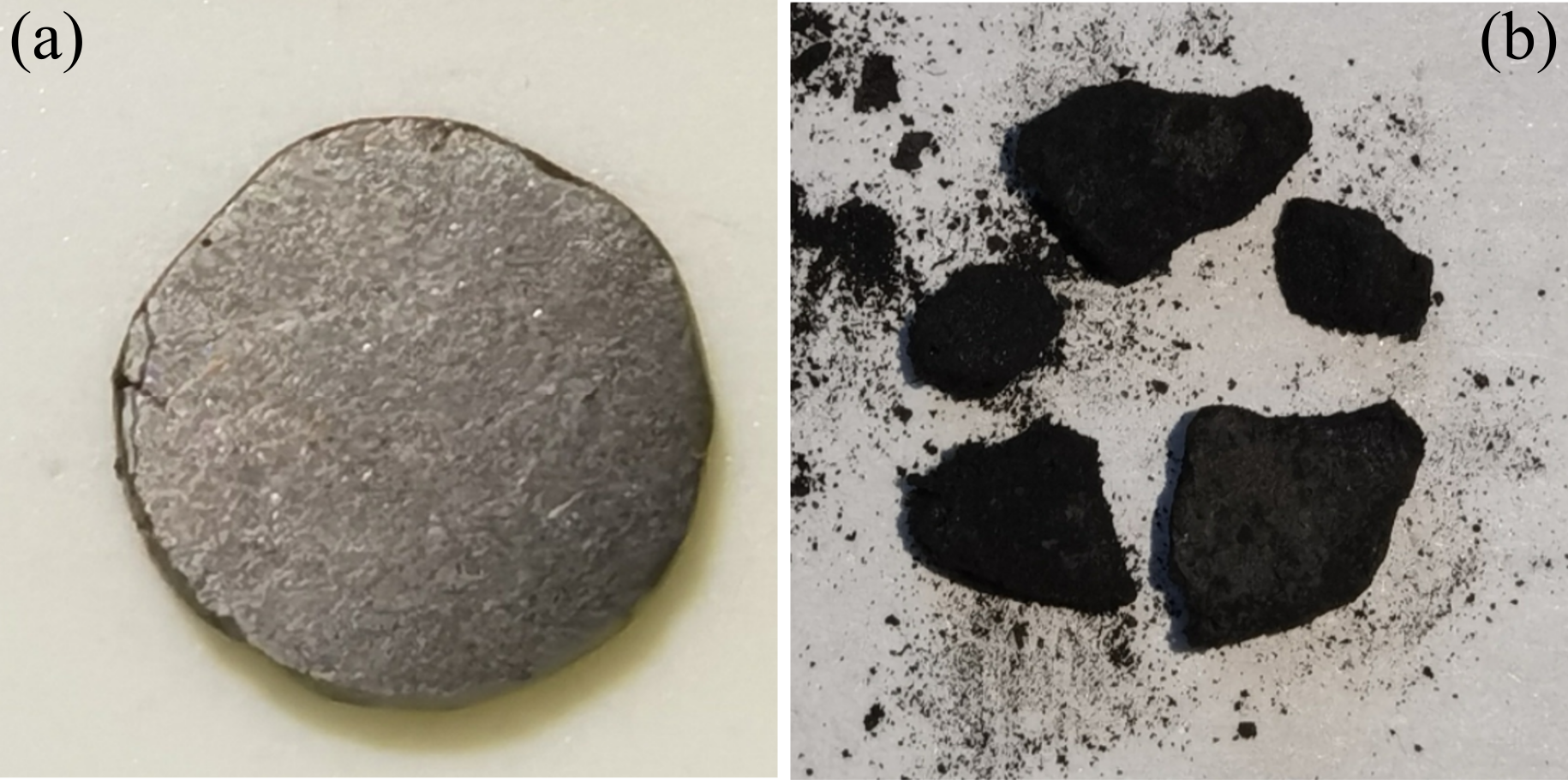}
\caption{Photographs of the macroscopic appearance of a UN pellet before (a) and after (f) oxidation: a pure UN pellet undergoes catastrophic pulverisation after oxidation in air at 633 K for 2 h \cite{Xu2026}.}\label{fig:10}
\end{figure}

Regarding morphology, pellets have been studied most extensively. In high-porosity samples, a vigorous reaction occurs almost simultaneously throughout, with both the interior and exterior completely converted to oxide powder \cite{Johnson2017}. Cracks develop extensively through the entire volume, causing the sample to lose its integrity instantaneously. Low-porosity samples retain a relatively intact geometric shape after oxidation, with only the growth and spallation of an oxide layer observed on the surface. For samples of intermediate porosity, a relatively thick, dense oxide shell forms on the exterior during oxidation, and when the outer oxide accumulates to a certain thickness, stress concentration causes macroscopic cracks to penetrate the shell. The marked volume expansion during oxidation and the structural degradation, and even disintegration, of the pellets after oxidation have also been found in other studies \cite{Novoselov1982,Mishchenko2021a}. In addition, SEM studies \cite{Costa2021,Mishchenko2021a} found intergranular cracking and spallation accompanying the structural degradation, as illustrated in Fig.~\ref{fig:8}. A vivid illustration is provided by the photographs shown in Fig.~\ref{fig:10}, in which the pellet undergoes catastrophic pulverisation after oxidation, leaving only a fragment smaller than 5 mm at the centre, and its colour turns black.

Concerning products, XRD identifies the final oxidation product as U$_{3}$O$_{8}$ \cite{Kulyukhin2019,Costa2021,GonzalezFonseca2021,Mishchenko2021a,Yang2021,Xu2026,Yan2026}, and the intermediate products include UO$_2$ \cite{Novoselov1982}. The non-isothermal oxidation of UN powders, microspheres and pellets in air or oxygen can therefore be described by Eq.~\eqref{for:1} in all three forms. Table~\ref{tab:4} summarises the key results of these pellet studies.

\begin{table}[b!]
\centering
\caption{Summary of non-isothermal oxidation studies of UN pellets in air or oxygen}\label{tab:4}
\resizebox{\textwidth}{!}{%
\begin{threeparttable}
\small
\begin{tabular}{l l l l l l l l }
\toprule
Reference & Sample & Characteristics & Atmosphere & Onset temperature & Criterion & Temperature of maximum rate & Final products \\
\midrule
Ref.~\citenum{Keller1963b} & UN pellet & --- & oxygen & --- & --- & --- & --- \\
Ref.~\citenum{Bugl1964b} & UN pellet & 96\% TD & oxygen & --- & --- & --- & U$_{3}$O$_{8}$ \\
Ref.~\citenum{Novoselov1982} & UN pellet & 85--90\% TD & air or oxygen & --- & --- & --- & U$_{3}$O$_{8}$ \\
Ref.~\citenum{Johnson2017} & UN pellet & 91.3--99.8\% TD & air & 593--713 K & 5\% of total weight gain & 633--853 K & U$_{3}$O$_{8}$ \\
Ref.~\citenum{Kulyukhin2019} & UN pellet & --- & air & --- & --- & --- & U$_{3}$O$_{8}$ \\
Ref.~\citenum{Costa2021} & UN pellet & 83.8\% TD & synthetic air & 533 K & 5\% of total weight gain & 598 K & U$_{3}$O$_{8}$ \\
Ref.~\citenum{GonzalezFonseca2021} & UN pellet & 90--98.2\% TD & synthetic air & 679 K & 5\% of total weight gain & 853--873 K & U$_{3}$O$_{8}$ \\
Ref.~\citenum{Mishchenko2021a} & UN pellet & 97\% TD & synthetic air & 743 K & 5\% of total weight gain & 921 K & U$_{3}$O$_{8}$ \\
Ref.~\citenum{Yang2021} & UN pellet & 92--99\% TD, 0.6--60 $\mu$m & air & 571.6--693.3 K & heat-flow inflection & --- & U$_{3}$O$_{8}$ \\
Ref.~\citenum{Xu2026} & UN pellet & 95.72\% TD & synthetic air & 664 K & 5\% of total weight gain & --- & U$_{3}$O$_{8}$ \\
Ref.~\citenum{Yan2026} & UN pellet & 94.02\% TD & synthetic air & 682 K & 5\% of total weight gain & --- & U$_{3}$O$_{8}$ \\
\bottomrule
\end{tabular}
\end{threeparttable}
}
\end{table}

\subsubsection{Single Crystals}\label{sec:3.1.4}

Non-isothermal oxidation studies of UN single crystals in air or oxygen are scarce \cite{Bugl1964b,Dell1967a}. They have been used mainly for comparison with powders, microspheres and pellets to verify the influence of specific surface area and particle size. Compared with these sample forms, single crystals have the smallest specific surface area and the largest grains, and contain no grain boundaries or porosity. Oxidation of UN single crystals is therefore dominated by surface reactions, and a comparable oxidation onset temperature usually cannot be given. Highly dense pellets (96\% TD) are inferior to single crystals in oxidation resistance \cite{Bugl1964b}. Morphologically, single crystals oxidise slowly in a nearly isothermal manner, accompanied by gradual fragmentation of the crystal \cite{Dell1967a}. Concerning products, the solid oxidation products in oxygen and in water-saturated air are both U$_{3}$O$_{8}$ \cite{Bugl1964b}.

\subsubsection{Brief summary}\label{sec:3.1.5}

Taken together, the non-isothermal oxidation studies of powders, microspheres, pellets and single crystals in air or oxygen show that, macroscopically, the oxidation weight-gain curve of UN is usually sigmoidal. The rapid-reaction temperature interval is narrow for powders, microspheres and high-porosity pellets, and wide for low-porosity pellets and single crystals. The oxidation onset temperature generally rises with densification of the sample, and is influenced by multiple factors including the specific surface area, porosity/density, grain size and oxygen partial pressure. The exothermic interval of the heat-flow curve, the oxygen-consumption interval and the nitrogen-release interval correspond to the rapid-reaction temperature interval.

Morphologically, powders agglomerate slightly after oxidation. Microspheres retain their shape but crumble readily. Pellets undergo intergranular cracking and spallation, and then disintegration and even pulverisation. Single crystals oxidise slowly and eventually fragment.

Concerning products, the final gaseous product is N$_2$, and the final solid products after oxidation of UN and U$_2$N$_3$ are U$_3$O$_8$ and UO$_2$, respectively, consistent with Eqs.~\eqref{for:1} and~\eqref{for:2}. The main point of controversy lies in the intermediate phases: the microscopic kinetics obtained by in situ XRD do not agree with the macroscopic kinetics, and whether the intermediate product is UO$_3$ or the UO$_{2+x}$ and $\alpha$-U$_{2}$(N,O)$_{3+x}$ ternary compounds awaits clarification by future in situ neutron diffraction studies.

\subsection{Isothermal Oxidation in Air or Oxygen}\label{sec:3.2}

\subsubsection{Isothermal Oxidation at Elevated Temperatures}\label{sec:3.2.1}

Isothermal oxidation at elevated temperatures has been studied only for UN, with samples including powders \cite{Dell1966,Kulyukhin2019}, pellets \cite{Moreau1963,Paljevic1975,Kulyukhin2019,Xu2026,Yan2026}, single crystals \cite{Dell1966} and surface nitride-modified layers \cite{Li2018,Zhang2018,Qin2019}. The experimental techniques span TGA, XRD, MS, OM, SEM, reflectometry, AES and in situ XRD. Unlike non-isothermal oxidation, isothermal oxidation derives the reaction rate constant and activation energy from TGA weight-gain curves at various constant temperatures, and uses them to identify the rate-controlling step.

As regards kinetics, neither the form of the isothermal weight-gain curves nor the reported activation energies are agreed upon.

For powders, the TGA study found that the weight-gain curve can be described by first-order kinetics over the first 40\% of the reaction, i.e. the rate of change of the conversion $\alpha$ is proportional to the amount of remaining reactant, $d\alpha/dt=k(1-\alpha)$ \cite{Dell1966}. The apparent activation energy derived is 126--134 kJ/mol, in excellent agreement with the value obtained from the non-isothermal oxidation curves of powders \cite{Ohmichi1968}. The oxidation rate increases with the specific surface area of the sample, but the oxidation curve is essentially independent of the oxygen partial pressure (50-760 Torr), and steam does not affect the oxidation rate either \cite{Dell1966}.

\begin{figure}[t!]
\centering
\includegraphics[width=0.85\textwidth,height=0.45\textheight,keepaspectratio]{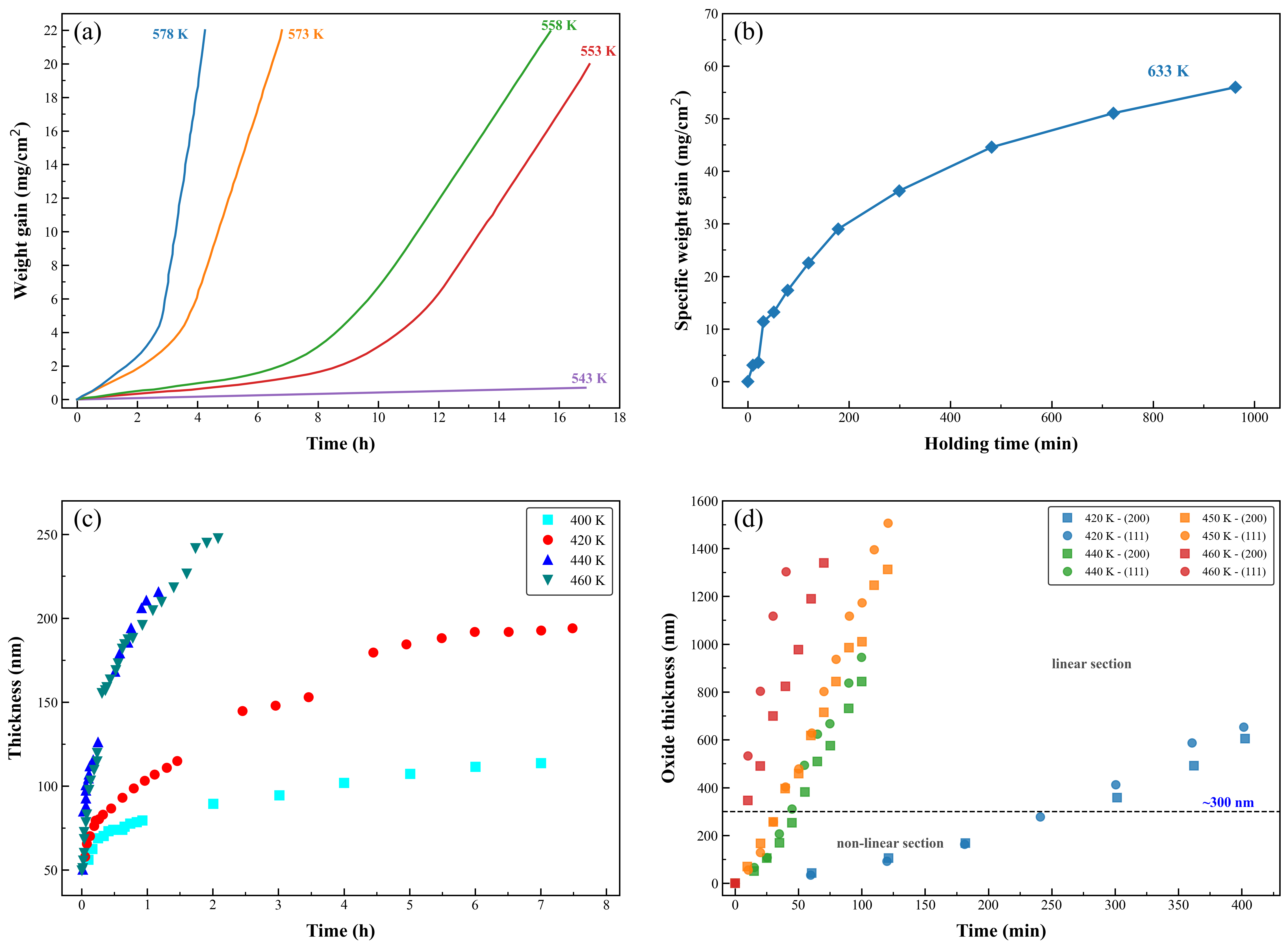}
\caption{Representative weight-gain/thickness-growth curves for the isothermal oxidation of uranium nitrides: (a) sigmoidal isothermal weight-gain curve of a UN pellet in oxygen \cite{Paljevic1975}, (b) isothermal weight-gain curve of a UN pellet in synthetic air at 633 K \cite{Xu2026}, (c) parabolic growth of the oxide-layer thickness on a surface nitride-modified layer in oxygen at 400--460 K \cite{Li2018}, and (d) oxide-layer thickness growth on a surface nitride-modified layer in air at 420--460 K \cite{Qin2019}.}\label{fig:11}
\end{figure}

For pellets, the isothermal oxidation curves follow linear kinetics, $d\alpha/dt = k$ \cite{Moreau1963,Yan2026}. An activation energy of 102.5 kJ/mol was also derived \cite{Moreau1963}. In contrast, the isothermal weight-gain curves are sigmoidal, as illustrated in Fig.~\ref{fig:11}(a) \cite{Paljevic1975}. The initial stage follows an exponential rate law, corresponding to the lateral spreading of the oxide across the sample surface. For ease of calculation, the initial stage was approximated as a linear function, yielding an activation energy of 255 kJ/mol \cite{Paljevic1975}. This value is far higher than those above, which may be related to the way the linear segment was chosen. The static isothermal oxidation curves illustrated in Fig.~\ref{fig:11}(b) gain mass rapidly after an incubation period of about 80 min. Their activation energy of 158 kJ/mol was not derived from this isothermal curve but obtained by combining the initial stage of the dynamic TGA curve with an Arrhenius-type equation \cite{Xu2026}.

For surface nitride-modified layers, the thickness-growth curve measured by reflectometry is likewise parabolic, as illustrated in Fig.~\ref{fig:11}(c), consistent with a diffusion-barrier model, and yields an activation energy of 98 kJ/mol \cite{Li2018}. The thickness-growth curve obtained by in situ XRD, illustrated in Fig.~\ref{fig:11}(d), resembles that of Paljevi\'c and Despotovi\'c and falls into two stages, a non-linear stage and a linear stage, with activation energies of 118.8 and 89.5 kJ/mol respectively \cite{Qin2019}. The transition between the two stages corresponds to a critical thickness of about 300 nm, still smaller than the 1.5 $\mu$m thickness of the nitride-modified layer \cite{Qin2019}.

Overall, the isothermal weight-gain curves span first-order, linear, sigmoidal, parabolic, two-stage and rapidly accelerating forms, and the activation-energy data are widely scattered (89.5--255 kJ/mol), with some values depending on how the data are processed. This inconsistency indicates that the kinetics of isothermal oxidation are highly sensitive to the sample density and porosity, particle size, oxygen partial pressure and temperature range, and that no universally applicable rate expression or activation energy currently exists.

Morphologically, the observations of isothermal oxidation are broadly consistent with those of non-isothermal oxidation, although the available evidence is distributed very unevenly among the different sample forms.

For powders, during oxidation the sample first develops a sequence of interference colours, then turns brown and finally approaches orange, corresponding to the progressive thickening of an amorphous nitrogen-containing oxide film on the surface \cite{Dell1966}.

\begin{figure}[t!]
\centering
\includegraphics[width=0.95\textwidth,height=0.6\textheight,keepaspectratio]{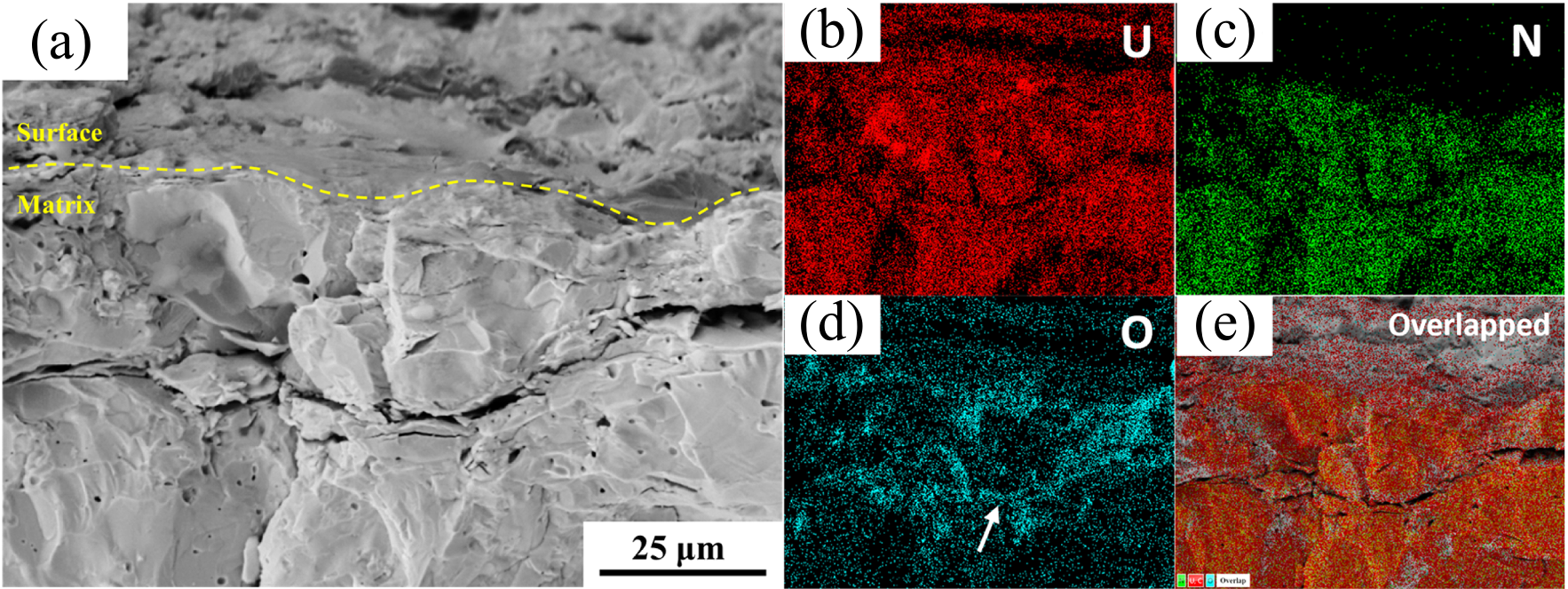}
\caption{Cross-section of an air-oxidised UN pellet: (a) SEM image and (b-e) EDS elemental distribution \cite{Xu2026}.}\label{fig:12}
\end{figure}

For pellets, a finer mesoscale picture comes from the cross-sectional SEM/EDS study \cite{Xu2026}. As illustrated in Fig.~\ref{fig:12}, after isothermal oxidation the surface of the UN pellet shows only sparsely distributed oxide films with a thickness of only 2 to 4 $\mu$m. Beneath the oxidation front, numerous layered cracks parallel to the surface have formed, and the EDS maps show that oxygen is not only present at the surface but also penetrates into the interior along these cracks. This indicates that the oxide film cannot block the inward diffusion of oxygen, and that the cracks act as transport channels for oxygen.

For single crystals, oxidation is likewise accompanied by the appearance of interference colours and gradual blistering, but the attack begins at the corners and edges of the crystal, causing flakes to spall off and the crystal structure to progressively disintegrate \cite{Dell1966}.

\begin{figure}[t!]
\centering
\includegraphics[width=0.95\textwidth,height=0.6\textheight,keepaspectratio]{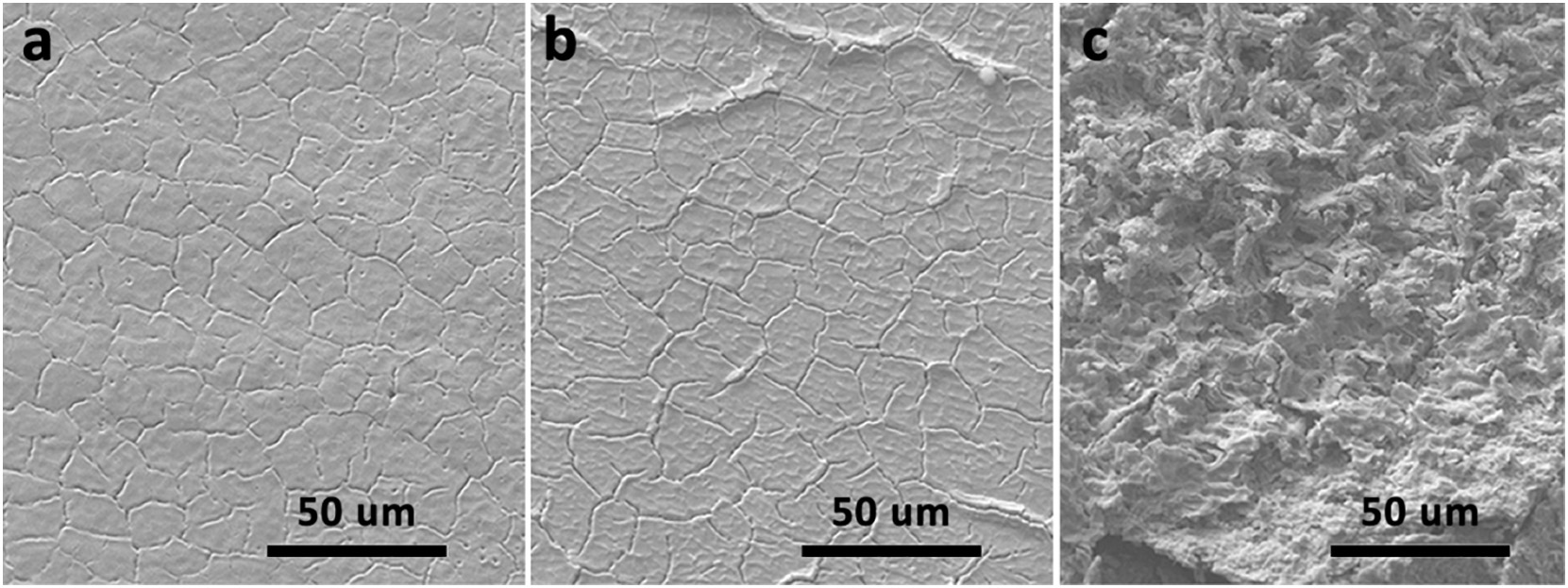}
\caption{Surface morphology of pulsed-laser-nitrided uranium before and after isothermal oxidation in air: (a) as-prepared, (b) after oxidation at 420 K for 360 min, and (c) after oxidation at 460 K for 70 min \cite{Qin2019}.}\label{fig:13}
\end{figure}

The isothermal-oxidation morphology of surface nitride-modified layers has been reported using SEM \cite{Qin2019}. As illustrated in Fig.~\ref{fig:13}, the uranium surface after pulsed laser nitriding is covered with grooves, produced by the release of internal stress in the ceramic nitride phase upon quenching. After oxidation in air at 420 K for 360 min, pronounced cracking appears around the grooves, and the cross-section shows that the oxide film also contains numerous internal cracks. After oxidation at 460 K for 70 min the surface has clearly become loose, with spallation and pulverisation visible to the naked eye. This morphological evolution mirrors the transition in the oxidation kinetics: the initially dense protective film gradually ruptures, the surface changes from a protected to an unprotected state, and the kinetics correspondingly shift from non-linear to linear.

The gaseous product was identified by MS \cite{Dell1966} as N$_2$, consistent with non-isothermal oxidation. As for the final solid products, XRD characterisation shows that the isothermal-oxidation products of powders, pellets and single crystals are likewise usually U$_3$O$_8$, in some cases $\alpha$-UO$_3$ or nitrogen-containing UO$_3$ \cite{Dell1966}, as well as mixtures of U$_3$O$_8$ and UO$_3$ \cite{Moreau1963}. Because the oxidation temperature of surface nitride-modified layers is lower, from 400 to 460 K, their final solid product is UO$_2$ \cite{Li2018,Zhang2018,Qin2019}.

\begin{figure}[t!]
\centering
\includegraphics[width=0.95\textwidth,height=0.6\textheight,keepaspectratio]{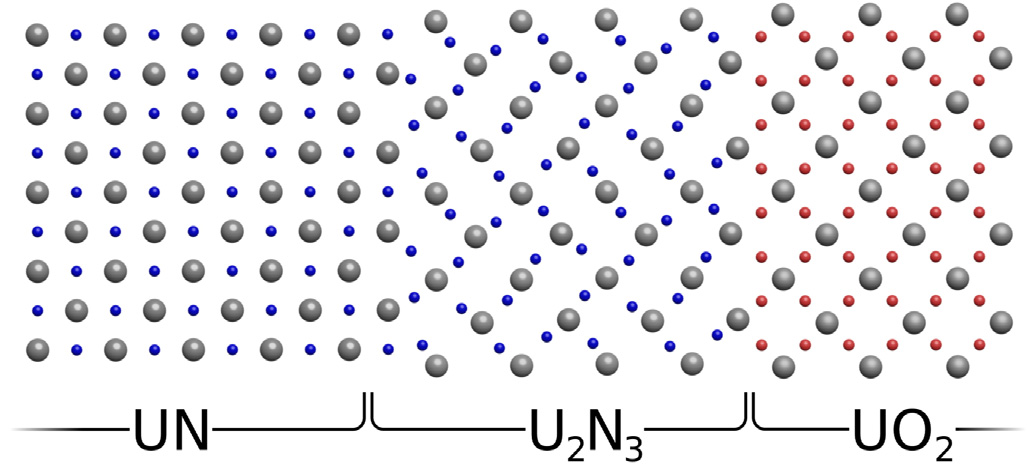}
\caption{Epitaxial ``sandwich'' layered structure formed by UN oxidation, a schematic illustration of the UN/U$_{2}$N$_{3}$/UO$_{2}$ topological relationship \cite{Bright2022}.}\label{fig:14}
\end{figure}

The intermediate products are more diverse than in non-isothermal oxidation: besides UO$_2$ and U$_2$N$_3$, they also include UO$_2$(N), U$_2$N$_3$(O), UO$_{2+x}$N$_y$ \cite{Paljevic1975}, UN$_x$O$_y$ \cite{Li2018} and O-dissolved UN \cite{Qin2019}, i.e. the U(N,O) solid solution \cite{Javed1972}. Detailed XRD characterisation of oxidised single crystals revealed the signature structure of UN oxidation: an epitaxially oriented ``sandwich'' layering forms on the surface, as illustrated in Fig.~\ref{fig:14}, with a U$_{2}$N$_{3}$ intermediate layer and an outer UO$_{2}$ layer successively on top of the UN substrate, the three phases maintaining a strict orientation relationship. Oxygen must first diffuse through the UO$_{2}$ layer to the UO$_{2}$/U$_{2}$N$_{3}$ interface, where a solid-solid reaction releases lattice nitrogen \cite{Dell1966}.

The epitaxial U$_{2}$N$_{3}$/UO$_{2}$ bilayer acts protectively, so that the oxidation rate is governed by the interfacial solid-solid reaction and diffusion rather than by a simple surface reaction \cite{Dell1966}. As for the direction of oxygen transport, Besson used an inert-marker technique with porous gold films to demonstrate that the oxidative growth of UN is driven by inward oxygen diffusion rather than outward uranium diffusion \cite{Besson1964}. Interstitial oxygen crosses the UO$_{2}$ lattice under the driving force of a chemical-potential gradient. Part of the nitrogen is released to the gas phase, part dissolves in the oxide, and part continues to diffuse through the U$_{2}$N$_{3}$ lattice toward the UN interface \cite{Dell1966}. This layering model is the central mechanistic link connecting the oxidation of bulk fuel with that of surface nitride-modified layers.

Table~\ref{tab:5} summarises the key results of these elevated-temperature isothermal oxidation studies.

\begin{table}[b!]
\centering
\caption{Summary of elevated-temperature isothermal oxidation studies of uranium nitrides in air or oxygen}\label{tab:5}
\resizebox{\textwidth}{!}{%
\begin{threeparttable}
\small
\begin{tabular}{l l l l l l l l }
\toprule
Reference & Sample & Atmosphere & Temperature & Kinetic type & Activation energy & Final products & Intermediate products \\
\midrule
Ref.~\citenum{Dell1966} & UN powder & oxygen (50-760 torr) & 503--543 K & first-order & 126--134 kJ/mol & U$_3$O$_8$ & UO$_{3}$N$_{0.2-0.4}$, amorphous $\alpha$-UO$_{3}$ \\
Ref.~\citenum{Kulyukhin2019} & UN powder & air (0.1 atm) & 675--725 K & --- & --- & $\alpha$-U$_{3}$O$_{8}$ & U$_{2}$N$_{3}$, UO$_{2}$, \\
Ref.~\citenum{Moreau1963} & UN pellet & oxygen (100 mmHg) & 623--753 K & linear & 102.5 kJ/mol & U$_{3}$O$_{8}$--UO$_{3}$ transition oxide & --- \\
Ref.~\citenum{Paljevic1975} & UN pellet & oxygen & 543--578 K & sigmoidal & 255 kJ/mol $^a$ & $\alpha$-UO$_3$ & UO$_2$(N), U$_2$N$_3$(O), UO$_{2+x}$N$_y$ \\
Ref.~\citenum{Kulyukhin2019} & UN pellet & air (0.1 atm) & 675--725 K & --- & --- & U$_{3}$O$_{8}$ & $\alpha$-U$_{2}$N$_{3}$, UO$_{2}$ \\
Ref.~\citenum{Xu2026} & UN pellet & synthetic air & 633 K & parabolic & 158 kJ/mol $^b$ & U$_{3}$O$_{8}$ & --- \\
Ref.~\citenum{Yan2026} & UN pellet & synthetic air & 623--723 K & linear & --- & U$_3$O$_8$ & --- \\
Ref.~\citenum{Dell1966} & UN single crystal & oxygen & 553--773, 703--893 K & --- & --- & $\alpha$-UO$_3$ & sandwich UN/U$_{2}$N$_{3}$/UO$_{2}$ \\
Ref.~\citenum{Li2018} & UN surface nitride-modified layer & oxygen (0.2 bar) & 400--460 K & parabolic & 98 kJ/mol & UO$_{2}$ & UN$_x$O$_y$ \\
Ref.~\citenum{Zhang2018} & UN surface nitride-modified layer & air & 353--473 K & linear & 91.9 kJ/mol $^c$ & UO$_{2}$ & --- \\
Ref.~\citenum{Qin2019} & UN surface nitride-modified layer & air (60\% RH) & 420--460 K & non-linear and linear & 118.8 and 89.5 kJ/mol $^d$ & UO$_{2}$ & O-dissolved UN \\
\bottomrule
\end{tabular}
\begin{tablenotes}
\item[a] The activation energy of Ref.~\citenum{Paljevic1975} was derived by approximating the initial segment of the weight-gain curve as a linear function.
\item[b] The activation energy of Ref.~\citenum{Xu2026} was derived from the non-isothermal oxidation curve combined with an Arrhenius-type equation.
\item[c] The linear kinetics of Ref.~\citenum{Zhang2018} was fitted from a limited number of data points.
\item[d] The two activation energies of Ref.~\citenum{Qin2019} correspond to the non-linear and linear stages, respectively.
\end{tablenotes}
\end{threeparttable}
}
\end{table}

\subsubsection{Room-temperature Oxidation and Passivation}\label{sec:3.2.2}

At room temperature, an oxide and nitride passive layer forms rapidly on the surface of uranium nitrides, after which the oxidation rate drops sharply, giving self-limiting passivation behaviour. This passivation effect has direct engineering significance: the surface oxide layer prevents powders from self-igniting in air and markedly reduces the risk during storage and under accident conditions. The relevant studies cover UN powders \cite{Ikawa1970,Goncharov2022,Uhlemann2026}, UN pellets \cite{Xu2026}, UN thin films \cite{Wang2016a,Bright2022}, sub-stoichiometric dinitride UN$_{2-x}$ films \cite{Long2018}, UN$_{1.85}$ films \cite{Luo2020}, U$_2$N$_{3+x}$O$_y$ films \cite{Luo2017}, UN-modified layers \cite{Allen1988}, U$_2$N$_3$-modified layers \cite{Arkush2000,Liu2013a} and UN$_{2-x}$-modified layers \cite{Long2015}. A wide range of techniques has been employed, including the Sieverts method, TGA-DSC, synchrotron XRD, XPS and AES depth profiling, XRR, TEM/EELS and HAADF-STEM, SEM/EDS, OM and AFM, and Raman spectroscopy.

In terms of kinetics, room-temperature oxidation is uniformly characterised by an extremely fast initial stage that rapidly decays to a near standstill.

For powders, the room-temperature oxidation of UN powders was studied by the Sieverts method \cite{Ikawa1970}. When the oxygen partial pressure exceeds 3 mmHg the powder ignites instantaneously, as summarised in Table~\ref{tab:2}, whereas at lower oxygen partial pressures the oxidation clearly divides into two stages. The first stage is completed instantaneously, with an oxygen uptake that is almost independent of the initial pressure and sample condition, remaining constant at about 1.7 cm$^3$ STP/m$^3$ (Standard Temperature and Pressure, STP), which, if attributed to the formation of UO$_2$, corresponds to an oxide layer slightly thicker than 18 \AA. A powder covered by such a layer no longer ignites even in 1 atm O$_2$. The second stage is extremely slow and obeys a linear rate law, with an oxygen-uptake rate of about 0.16 cm$^3$ STP/m$^3$/h that is independent of the oxygen partial pressure and can be completely suppressed by cooling. This constant-volume manometric result also shows that room-temperature oxidation releases almost no nitrogen, which is retained mainly in the solid phase, in marked contrast to high-temperature oxidation.

Weight-gain measurements on powders further quantify the rate of room-temperature oxidation. The mass change of powders with particle sizes below 100 $\mu$m was monitored over 10 min in room-temperature air, and a weight-gain rate of 46.80 $\mu$g/min was obtained by linear fitting, which is very slow \cite{Uhlemann2026}. UN powders rapidly form an oxide and nitride layer that blocks further oxidation in synthetic air at 300 K, with the oxidation rate dropping sharply after the initial fast stage \cite{Goncharov2022}.

The rate of room-temperature oxidation of thin films can be measured directly by XRR. The study on epitaxial UN(001) films shows that the oxide-layer thickness grows logarithmically with time, that is, extremely slowly, reflecting effective passivation \cite{Bright2022}. Meanwhile, the roughness of the interface between UN and the oxide layer is 13 $\pm$ 6 \AA and does not change with time, indicating that oxidation proceeds uniformly over the entire surface rather than as island growth from localised nucleation \cite{Bright2022}.

For surface nitride-modified layers, the initial oxidation is essentially complete within a few minutes, after which the thickness barely changes. The ion-implanted nitride-modified layers formed an oxide layer of about 3 nm within a few minutes. Oxygen penetration was complete within the first few minutes, and the thickness thereafter remained at about 3 nm for years \cite{Arkush2000}. For the sub-stoichiometric dinitride UN$_{2-x}$ films prepared by hollow-cathode sputtering, the oxide layer did not exceed 10 nm after 24 h of oxidation in air, and its thickness did not increase further \cite{Long2018}. The oxide-layer thickness of the UN$_{1.85}$ films after 18 months in laboratory air is comparable to that obtained from a 2000 L O$_2$ exposure in ultra-high vacuum, indicating that exposure under ambient conditions is already sufficient to saturate the oxidation completely \cite{Luo2020}. The UN$_{2-x}$-modified layers showed no significant change in colour, lustre or oxide-layer thickness after 6 months in air \cite{Long2015}.

Morphologically, the structure and appearance of the passive layer are key to explaining the self-limiting behaviour.

For powders, the SEM images show that room-temperature-oxidised UN powder exhibits a complex morphology, with some regions displaying flaky spallation and others approaching the typical appearance of UO$_2$ \cite{Uhlemann2026}.

\begin{figure}[t!]
\centering
\includegraphics[width=0.95\textwidth,height=0.6\textheight,keepaspectratio]{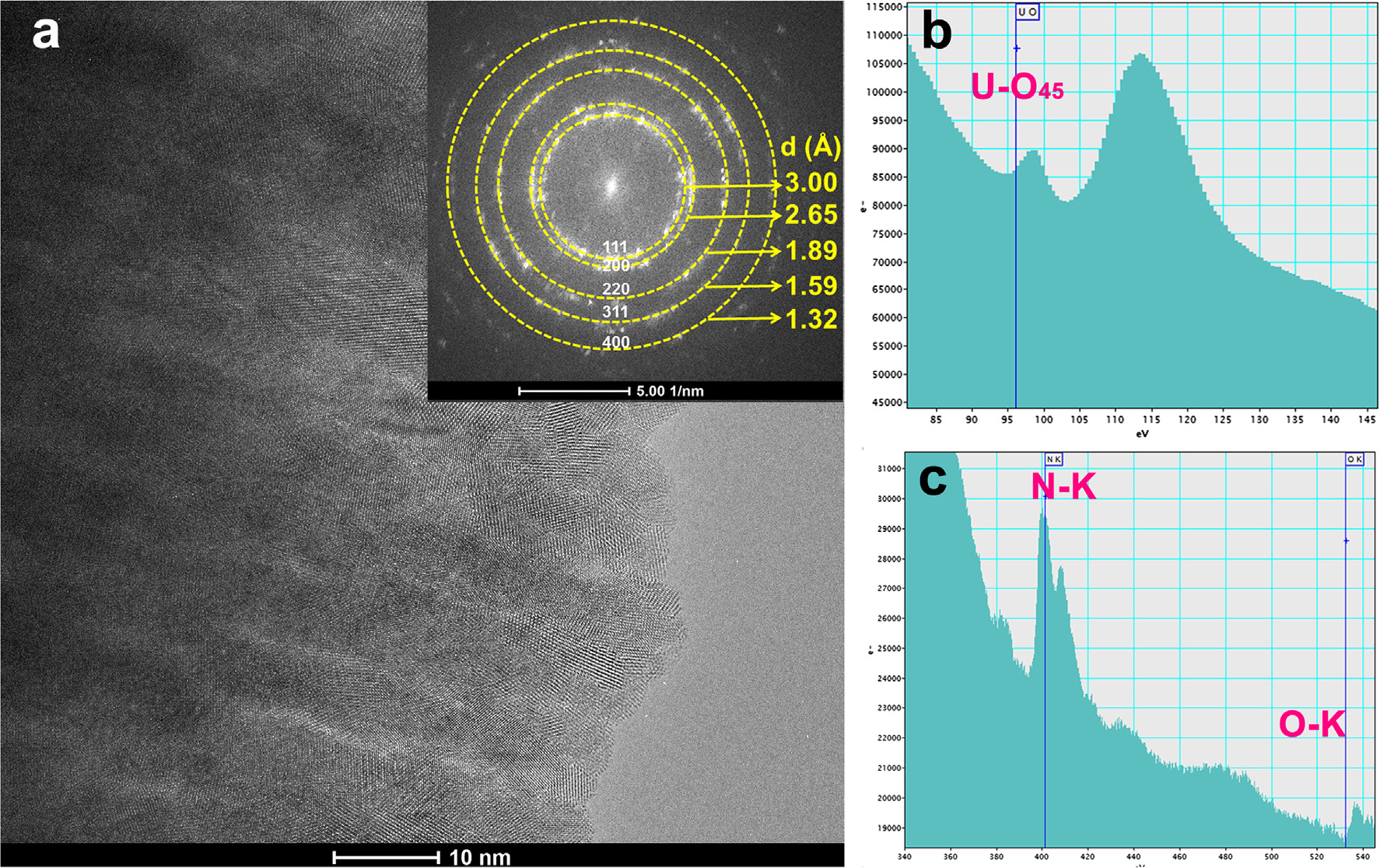}
\caption{(a) TEM image and (b,c) EELS elemental maps of particles obtained by crushing a UN$_{2-x}$ film. O and N coexist in the same particle, and the shell and core show a core-shell relationship \cite{Long2018}.}\label{fig:15}
\end{figure}

For sub-stoichiometric dinitride UN$_{2-x}$ films, the SEM observations show that the as-prepared film consists of a large number of nanocrystallites with a smooth, dense surface and a thickness of about 1.3 $\mu$m. Because the atomic numbers of oxygen and nitrogen are similar, the oxide layer is difficult to distinguish from the nitride matrix in secondary-electron images. After particles obtained by crushing the film were oxidised in room-temperature air, TEM images show that they form core-shell particles of irregular shape and varied orientation, with a grain size of 5--10 nm, as illustrated in Fig.~\ref{fig:15} \cite{Long2018}.

For ion-implantation-modified uranium surfaces, the morphology of implanted and unimplanted regions after years of storage in air was compared using OM, SEM and AFM. The unimplanted region is severely corroded, with a height difference of about 1.5 $\mu$m between the two regions measured by AFM, whereas the implanted region retains a bright, dense surface, showing that the nitride-modified layer almost completely blocks air corrosion \cite{Arkush2000}.

Taken together, the morphological evidence for room-temperature passivation is mutually consistent across powders, films and nitride-modified layers: the passive layers are all thin and dense. The films consist of nanocrystallites with a smooth, dense surface, the modified surface remains bright and flat even after years of storage, and the crushed particles show a core-shell structure with an oxide shell and a nitride core. The contrast between implanted and unimplanted regions directly demonstrates that it is this thin passive film that blocks air corrosion. Morphology and kinetics are mutually consistent: the dense, continuous passive layer ensures the self-limiting decay of the oxidation rate, while the local flaky spallation on the powder surface indicates that passivation is not uniformly distributed.

As regards the solid products, room-temperature oxidation generally stops at two-phase or ternary systems composed of nitrogen-containing oxides and UO$_2$.

\begin{figure}[t!]
\centering
\includegraphics[width=0.95\textwidth,height=0.6\textheight,keepaspectratio]{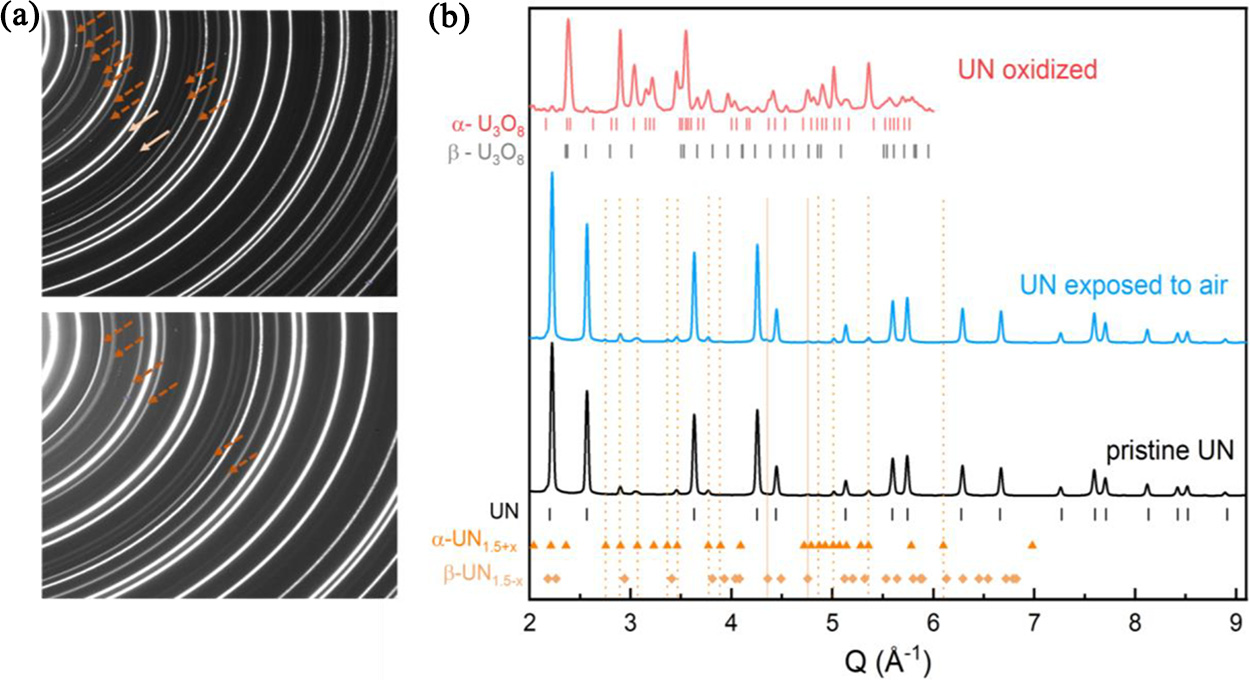}
\caption{(a) Two-dimensional and (b) one-dimensional synchrotron XRD of UN powder after 12 h of passivation in synthetic air at 300 K, revealing nitride diffraction of $\alpha$-U$_{2}$N$_{3+x}$ (orange dashed arrows and triangles) and $\beta$-U$_{2}$N$_{3-x}$ (peach solid arrows and diamonds) \cite{Goncharov2022}.}\label{fig:17}
\end{figure}

For powders, the oxygen uptake of the first stage indicates that the oxide layer formed is an amorphous layer containing U, N and O ions. Because nitrogen is hardly expelled, the actual thickness should exceed the 18 \AA calculated on the basis of UO$_2$ \cite{Ikawa1970}. Synchrotron XRD detected nitride diffraction peaks of $\alpha$-U$_{2}$N$_{3+x}$ and $\beta$-U$_{2}$N$_{3-x}$, showing that the passive layer retains nitride character, as illustrated in Fig.~\ref{fig:17} \cite{Goncharov2022}, a product feature that is mutually consistent with the in situ XRD study of the non-isothermal oxidation of UN powders \cite{Yaw2025}. XRD and Rietveld refinement show that room-temperature-oxidised UN is a two-phase system of coexisting UO$_2$ and U$_2$N$_3$, consistent with the layered oxidation mechanism illustrated in Fig.~\ref{fig:14}. XANES further indicates that UN oxidises at room temperature via an oxygen-mediated rather than a hydrolytic pathway. The EDS of the same sample shows that the N-K signal is consistently stronger than the O-K signal, indicating that oxidation is confined to the surface and that passivation is effective \cite{Uhlemann2026}.

For thin films, XPS was used to study the oxidation of hollow-cathode-sputtered UN films in room-temperature air. The intensity of the UN peak at 377.3 eV decreases while that of the uranium oxide peak at 380.3 eV increases, indicating that surface UN is progressively oxidised to UO$_2$ \cite{Wang2016a}. XRR, synchrotron XRD, TEM/EELS and XPS on (001) epitaxial UN films in air show that the oxidation product is an oxygen-rich UO$_{2+x}$ surface layer overlying a U$_2$N$_3$ intermediate layer, both of which maintain a topotactic relationship with the UN substrate. Quantitative analysis indicates that at least 66\% of the nitrogen released by oxidation is retained in the oxidation products and the U$_2$N$_3$ layer, showing that nitrogen retention is the key to passivation \cite{Bright2022}. The core-shell particles described above were analysed at the local atomic scale by TEM/SAED and HAADF-STEM/EELS, confirming that the oxide layer is the ternary compound UN$_x$O$_y$, which shares the CaF$_2$-type face-centred cubic lattice with the UN$_{2-x}$ matrix, with a lattice parameter of about 0.53 nm close to that of the matrix, the two differing only in the N/O ratio \cite{Long2018}. HAADF-STEM line scans show that, from the particle edge inward, the nitrogen signal first increases and then decreases, whereas the face-centred cubic arrangement of uranium atoms is unchanged from the edge to the interior, indicating that oxygen enters the UN$_{2-x}$ lattice as interstitial atoms or by partially substituting for nitrogen without distorting the uranium skeleton, as illustrated in Fig.~\ref{fig:15}.

XPS binding-energy shifts and AES depth profiling likewise confirm this ternary compound: the U 4f$_{7/2}$ peak shifts from 377.9 eV to 379.5 eV and the N 1s peak from 397.0 eV to 396.5 eV, reflecting the entry of oxygen into the nitride lattice as an electron acceptor \cite{Long2018}. In a study of UN$_{1.85}$ (UN$_{2-x}$) films exposed to air for 18 months using AES, XRD, SEM, XPS and Raman spectroscopy, the ternary compound UN$_x$O$_y$ was found, but higher uranium oxides such as U$_4$O$_9$ and UO$_{2+x}$ also appeared at the surface, and the structural model UN$_{1.85}$/UN$_{1.85+x}$/UN$_x$O$_y$/UO$_{2+x}$ was constructed \cite{Luo2020}. For U$_2$N$_{3+x}$O$_y$ films, the XPS study shows that UO$_3$ forms only in the outermost surface after several weeks of oxidation in oxygen and air, and that its barrier effect suppresses further cascade oxidation \cite{Luo2017}.

For surface nitride-modified layers, XPS showed that, over 3 weeks to 6 months in room-temperature air, the U 4f peak broadens toward higher binding energy and develops a shoulder, forming oxides with a higher oxygen content than UO$_2$, and that an oxidised nitrogen species at 399.4 eV appears after prolonged exposure \cite{Allen1988}. XRD confirmed that the unimplanted region forms UO$_2$ after storage in air, whereas the implanted region retains the nitride phase \cite{Arkush2000}. XPS revealed a layered structure with UO$_2$ at the surface and an oxygen-containing nitride in between, with only very slight corrosion \cite{Liu2013a}.

For dense pellets, XPS depth profiling on a UN pellet naturally oxidised in room-temperature air yielded the oxidation sequence UN$\rightarrow$UN$_{1-x}$O$_y$$\rightarrow$UO$_x$N$_y$/UO$_{2-x}$N$_y$$\rightarrow$UO$_2$$\rightarrow$U$_3$O$_8$: the surface layer is UO$_2$ with possibly a trace of U$_3$O$_8$, followed inwards successively by UO$_x$N$_y$/UO$_{2-x}$N$_y$ and UN$_{1-x}$O$_y$, with unoxidised UN innermost \cite{Xu2026}. The composition gradient revealed by depth profiling is smooth, from which it can be inferred that the room-temperature oxide layer is thin, tens of nanometres thick, and dense, without cracks. The interference of spallation and intergranular cracking (common in high-temperature oxidation) can therefore be ruled out. The presence of UN$_{1-x}$O$_y$ and a trace of U$_3$O$_8$, meanwhile, directly shows that the degree of oxidation decreases progressively from the surface inward.

Taken together, the solid products of room-temperature oxidation, whether powders, films, nitride-modified layers or pellets, share nitrogen retention as their common feature. Nitrogen is either retained in the amorphous or nitride phase or preserved as U-N-O ternary compounds, and pure UO$_2$ appears only in the outermost surface, in sharp contrast to the U$_3$O$_8$ final product of non-isothermal oxidation described in Section~\ref{sec:3.1} and of elevated-temperature isothermal oxidation in Section~\ref{sec:3.2.1}.

Table~\ref{tab:6} summarises the key results of these room-temperature oxidation and passivation studies.

\begin{table}[b!]
\centering
\caption{Summary of room-temperature oxidation and passivation studies of uranium nitrides}\label{tab:6}
\resizebox{\textwidth}{!}{%
\begin{threeparttable}
\small
\begin{tabular}{l l l l l l }
\toprule
Reference & Sample & Atmosphere & Temperature & Time & Solid products \\
\midrule
Ref.~\citenum{Ikawa1970} & UN powder & oxygen & RT & --- & amorphous layer containing U, N and O \\
Ref.~\citenum{Goncharov2022} & UN powder & synthetic air or air & 300 K/RT & 12 h & UO$_2$, $\alpha/\beta$-U$_2$N$_{3}$ \\
Ref.~\citenum{Uhlemann2026} & UN powder & air (40\% RH) & 296 K & --- & UO$_2$, $\alpha$-U$_2$N$_3$ \\
Ref.~\citenum{Wang2016a} & UN film & air & RT & --- & UO$_2$ \\
Ref.~\citenum{Long2018} & UN$_{2-x}$ film & air & RT & 24 h & UN$_x$O$_y$ \\
Ref.~\citenum{Luo2020} & UN$_{2-x}$ film & air & RT & 18 months & UN$_x$O$_y$, surface U$_4$O$_9$ and UO$_{2+x}$ \\
Ref.~\citenum{Bright2022} & UN film & air (35\% RH) & RT & --- & UO$_{2+x}$, U$_2$N$_3$ intermediate layer \\
Ref.~\citenum{Luo2017} & U$_2$N$_{3+x}$O$_y$ film & air or oxygen & RT & several weeks & UO$_3$ \\
Ref.~\citenum{Allen1988} & UN-modified layer & air & RT & 3 weeks to 6 months & oxides with higher oxygen content than UO$_2$, oxidised nitrogen species \\
Ref.~\citenum{Arkush2000} & U$_2$N$_3$-modified layer & air (40-60\% RH) & RT & 3--5 years & --- \\
Ref.~\citenum{Liu2013a} & U$_2$N$_3$-modified layer & air & RT & --- & UO$_2$, oxygen-containing nitride \\
Ref.~\citenum{Long2015} & UN$_{2-x}$-modified layer & air & RT & 6 months & --- \\
Ref.~\citenum{Xu2026} & UN pellet & air & RT & --- & UO$_2$ (with trace U$_3$O$_8$), UO$_x$N$_y$, UN$_{1-x}$O$_y$ \\
\bottomrule
\end{tabular}
\end{threeparttable}
}
\end{table}

\subsection{Vacuum and Low Oxygen Partial Pressure}\label{sec:3.3}

Under vacuum and low oxygen partial pressure, the supply of oxygen is severely restricted and the oxidation rate of uranium nitrides is far lower than in air or oxygen. Such conditions are therefore often used to separate the intrinsic decomposition behaviour of uranium nitrides from their surface-oxidation processes and to provide interfacial-reaction information on the initial stage of oxidation. The objects covered in this section include UN powders \cite{McLaren1965,Javed1972}, UN pellets \cite{Osawa1969}, UN single crystals \cite{Sole1968}, nitride films \cite{Lu2016,Lu2018,Luo2018,Luo2020,Luo2020a} and nitride-modified layers \cite{Allen1988,Liu2013a,Luo2013,Zhong2020}. The techniques employed span gravimetry, TEM, ED, XRD, chemical analysis, OM, GC, MS, AES, XPS and Raman spectroscopy, and the key conclusions are embodied in the solid-product analysis and the structural model of the oxide layer.

In terms of kinetics, oxidation at low oxygen partial pressure generally manifests as a staged process closely tied to the oxygen exposure, unlike the continuous rapid oxidation in air or oxygen. For powders, the room-temperature storage of UN powder in glovebox argon containing about 6 ppm O$_2$ and 2 ppm H$_2$O was followed by gravimetry. An 8 g sample gained only about 0.39\% in total after 1000 h, with 0.06\% at 115 h and 0.27\% at 530 h \cite{McLaren1965}. The gain over the first 500 h was almost proportional to time, after which the rate dropped markedly \cite{McLaren1965}. This behaviour, approximately linear at first and then slowing, appears even at ppm-level oxygen partial pressures, indicating that slow oxidation of the UN surface is non-negligible even at very low oxygen potentials \cite{McLaren1965}. Likewise, even in a reducing atmosphere, i.e. at a controlled oxygen partial pressure below the UO$_2$ formation threshold (an H$_2$--H$_2$O mixture) with the uranium activity held at unity, oxygen was still observed to enter the UN lattice to form a solid solution \cite{Javed1972}. For pellets, stepwise heat treatment at 800--1800 $^{\circ}$C in a vacuum containing free oxygen was carried out. Weak UO$_2$ diffraction appeared from 1200 $^{\circ}$C, but gas release below 1600 $^{\circ}$C was minimal \cite{Osawa1969}. Above 1600 $^{\circ}$C the release of N$_2$ increased abruptly while UN decomposed into U and N$_2$, and at 1800 $^{\circ}$C precipitated uranium metal could already be detected at the grain boundaries \cite{Osawa1969}.

The film and nitride-modified-layer systems provide a finer dose-response relationship: these studies use Langmuir (L) dosing to control the O$_2$ exposure, employ mainly in situ XPS and AES, and are closely tied to the product analysis described below.

Morphologically, the oxide layers formed at low oxygen partial pressure are generally thin and dense, appearing mostly as a continuous coverage rather than island growth, and their layered structure can be observed directly by microscopy. For pellets, the OM observations show that the UO$_2$ formed in UN precipitates as fine white bands within grains and at grain boundaries. At 1800 $^{\circ}$C, white lines of metallic uranium precipitated along grain boundaries are visible in the sample, accompanied by grain growth, in agreement with the kinetic study \cite{Osawa1969}.

As regards the solid products, oxidation under vacuum and low oxygen partial pressure yields nitrogen-containing oxides and nitrogen-oxygen ternary compounds, and the degree of nitrogen retention depends on the initial nitrogen content and the accessibility of oxygen.

For powders, at 1600--1900 $^{\circ}$C under a controlled oxygen partial pressure below the UO$_2$ formation threshold (an H$_2$--H$_2$O mixture), with the uranium activity held at unity, oxygen can enter the UN lattice to form a U(N,O) solid solution (U(N$_{0.93}$O$_{0.07}$)) with a solubility of about 4400 ppm (about 3.5 at.\%) at 1600 $^{\circ}$C. The lattice constant increases from 4.8891 \AA for pure UN to 4.8925 \AA \cite{Javed1972}. Above 1600 $^{\circ}$C the solubility decreases slightly \cite{Javed1972}. This solid solution, in which nitrogen is partly replaced by oxygen, corresponds to the UN$_{1-x}$O$_y$ observed in room-temperature air oxidation \cite{Xu2026}, indicating that oxygen dissolution is one of the initial steps of UN oxidation.

For single crystals, Sole and Van Der Walt observed by TEM and ED that the surface of a UN single crystal is initially covered by an epitaxial layer coherent with the substrate. On heating to about 700 $^{\circ}$C in the electron microscope, the UN diffraction spots gradually disappear, the U$_2$N$_{3}$ spots first strengthen and then vanish, while the UO$_2$ spots strengthen in step. The oxide layer therefore grows epitaxially in situ on the substrate surface \cite{Sole1968}. This epitaxial sandwich layering is consistent with the results for single-crystal UN oxidised in air or oxygen \cite{Dell1966}, and its topological relationship is illustrated in Fig.~\ref{fig:14} \cite{Bright2022}.

For thin films, in situ microkinetics based on product analysis gives an oxidation picture that evolves with nitrogen content.

For metallic uranium, in situ AES confirms that UO$_2$ forms at the surface after a 10$^{5}$ L O$_2$ exposure, with an oxide-layer thickness of about 7 nm \cite{Lu2016}. The low-nitrogen end is similar: UN$_{0.1}$ and UN$_{0.23}$, mixed U and UN phases, likewise give UO$_2$ as the main product. UN$_{0.23}$ forms an oxide layer (about 8 nm) dominated by UO$_2$ with a small amount of UN$_x$O$_y$ \cite{Lu2016}, whereas the oxidation of UN$_{0.1}$ proceeds in three stages: UO$_{2-x}$ forms in the 0--5 L stage, further oxidation to near-stoichiometric UO$_2$ occurs in the 10--50 L stage, and near-stoichiometric UO$_2$ together with nitrogen-rich UO$_{2-x}$N$_y$ forms in the 150--2000 L stage. Moreover, after the oxygen supply is cut off both UO$_{2-x}$ and UO$_{2-x}$N$_y$ reduce spontaneously in ultra-high vacuum, indicating that the formation of these intermediate phases requires a continuous supply of oxygen \cite{Luo2020a}.

For UN (UN$_{0.68}$), the in situ XPS \cite{Luo2018} shows that a UO$_{2-x}$ signal at 380.7 and 391.5 eV appears after only 1 L exposure, that by 120 L the surface is almost completely oxidised, and that UO$_{2-x}$, UO$_2$ and UO$_{2-x}$N$_y$ coexist at the surface. The AES study yields an oxide layer (about 16 nm) dominated by UO$_2$ with a small amount of UN$_x$O$_y$ \cite{Lu2016}.

For U$_2$N$_3$ (UN$_{1.66}$), the AES transition lines of UN$_x$O$_y$ were identified for the first time, and its oxide layer is only about 6 nm, the thinnest among all nitrogen contents \cite{Lu2016}. The in situ XPS shows that a U-N-O ternary compound and N-O species form, with the ternary peak reaching a maximum at 10 L and then weakening and broadening toward higher binding energy. Once the oxygen content in the U-N-O ternary phase saturates, the reaction proceeds to the next, more oxygen-rich stage until nitrogen is completely displaced, with UO$_3$ or U$_4$O$_9$ and other higher oxides expected as the final products \cite{Luo2018}. Vacuum heat treatment further shows that this surface phase transforms reversibly between UN$_x$O$_y$ and UO$_2$, with 573 K as the boundary: above 573 K the nitrogen atoms released by decomposition of the subsurface layer diffuse outward and re-nitrogenate the surface \cite{Lu2018}.

For UN$_{2-x}$ (UN$_{1.85}$), the O/U ratio rises rapidly before 30 L and then slows markedly, and after a 2000 L exposure the surface composition can be approximated as U$_3$NO$_7$. Its oxide layer can be described by a three-layer model: the outermost layer is a coexistence of U$_4$O$_9$, UO$_{2+x}$ and UO$_2$, the middle is a U-N-O ternary-compound layer with increasing N content, and the interface side is nitrogen-rich UN$_{1.85+x}$ \cite{Luo2020}. In addition, the oxynitride film UN$_{1.42}$O$_{0.23}$ remains stable under vacuum heat treatment up to 573 K, and after initial oxidation its surface is a mixed phase of UN$_x$O$_y$ and UO$_2$ \cite{Lu2018}.

The initial oxidation of surface nitride-modified layers, unlike that of thin films, saturates within a smaller dose: the in situ XPS \cite{Liu2013a}, for example, shows that O$_2$ adsorption on the nitride-layer surface saturates at about 10 L. Metallic uranium is highly reactive and forms UO$_2$ within 16 h at 10$^{-11}$ Torr, whereas under the same conditions a UN-modified layer produced by fast-atom-beam bombardment shows no appreciable change in XPS binding energy after 4 days \cite{Allen1988}. The low-oxygen-partial-pressure oxidation study of a laser-nitrided UN-modified layer \cite{Zhong2020} shows a product sequence, from the surface inward, of UO$_{2-x}$N$_y$, UN$_x$O$_y$, UN$_{1-x}$O$_y$, UN and finally metallic uranium. The U$_2$N$_3$ (UN$_{1.5}$) nitride layer adopts, after oxidation, an oxide-layer/nitrogen-rich-layer/nitride-layer sandwich structure with the oxide layer thinner than 5 nm \cite{Luo2013}.

\begin{figure}[t!]
\centering
\includegraphics[width=0.99\textwidth,height=0.6\textheight,keepaspectratio]{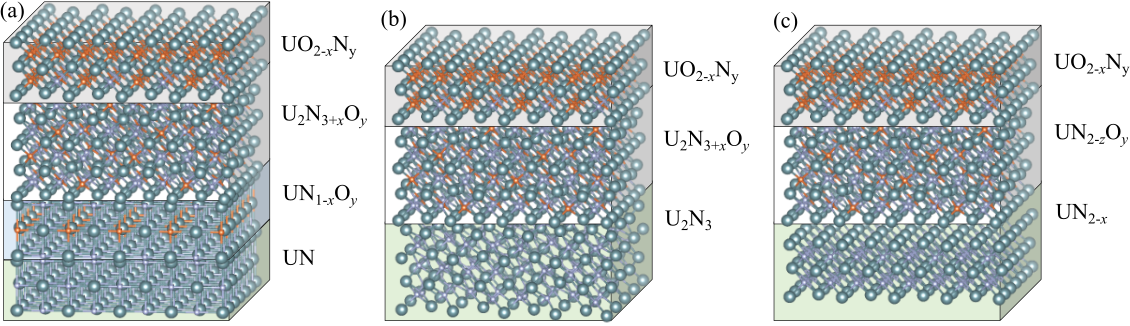}
\caption{Schematic of the oxide-layer structural model of uranium nitrides: (a) UN, (b) U$_2$N$_3$ and (c) UN$_{2-x}$.}\label{fig:18}
\end{figure}

Combining the above fine characterisation under vacuum and low oxygen partial pressure, the oxide-layer structural model for uranium nitrides can be summarised, as illustrated in Fig.~\ref{fig:18}. This model is one of the main results of this review, extending the classical sandwich model to successive U-N-O ternary compounds. For UN, from the inside outward, the sequence is UN, NaCl-type UN$_{1-x}$O$_y$, Mn$_2$O$_3$-type U$_2$N$_{3+x}$O$_y$ with a pseudo-fluorite subcell and CaF$_2$-type UO$_{2-x}$N$_y$. For U$_2$N$_3$, it is U$_2$N$_3$, Mn$_2$O$_3$-type U$_2$N$_{3+x}$O$_y$ with a pseudo-fluorite subcell and CaF$_2$-type UO$_{2-x}$N$_y$. For UN$_{2-x}$, it is UN$_{2-x}$, CaF$_2$-type UN$_{2-z}$O$_y$, with $z > x$, and CaF$_2$-type UO$_{2-x}$N$_y$. Strict epitaxial relationships are maintained between the phases.

The role of the U-N-O ternary compound in oxidation can be summarised as follows: partial substitution of O sites by N atoms produces nitrogen-containing oxides that modify the defect structure and oxygen-diffusion barrier of the oxide layer. In addition, the U-N-O phase is itself the intermediate state in the transformation of UN into UO$_2$, and its stability and N/O ratio determine the protective ability of the passive layer.

Table~\ref{tab:7} summarises the key results of these vacuum/low-oxygen-partial-pressure oxidation studies.

\begin{table}[b!]
\centering
\caption{Summary of oxidation studies of uranium nitrides under vacuum/low oxygen partial pressure}\label{tab:7}
\resizebox{\textwidth}{!}{%
\begin{threeparttable}
\small
\begin{tabular}{l l l l l l }
\toprule
Reference & Sample & Atmosphere & Partial pressure & Temperature & Solid products \\
\midrule
Ref.~\citenum{McLaren1965} & UN powder & argon (6 ppm O$_2$, 2 ppm H$_2$O) & $\sim$ 0.6 Pa + $\sim$ 0.2 Pa & RT & --- \\
Ref.~\citenum{Javed1972} & UN powder & controlled low oxygen partial pressure (H$_2$--H$_2$O) & below the UO$_2$ formation threshold & 1600--1900 $^{\circ}$C & U(N,O) solid solution \\
Ref.~\citenum{Osawa1969} & UN pellet & vacuum (containing free oxygen) & --- & 800--1800 $^{\circ}$C & UO$_2$, U + N$_2$ released by UN decomposition \\
Ref.~\citenum{Sole1968} & UN single crystal & vacuum & --- & RT--700 $^{\circ}$C & U$_2$N$_{3+x}$, UO$_2$ \\
Ref.~\citenum{Lu2016} & UN$_{0,0.23,0.68,1.66}$ films & oxygen & $6.5\times10^{-6}$ Pa & RT & UO$_2$ (U, UN$_{0.23}$, UN$_{0.68}$), UN$_x$O$_y$ (UN$_{1.66}$) \\
Ref.~\citenum{Lu2018} & UN$_{1.66}$ (U$_2$N$_3$), UN$_{1.42}$O$_{0.23}$ films & vacuum (containing free oxygen) & $6.5\times10^{-7}$ Pa & RT--773 K & UN$_x$O$_y$ $\leftrightarrow$ UO$_2$ (reversible) \\
Ref.~\citenum{Luo2018} & UN$_{0.68,1.66}$ films & oxygen & $5\times10^{-8}$ mbar & RT & UO$_{2-x}$N$_y$ (UN$_{0.68}$), U-N-O ternary compound and N-O species (UN$_{1.66}$) \\
Ref.~\citenum{Luo2020} & UN$_{1.85}$ film & oxygen & $5\times10^{-8}$ mbar & RT & uranium oxides/U-N-O ternary compound/UN$_{1.85+x}$ \\
Ref.~\citenum{Luo2020a} & UN$_{0.1}$ film & oxygen & $5\times10^{-8}$--10$^{-7}$ mbar & RT & UO$_{2-x}$N$_y$, U$_2$N$_3$O$_y$ intermediate \\
Ref.~\citenum{Allen1988} & UN-modified layer & vacuum (containing free oxygen and water) & 10$^{-11}$ Torr & RT & UO$_2$ \\
Ref.~\citenum{Zhong2020} & UN-modified layer & oxygen or vacuum & $4.2\times10^{-8}$ mbar, $10^{-4}$ Pa & RT, 423 K & UO$_{2-x}$N$_y$, UN$_x$O$_y$ \\
Ref.~\citenum{Liu2013a} & U$_2$N$_3$-modified layer & oxygen & $5\times10^{-6} - 10^{-5}$ Pa & RT & U$_2$N$_3$O$_{0.6}$, UO$_2$ \\
Ref.~\citenum{Luo2013} & UN$_{1.5}$ nitride layer & oxygen & $1.33\times10^{-3}$ Pa & RT & UO$_x$N$_y$, nitrogen-rich layer with high N/U \\
\bottomrule
\end{tabular}
\end{threeparttable}
}
\end{table}

\subsection{Humid Air}\label{sec:3.4}

In humid air with a relatively high relative humidity (above about 60\% RH), the participation of water vapour mainly promotes surface oxidation and accelerates corrosion without significantly changing the solid oxidation products. For example, the heating oxidation of arc-melted UN single crystals at 573--973 K \cite{Bugl1964b} shows that the solid oxidation product is U$_{3}$O$_{8}$ in both water-saturated air and pure oxygen. This section focuses on the corrosion resistance of surface nitride-modified layers in humid and hot-humid air, with the relevant techniques spanning SEM, OM, XRD, AES and XPS.

The study of ion-implanted nitride-modified layers in humid air at 70\% RH and 343 K shows that the unmodified uranium surface rapidly develops an oxide scale that breaks down after 10 days, whereas the modified sample switches to a pitting mechanism. The corroded area of the high-dose-implanted sample is only 1.5\% at 35 days and 4\% at 125 days \cite{Ayral1992}. The observations of RF-plasma-nitrided and ion-implanted U$_{2}$N$_{3}$-modified layers in humid air at 90\% RH show that the modified sample shows only corrosion pits after one month and no spallation within three months, whereas unmodified uranium metal forms oxide scales within a few days and spalls off after two weeks \cite{Raveh1996}. The study of plasma-immersion-ion-implanted U$_{2}$N$_{3}$-modified layers shows that in humid air at 50--65\% RH and 288--298 K the modified sample retains its metallic lustre with only about 1 $\mu$m micro-pits, whereas in hot-humid air at 85--95\% RH and 353--373 K the oxygen concentration of the modified sample increases by only about 5\% (compared with an oxide layer of several micrometres on the non-nitrided sample). XPS shows that nitriding markedly suppresses the surface hydrolysis reaction \cite{Long2010}. The study of pulsed-laser-nitrided modified layers in humid air at room temperature, 70\% RH, and hot-humid air at 363 K, 95\% RH, shows that the surface of the oxide layer is composed of UO$_2$. The surface oxide layer on the modified sample stops growing after 2 months with a thickness of no more than 10 nm at room temperature or 80 nm at 363 K, whereas the surface oxide layer on metallic uranium grows continuously \cite{Zhang2010}.

These results indicate that oxidation in high-RH humid air is still an oxygen-diffusion-controlled process, that water vapour promotes surface oxidation and accelerates corrosion, and that the nitride-modified layer can significantly suppress oxidation and pitting. Table~\ref{tab:8} summarises the key results of these humid-air oxidation studies.

\begin{table}[b!]
\centering
\caption{Summary of oxidation studies of uranium nitrides in humid air}\label{tab:8}
\resizebox{\textwidth}{!}{%
\begin{threeparttable}
\small
\begin{tabular}{l l l l l l }
\toprule
Reference & Sample & Atmosphere & RH & Temperature & Oxidation/corrosion characteristics \\
\midrule
Ref.~\citenum{Ayral1992} & UN+U$_{2}$N$_{3}$-modified layer (ion implantation) & humid air & 70\% & 343 K & only pitting on the modified sample, oxide-scale breakdown on the unmodified sample \\
Ref.~\citenum{Raveh1996} & U$_{2}$N$_{3}$-modified layer (plasma nitriding, ion implantation) & humid air & 90\% & RT & corrosion pits, no spallation for three months \\
Ref.~\citenum{Long2010} & U$_{2}$N$_{3}$-modified layer (plasma immersion ion implantation) & humid air & 50--65\% & 288--298 K & metallic lustre, about 1 $\mu$m micro-pits \\
Ref.~\citenum{Long2010} & U$_{2}$N$_{3}$-modified layer (plasma immersion ion implantation) & hot-humid air & 85--95\% & 353--373 K & oxygen concentration in the modified layer increases by only 5\%, while the oxide layer of the non-nitrided sample reaches several $\mu$m \\
Ref.~\citenum{Zhang2010} & UN-modified layer (pulsed laser nitriding) & humid air & 70\% & RT & oxide layer stops growing after 2 months, thickness $\leq$ 10 nm \\
Ref.~\citenum{Zhang2010} & UN-modified layer (pulsed laser nitriding) & hot-humid air & 95\% & 363 K & corrosion rate significantly reduced, oxide-layer thickness $\leq$ 80 nm \\
\bottomrule
\end{tabular}
\end{threeparttable}
}
\end{table}

\subsection{Carbon Dioxide and Nitrogen Oxides}\label{sec:3.5}

Carbon dioxide is a relevant medium in gas-cooled-reactor and reprocessing atmospheres. Antill and Myatt observed linear kinetics (except at 500 $^{\circ}$C) in the isothermal oxidation of UN pellets in CO$_{2}$ at 500 to 1000 $^{\circ}$C and 1 atm, with the rate constant increasing with temperature. Besides the oxide layer, the solid products at 700 and 1000 $^{\circ}$C include a 10--400 $\mu$m U$_{2}$N$_{3}$ intermediate layer between the UN and the oxide layer, consistent with the sandwich structure observed in oxygen oxidation, illustrated in Fig.~\ref{fig:14}. The overall reactions were proposed to be 3UN + 2CO$_{2}$ $\rightarrow$ UO$_{2}$ + U$_{2}$N$_{3}$ + 2CO and 2UN + 4CO$_{2}$ $\rightarrow$ 2UO$_{2}$ + N$_{2}$ + 4CO \cite{Antill1966}. TGA was also used to study the weight-gain behaviour of UN in dry CO$_{2}$ \cite{Keller1963b}. Compared with oxygen, CO$_{2}$ has a lower oxygen chemical potential, so the oxidation product is dominated by UO$_{2}$ and the U$_{2}$N$_{3}$ intermediate layer is markedly retained.

Oxidation/nitration conversion in nitrogen-oxide atmospheres serves the reprocessing of nitride spent nuclear fuel. The voloxidation of UN pellets in dry NO$_{x}$-air at 403 to 675 K was studied \cite{Kulyukhin2019}. The conversion of UN to water-soluble compounds is highest at 565 K (about 82.6\%), giving $\varepsilon$-UO$_{3}$ and UO$_{2}$(NO$_{3}$)$_{2}\cdot n$H$_{2}$O, which after water treatment form a yellow solution and an insoluble red precipitate UO$_{3}$ $\cdot$ 0.8H$_{2}$O. At 675 K, however, the conversion drops to about 12\%, giving U$_{3}$O$_{8}$ and UO$_{3}$ $\cdot$ 0.8H$_{2}$O \cite{Kulyukhin2019}. In nitrating atmospheres such as NO$_{x}$-H$_{2}$O (steam)-air and HNO$_{3}$ (steam)-air (298--423 K), UN is converted to water-soluble compounds such as uranyl nitrate and hydroxyuranyl nitrate, and the gaseous products contain CO$_{2}$, N$_{2}$O, N$_{2}$O$_{4}$ and NO$_{2}$, with NO not detected \cite{Kulyukhin2019a}. NO$_{x}$ oxidation can achieve conversion at temperatures below those of classical voloxidation, but the nitrogen of UN is released as N$_{2}$ or nitrogen oxides, so the recovery of $^{15}$N requires attention, as discussed in Section~\ref{sec:5}.

\subsection{Summary}\label{sec:3.6}

Summarising the non-isothermal oxidation of powders, microspheres, pellets and single crystals in air or oxygen: macroscopically, the oxidation weight-gain curve of UN is generally sigmoidal, and the rapid-reaction temperature range is narrow for powders, microspheres and highly porous pellets but wide for low-porosity pellets and single crystals. The oxidation onset temperature generally increases with sample densification and is influenced by multiple factors such as specific surface area, porosity and density, grain size and oxygen partial pressure. The exothermic region of the heat-release curve, the interval of oxygen consumption and the interval of nitrogen release all correspond to the rapid-reaction temperature range. Morphologically, powders agglomerate slightly after oxidation, microspheres retain their shape but crush easily, pellets undergo intergranular cracking and spallation and then disintegration and even pulverisation, and single crystals oxidise slowly and eventually fragment. As for the products, the final gaseous product is N$_2$, and the final solid products of oxidised UN and U$_2$N$_3$ are U$_3$O$_8$ and UO$_2$ respectively, consistent with Eqs.~\eqref{for:1} and~\eqref{for:2}.

Summarising the elevated-temperature isothermal oxidation of powders, pellets, single crystals and surface nitride-modified layers: macroscopically, the form of the weight-gain curve varies with the sample form, and both the curve forms and the activation-energy data are highly scattered, so that no unified rate expression yet exists. Morphologically, numerous parallel layered cracks form beneath the oxidation front on the pellet surface, with oxygen penetrating deep into the interior along them. The nitride-modified layer gradually cracks, spalls and even pulverises from the quench-stress grooves. As for the products, the gaseous product is N$_2$, and the final products of powders, pellets and single crystals are usually U$_3$O$_8$, consistent with non-isothermal oxidation, whereas the final product of nitride-modified layers is UO$_2$ because of the lower oxidation temperature. The intermediate products include UO$_2$, U$_2$N$_3$, UO$_2$(N), U$_2$N$_3$(O), UO$_{2+x}$N$_y$, UN$_x$O$_y$ and the U(N,O) solid solution. Notably, single-crystal oxidation yields an epitaxially oriented sandwich layering, UN/U$_2$N$_3$/UO$_2$, with oxidation driven by the inward diffusion of oxygen through the UO$_2$ layer.

Room-temperature air oxidation and vacuum/low-oxygen-partial-pressure oxidation both constitute self-limiting oxidation under mild conditions. Kinetics-wise, the common feature of room-temperature oxidation is an extremely fast initial stage followed by rapid decay to a near standstill, whereas under vacuum and low oxygen partial pressure oxidation proceeds in stages scaled by the Langmuir dose. Morphologically, the passive layers are all thin and dense, and it is precisely this thin passive film that blocks air corrosion. As regards the products, both share nitrogen retention as their common feature: nitrogen is either retained in the amorphous or nitride phase or preserved as U-N-O ternary compounds, and pure UO$_2$ appears only in the outermost surface, in sharp contrast to the U$_3$O$_8$ final product of high-temperature oxidation. The oxide-layer structure can be unified as the epitaxial sequence UN$\rightarrow$UN$_{1-x}$O$_y$$\rightarrow$U$_2$N$_{3+x}$O$_y$$\rightarrow$UO$_{2-x}$N$_y$, as illustrated in Fig.~\ref{fig:18}, which constitutes the layered structural model that is one of the main results of this review.

The remaining two subsections discuss humid air and special atmospheres, respectively. In humid air, water vapour promotes surface oxidation and accelerates corrosion without significantly changing the solid oxidation products. The studies focus on surface nitride-modified layers, which can significantly suppress oxidation and pitting and keep the oxide-layer thickness limited over the long term. Carbon dioxide and nitrogen-oxide atmospheres correspond to gas-cooled-reactor storage and reprocessing scenarios, respectively: CO$_2$ has a lower oxygen chemical potential, so the products are dominated by UO$_2$ with the U$_2$N$_3$ intermediate layer markedly retained, whereas in nitrogen-oxide atmospheres UN is converted at relatively low temperature to water-soluble compounds such as $\varepsilon$-UO$_3$ and uranyl nitrate.

\section{Hydrolysis in Steam}\label{sec:4}

The reaction of uranium nitrides with steam is termed hydrolysis, and it is the most closely watched and most critical chemical process for their application as ATF in LWRs. Steam-hydrolysis studies cover many sample forms: powders, microspheres, pellets, single crystals and surface nitride-modified layers. The early work on powders and single crystals \cite{Dell1967,Sugihara1969} established the reaction equations and product characteristics of hydrolysis, the microsphere study \cite{RamaRao1991} provided kinetics for particulate forms, the engineering-oriented pellet studies are by far the most extensive, and the surface nitride-modified layers concern low-temperature protection. The following sections discuss the hydrolysis of powders, microspheres, pellets, single crystals and nitride-modified layers in that order of sample form, and Section~\ref{sec:4.6} provides a summary.

\subsection{Powders}\label{sec:4.1}

Systematic studies of the steam hydrolysis of UN powders began in the 1960s, and the hydrolysis reaction equations were established at that time. The techniques employed include TGA, ammonia titration, XRD, MS, GC and chemical analysis \cite{Dell1967,Antill1966,Sugihara1969,SalataBarnett2023}. The isothermal hydrolysis of UN powders in steam was studied in detail, and two parallel reactions were proposed \cite{Dell1967,Antill1966}:

\begin{equation}\label{for:3}
\mathrm{UN} + 2\mathrm{H}_2\mathrm{O} \rightarrow \mathrm{UO}_2 + \mathrm{NH}_3 + \tfrac{1}{2}\mathrm{H}_2 \tag{3}
\end{equation}

\begin{equation}\label{for:4}
\mathrm{3UN} + 2\mathrm{H}_2\mathrm{O} \rightarrow \mathrm{UO}_2 + \mathrm{U}_2\mathrm{N}_3 + 2\mathrm{H}_2 \tag{4}
\end{equation}

The former is ``complete hydrolysis'', in which nitrogen is released entirely as ammonia. The latter is ``partial hydrolysis'', in which some nitrogen is retained in the U$_{2}$N$_{3}$ intermediate phase. The hydrolysis of U$_{2}$N$_{3}$ (UN$_{1.73}$) itself is \cite{Dell1967}:

\begin{equation}\label{for:5}
\mathrm{U}_2\mathrm{N}_3 + 4\mathrm{H}_2\mathrm{O} \rightarrow 2\mathrm{UO}_2 + \tfrac{8}{3}\mathrm{NH}_3 + \tfrac{1}{6}\mathrm{N}_2 \tag{5}
\end{equation}

Compared with oxidation in air, steam hydrolysis differs in three essential respects. First, the final oxide is UO$_{2}$ rather than U$_{3}$O$_{8}$, a consequence of the low oxygen chemical potential of water together with the H$_{2}$ product. Second, the gaseous products are NH$_{3}$ and H$_{2}$, with no N$_{2}$, for complete hydrolysis of UN. Third, the U$_{2}$N$_{3}$ that forms does not react further under some experimental conditions, whereas in oxidation it is only an intermediate phase.

\begin{figure}[t!]
\centering
\includegraphics[width=0.85\textwidth,height=0.6\textheight,keepaspectratio]{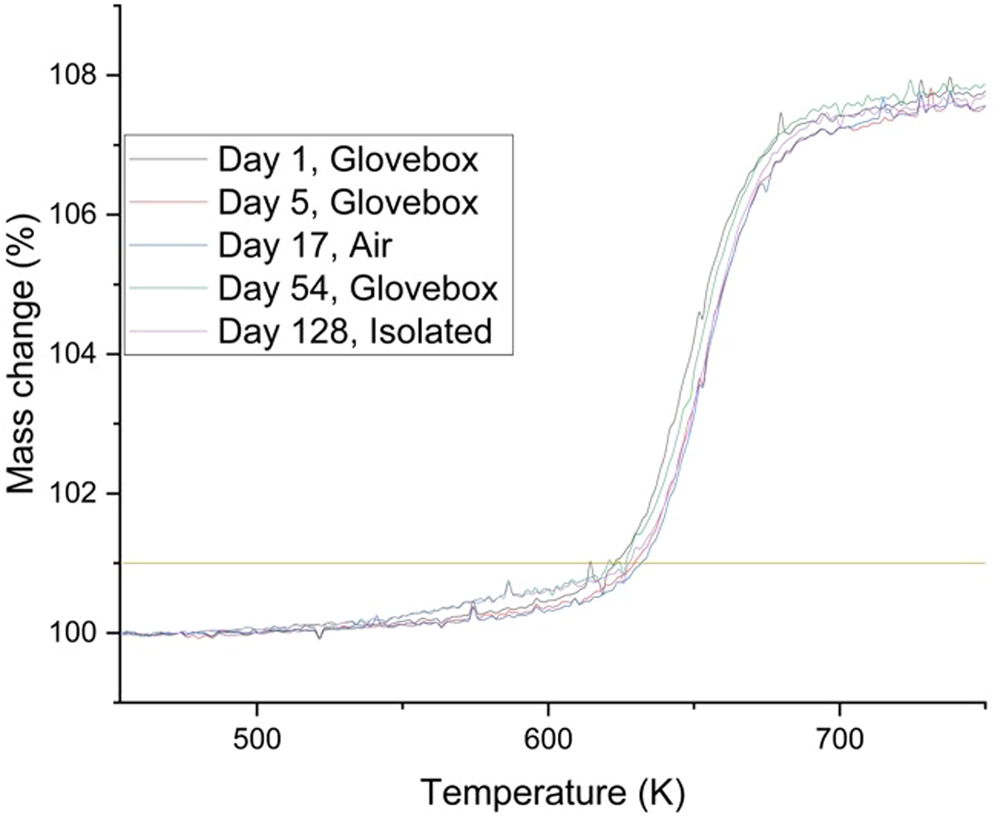}
\caption{Weight-gain curve for the non-isothermal hydrolysis of UN powder in Ar + 26.2\% H$_{2}$O \cite{SalataBarnett2023}. The onset temperature here, about 627 K, is defined by a 1\% weight gain.}\label{fig:19}
\end{figure}

In terms of macroscopic kinetics, the weight-gain curve for non-isothermal hydrolysis of UN is likewise sigmoidal, as illustrated in Fig.~\ref{fig:19}, with an onset temperature of about 627 K that is essentially independent of the powder's storage environment \cite{SalataBarnett2023}. Relative to oxidation, the curve type and its independence of storage environment are the same, and only the onset temperature is higher. Sugihara and Imoto \cite{Sugihara1969} determined, on the basis of GC detection of gaseous products, that the onset temperature of non-isothermal hydrolysis of UN and U$_{2}$N$_{3}$ powders is about 523 K.

There is only a single study of the isothermal hydrolysis of powders \cite{Dell1967}, in which the UN weight-gain curve is again sigmoidal. The activation energy derived from the linear segment is 88 kJ/mol \cite{Dell1967}, markedly lower than the roughly 130 kJ/mol for oxidation \cite{Dell1966}. The weight-gain curve for hydrolysis of the corresponding U$_{2}$N$_{3}$ (UN$_{1.73}$) powder is parabolic, and the reaction stops after about 30\% of the nitrogen is released. The remaining nitrogen is released only upon stepwise heating. This indicates that the higher the N/U ratio, the greater the hydrolysis stability \cite{Dell1967}.

Morphologically, the hydrolysed powders agglomerate and adhere loosely to the crucible \cite{SalataBarnett2023}, consistent with the slight agglomeration after oxidation in air, described in Section~\ref{sec:3.1.1}. Microscopic morphological evidence is limited. The relevant observations come mainly from pellets and single crystals, described in Sections~\ref{sec:4.3} and~\ref{sec:4.4}.

As for the products, the gaseous products are dominated by NH$_{3}$ and H$_{2}$, and complete hydrolysis of UN produces no N$_{2}$ \cite{Dell1967}. For U$_2$N$_3$, hydrogen release ceases above 573 K and is replaced by N$_{2}$ release, consistent with the N$_{2}$ produced in Eq.~\eqref{for:5}. After hydrolysis at 873 K or pyrolysis in He, large amounts of N$_{2}$ are released, indicating that a considerable fraction of the nitrogen is captured by the solid phase in the form of nitrogen dissolved in the UO$_{2}$ or U$_{2}$N$_{3}$ lattice or as NH or NH$_{2}$ radicals \cite{Sugihara1969}. Notably, carrying out the hydrolysis under an N$_{2}$ carrier gas raises the NH$_{3}$ yield and suppresses dissolution of nitrogen in the solid phase. This was attributed to interception of the NH or NH$_{2}$ radicals by N$_{2}$ \cite{Sugihara1969}.

As for the solid products, the final products of hydrolysis of both UN and U$_2$N$_3$ are UO$_{2}$ \cite{Dell1967,Sugihara1969}. Nitrogen-retaining samples additionally show U$_{2}$N$_{3}$ (UN$_{1.84}$) and nitrogen dissolved in the UO$_{2}$ lattice, indicating that the partitioning of nitrogen depends on whether ammonia can escape in time \cite{Dell1967,Sugihara1969}. Given the resolution limits of XRD characterisation, these formulae very likely correspond to ternary compounds of the UO$_{2-x}$N$_{y}$ or UN$_{x}$O$_{y}$ type, as illustrated in Fig.~\ref{fig:18}, consistent with the oxidation studies. The solid products of the non-isothermal hydrolysis are a mixture of UO$_{2}$ and U$_{3}$O$_{8}$. The appearance of U$_{3}$O$_{8}$ may stem from residual oxygen in their atmosphere or from further oxidation of UO$_{2}$ at high temperature \cite{SalataBarnett2023}. Table~\ref{tab:9} summarises the key results of these powder-hydrolysis studies.

\begin{table}[b!]
\centering
\caption{Summary of studies of the hydrolysis of uranium nitride powders in steam}\label{tab:9}
\resizebox{\textwidth}{!}{%
\begin{threeparttable}
\small
\begin{tabular}{l l l l l l l }
\toprule
Reference & Sample & Atmosphere/pressure & Temperature & Kinetics/activation energy & Solid products & Gaseous products \\
\midrule
Ref.~\citenum{Dell1967} & UN powder & Ar+20--60 torr H$_{2}$O & 613--693 K (isothermal) & Sigmoidal, 88 kJ/mol & UO$_{2}$, U$_{2}$N$_3$ & NH$_{3}$ + H$_{2}$, no N$_{2}$ \\
Ref.~\citenum{Dell1967} & U$_{2}$N$_{3}$ powder (UN$_{1.73}$) & Ar+20--60 torr H$_{2}$O & 613--693 K (isothermal) & parabolic, stops after $\sim$30\% nitrogen release & UO$_{2}$ & NH$_{3}$ + N$_2$ + H$_2$ \\
Ref.~\citenum{Sugihara1969} & UN powder & He or N$_2$+H$_2$O & 373--873 K & onset temperature $\sim$523 K & UO$_{2}$(N)+UN$_{1.7}$ & NH$_{3}$ + H$_{2}$, little N$_{2}$ above 648 K \\
Ref.~\citenum{Sugihara1969} & U$_{2}$N$_{3}$ powder & He or N$_2$+H$_2$O & 373--873 K & onset temperature $\sim$523 K & UO$_2$+UN$_{1.84}$ & NH$_{3}$ + H$_{2}$, H$_{2}$ stops and N$_{2}$ starts above 573 K \\
Ref.~\citenum{SalataBarnett2023} & UN powder & Ar+26.2\% H$_{2}$O & 423--1173 K & onset temperature $\sim$627 K & UO$_{2}$ + small amount of U$_{3}$O$_{8}$ & --- \\
\bottomrule
\end{tabular}
\end{threeparttable}
}
\end{table}

\subsection{Microspheres}\label{sec:4.2}

The non-isothermal hydrolysis of UN microspheres (containing 0.78 mol\% UO$_{2}$) in Ar + H$_{2}$O (0.03 atm) over the temperature range 479--1040 K was studied by TGA and XRD \cite{RamaRao1991}.

Kinetically, the non-isothermal hydrolysis weight-gain curve is sigmoidal, consistent with that of the powders \cite{SalataBarnett2023}. The onset temperature is 640 K, close to the onset temperature of about 627 K for the non-isothermal hydrolysis of powders, illustrated in Fig.~\ref{fig:19} \cite{SalataBarnett2023}, and the rapid-reaction temperature is 680 K (both the onset and rapid-reaction temperatures were read from the figures in the reference). By applying an integral method to the thermal-analysis curves, the initial stage of the reaction was inferred to be controlled by nucleation, while the later stage follows the Avrami--Erofeev growth-of-nuclei mechanism, yielding an activation energy of 59.0 kJ/mol, lower than the 88 kJ/mol for the isothermal hydrolysis of powders \cite{RamaRao1991,Dell1967}. The difference in activation energy may be related to the sample form and the UO$_{2}$ content, or may arise from the difference between the non-isothermal and isothermal experimental modes.

As for the solid products, the final product is UO$_{2}$ and the intermediate phase is U$_{2}$N$_{3}$, consistent with those of the powders \cite{Dell1967,Sugihara1969}. The difference in particle morphology between microspheres and powders therefore changes the rate-controlling step but not the product pathway of hydrolysis. Compared with the air oxidation of microspheres, described in Section~\ref{sec:3.1.2}, the final hydrolysis product is UO$_{2}$ rather than U$_{3}$O$_{8}$, while the persistence of the intermediate U$_{2}$N$_{3}$ phase is the same, confirming the rule that hydrolysis and oxidation share the U$_{2}$N$_{3}$ intermediate phase, with the final product determined by the oxygen chemical potential.

\subsection{Pellets}\label{sec:4.3}

The steam degradation of pellets, which has the greatest engineering significance, has been studied most extensively, and the work has concentrated on high-density pellets obtained by SPS. The techniques include TGA--c-DTA--MS, SEM, FIB-SEM/EDS, XRD, online MS and in situ neutron diffraction \cite{Antill1966,Jolkkonen2017,Lopes2017,Shivprasad2019,Sooby2022,Mishchenko2021a,Turner2022,Liu2023,Stansby2024,Pritchard2025,Pritchard2026,Shibasaki2026,Xu2026,WidgeonPaisner2026}. These studies show that porosity and grain size are likewise core factors determining the onset and rate of hydrolysis, and the physical picture shows both similarities to and essential differences from oxidation in air or oxygen. The following sections describe non-isothermal and isothermal hydrolysis separately.

\subsubsection{Non-isothermal Hydrolysis}\label{sec:4.3.1}

\begin{figure}[t!]
\centering
\includegraphics[width=0.85\textwidth,height=0.6\textheight,keepaspectratio]{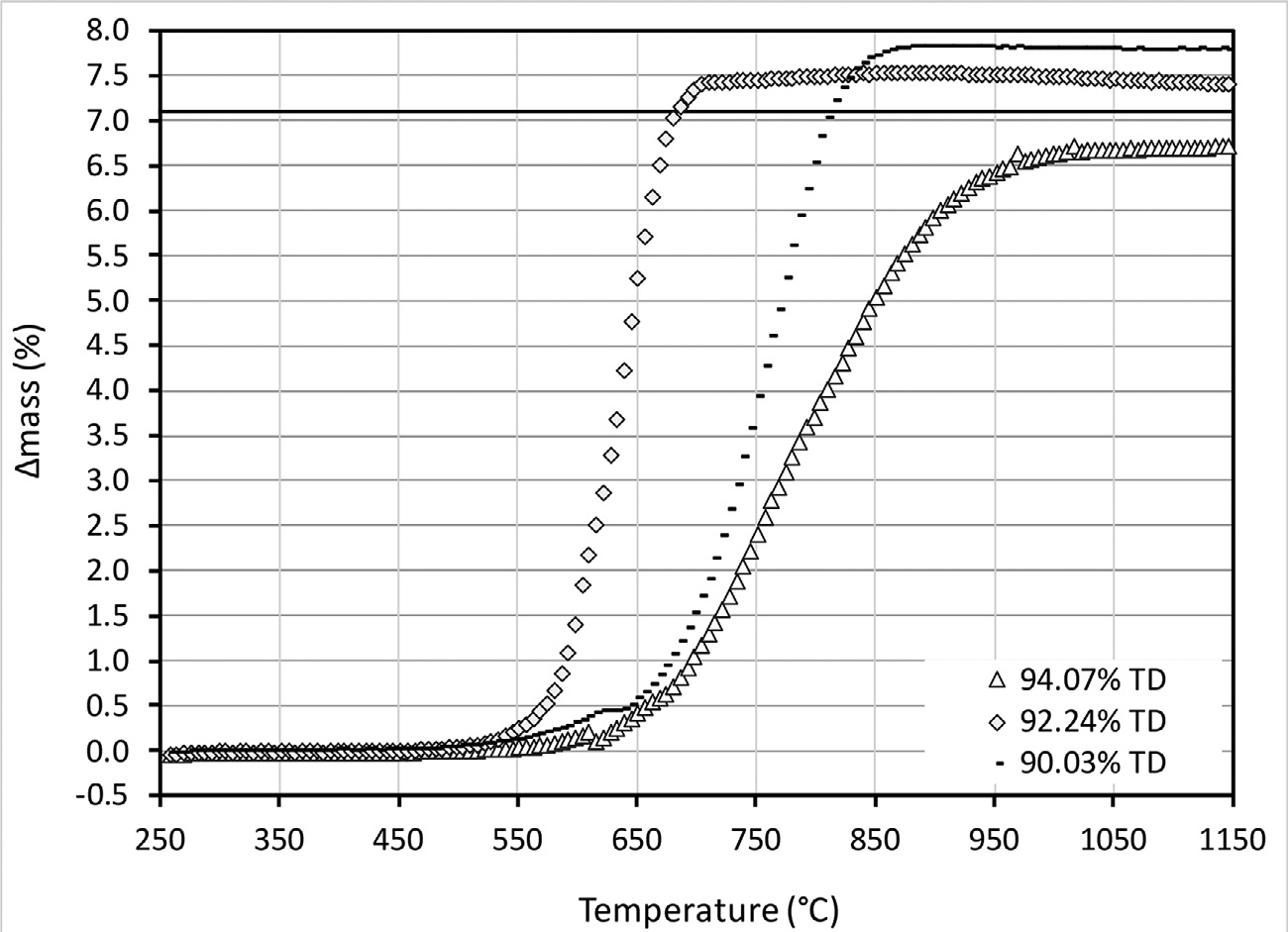}
\caption{Sigmoidal TGA weight-gain curve and c-DTA exothermic curve for the non-isothermal hydrolysis of UN pellets in Ar + H$_{2}$O \cite{Sooby2022}.}\label{fig:20}
\end{figure}

The weight-gain curve for non-isothermal hydrolysis kinetics is sigmoidal, and the hydrolysis onset temperature is the key index for evaluating the resistance of pellets to steam hydrolysis. TGA--c-DTA--MS on UN pellets of 81.71--95.44\% TD in Ar + 26.7--47.9\% H$_{2}$O showed that the weight-gain curve is indeed sigmoidal, as illustrated in Fig.~\ref{fig:20}, with a theoretical terminal weight gain of about 7.1\% (corresponding to complete conversion to UO$_{2}$), and some samples exceeded this value, forming UO$_{2+x}$ \cite{Sooby2022}. The onset temperature depends strongly on density and impurities. High-density samples ($\geq$94\% TD) show 696--835 K, and the onset temperature of low-density samples can be as low as about 633 K. High-carbon/high-oxygen samples (81.71\% TD) show about 620 K under 27\% steam. All these values are markedly higher than the powder-hydrolysis onset temperature, described in Section~\ref{sec:4.1}. The c-DTA onset temperature is usually higher (887--1022 K for high density, as low as 706--745 K for low-density and high-carbon samples), representing the transition from slow weight gain to pronounced exothermic acceleration, and the steam concentration in the range 32--48\% has little influence on it \cite{Sooby2022}.

The onset temperatures from the other studies are scattered because of differences in sample density and criteria, but they are generally higher than for powders. The onset temperature (1\% weight gain) of SPS pellets rises from 723 K at 94.5\% TD to 898 K at 99.5\% TD \cite{Turner2022}. Onset temperatures of 769 K and 736 K were measured for 95.2\% TD and 96.9\% TD pellets, respectively \cite{Pritchard2025,Pritchard2026}. A value of 773 K was measured for a 97\% TD pellet \cite{Mishchenko2021a}. A value of 862 K was measured for a 95.72\% TD pellet, far higher than the 664 K for the same sample in air, indicating that the oxidation resistance of dense UN in steam is actually better than in air \cite{Xu2026}. The non-isothermal and isothermal weight-gain curves of UN pellets in Ar + 62--83\% H$_{2}$O were measured by TGA, but no products or activation energy were given \cite{Shivprasad2019}. In addition, reducing steam with 100 ppm H$_{2}$ added had no clear effect on the onset temperature of high-density samples, but markedly suppressed the hydrolysis kinetics of low-density samples \cite{Sooby2022}.

The influence of grain size is as important as that of density. UN pellets of similar density (95.1\%--97.2\% TD) but with grain sizes of 28, 8 and 0.6 $\mu$m gave steam-hydrolysis onset temperatures of 863, 723 and 723 K, respectively \cite{WidgeonPaisner2026}. That is, the larger the grains, the higher the onset temperature. At 623 K, below this onset temperature, the large-grained sample barely hydrolysed under isothermal conditions \cite{WidgeonPaisner2026}. This arises because grain boundaries are fast diffusion channels for oxygen: the larger the grains, the fewer the grain boundaries, and the harder it is to initiate the reaction.

\begin{figure}[t!]
\centering
\includegraphics[width=0.95\textwidth,height=0.6\textheight,keepaspectratio]{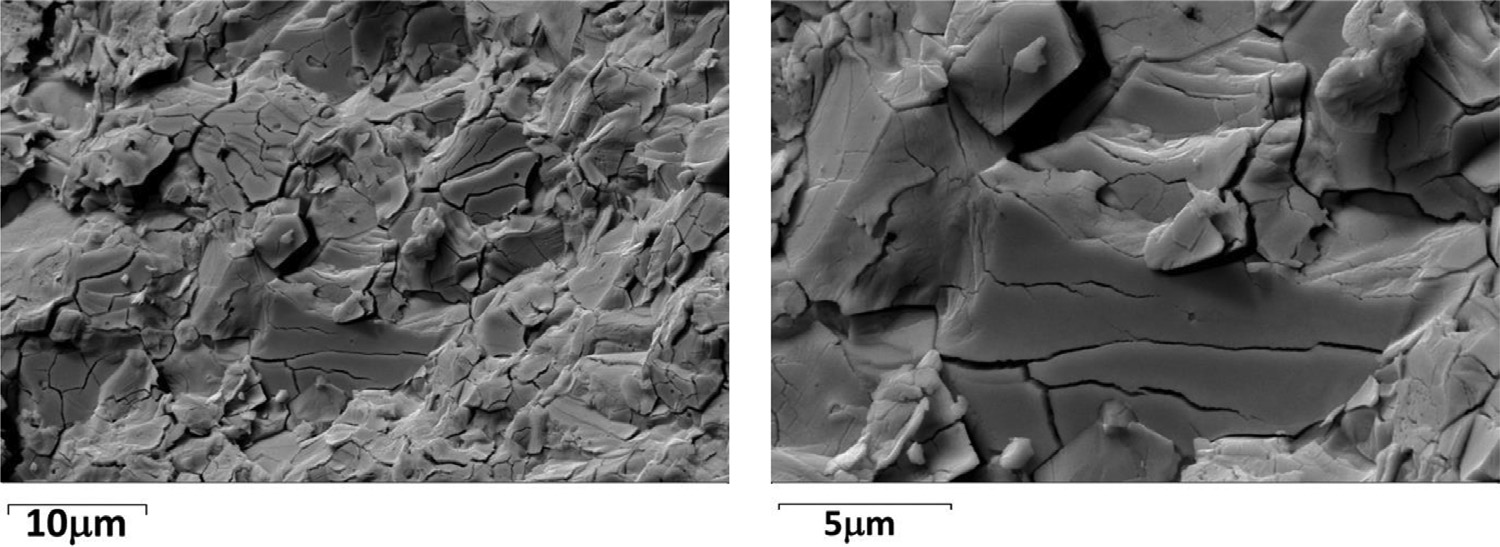}
\caption{SEM images of intact fragments of a UN pellet after steam hydrolysis: the surface layer is rough and cracked, with cracks propagating along grain boundaries \cite{Mishchenko2021a}.}\label{fig:21}
\end{figure}

As for the macroscopic morphology after hydrolysis, SEM showed that, after steam hydrolysis of a 97\% TD pellet, the surface layer of intact fragments is flaky, rough and cracked, with cracks propagating along grain boundaries and advancing inward, and the surface layer readily separates from the matrix, as illustrated in Fig.~\ref{fig:21} \cite{Mishchenko2021a}.

As for the gaseous products, MS confirmed that the nitrogen-bearing gaseous products are dominated by NH$_{3}$, whose abundance is about 10 times that of N$_{2}$ \cite{Sooby2022}. The N$_{2}$ arises mainly from the high-temperature dissociation of NH$_{3}$, and H$_2$ is also present. As for the solid products, the final product of non-isothermal hydrolysis is dominated by UO$_{2}$. XRD confirmed that the product is UO$_{2}$ alone \cite{WidgeonPaisner2026}. UO$_{2}$ accompanied by a small amount of U$_{3}$O$_{8}$ was observed \cite{Pritchard2025,Pritchard2026}. No significant amount of U$_{2}$N$_{3}$ was detected, nor did U$_{4}$O$_{9}$ or U$_{3}$O$_{8}$ form \cite{Sooby2022}. FIB-SEM/EDS revealed a layered structure of bulk UN, an intermediate U$_{2}$N$_{3}$ layer and a surface UO$_{2}$, similar to the interface structure illustrated in Fig.~\ref{fig:14}, indicating that hydrolysis of the bulk proceeds through the formation of the U$_{2}$N$_{3}$ phase \cite{Mishchenko2021a}.

The overall reaction is consistent with the powder hydrolysis of Eq.~\eqref{for:3} \cite{Sooby2022}. Table~\ref{tab:10} summarises the key results of these non-isothermal hydrolysis studies.

\begin{table}[b!]
\centering
\caption{Summary of studies of the non-isothermal hydrolysis of uranium nitride pellets in steam}\label{tab:10}
\resizebox{\textwidth}{!}{%
\begin{threeparttable}
\small
\begin{tabular}{l l l l l l l }
\toprule
Reference & Sample & Preparation and form & Atmosphere/pressure & Onset temperature & Criterion & Solid products \\
\midrule
Ref.~\citenum{Shivprasad2019} & UN pellet & --- & Ar+62--83\% H$_{2}$O & --- & --- & --- \\
Ref.~\citenum{Mishchenko2021a} & UN pellet & SPS, 97\% TD, 8.6 $\mu$m & Ar+50\% H$_{2}$O & 773 K & 5\% of total weight gain & UO$_{2}$ (little U$_{3}$O$_{8}$), interfacial U$_{2}$N$_{3}$ \\
Ref.~\citenum{Sooby2022} & UN pellet & SPS, 81.71--95.44\% TD & Ar+26.7--47.9\% H$_{2}$O & 620--882 K & initial weight gain & UO$_{2}$, UO$_{2+x}$ \\
Ref.~\citenum{Turner2022} & UN pellet & SPS, 94.5 or 99.5\% TD & Ar+H$_{2}$O & 723 or 898 K & 1\% weight gain & --- \\
Ref.~\citenum{Pritchard2025} & UN pellet & SPS, 95.2\% TD, 3.58 $\mu$m & Ar+32\% H$_{2}$O & 769 K & 1\% weight gain & UO$_{2}$ \\
Ref.~\citenum{Pritchard2026} & UN pellet & SPS, 96.9\% TD & Ar+32\% H$_{2}$O & 736 K & 1\% weight gain & UO$_{2}$ + small amount of U$_{3}$O$_{8}$ \\
Ref.~\citenum{Xu2026} & UN pellet & SPS, 95.72\% TD & N$_{2}$+H$_{2}$O & 862 K & 5\% of total weight gain & --- \\
Ref.~\citenum{WidgeonPaisner2026} & UN pellet & SPS, 95.1--97.2\% TD, 28, 8 and 0.6 $\mu$m & Ar+55.5\% H$_{2}$O & 863, 723 and 723 K & c-DTA curve & UO$_{2}$ \\
\bottomrule
\end{tabular}
\end{threeparttable}
}
\end{table}

\subsubsection{Isothermal Hydrolysis}\label{sec:4.3.2}

\begin{figure}[t!]
\centering
\includegraphics[width=0.85\textwidth,height=0.7\textheight,keepaspectratio]{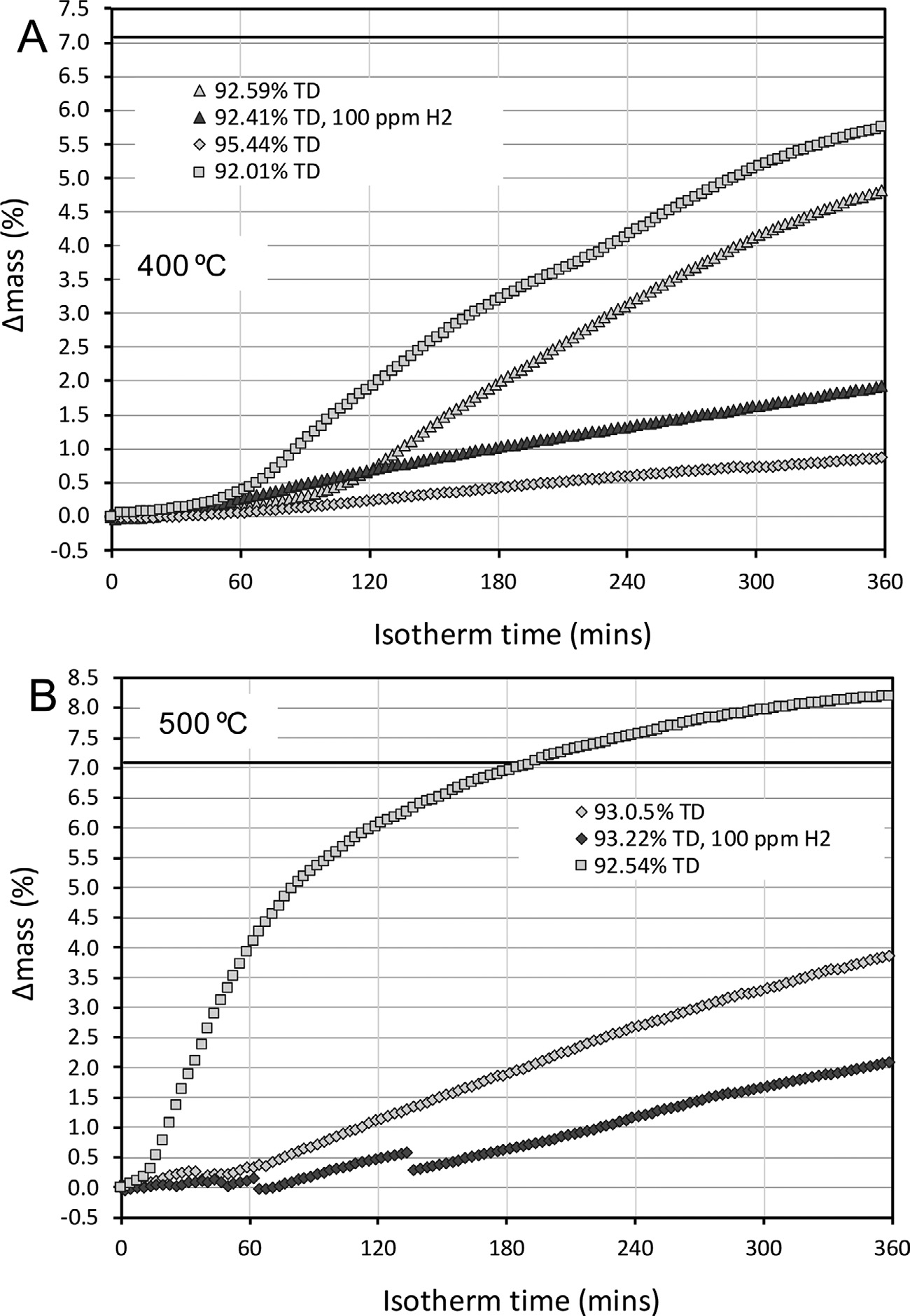}
\caption{Weight-gain curves for the isothermal hydrolysis of UN pellets in Ar + H$_{2}$O at 673 and 773 K: (a) low-density and (b) high-density samples \cite{Sooby2022}.}\label{fig:22}
\end{figure}

Kinetically, no consensus has yet been reached on the curve types and activation-energy data for isothermal hydrolysis, as in the case of isothermal oxidation. The TGA--c-DTA--MS study shows that the weight-gain curve is approximately linear, as illustrated in Fig.~\ref{fig:22}, and only the $\sim$92\% TD sample exhibited sigmoidal kinetics and complete hydrolysis in pure steam at 773 K \cite{Sooby2022}. The introduction of reducing steam lowers the linear hydrolysis rate \cite{Sooby2022}. The TGA study of Antill and Myatt indicates that isothermal hydrolysis follows linear kinetics throughout, and the rate constant reaches a maximum at about 773 K before decreasing \cite{Antill1966}.

As for the microscopic kinetics, in situ neutron diffraction yielded an activation energy of 50.6 $\pm$ 1.3 kJ/mol \cite{Liu2023}, and the same technique gave 50 $\pm$ 5 kJ/mol \cite{Stansby2024}. These activation energies are far lower than the 88 kJ/mol obtained for powder samples, a difference attributed to variations in steam flow rate and sample form. The high specific surface area of powders gives rise to higher apparent reaction rates and activation energies \cite{Liu2023}.

\begin{figure}[t!]
\centering
\includegraphics[width=0.95\textwidth,height=0.7\textheight,keepaspectratio]{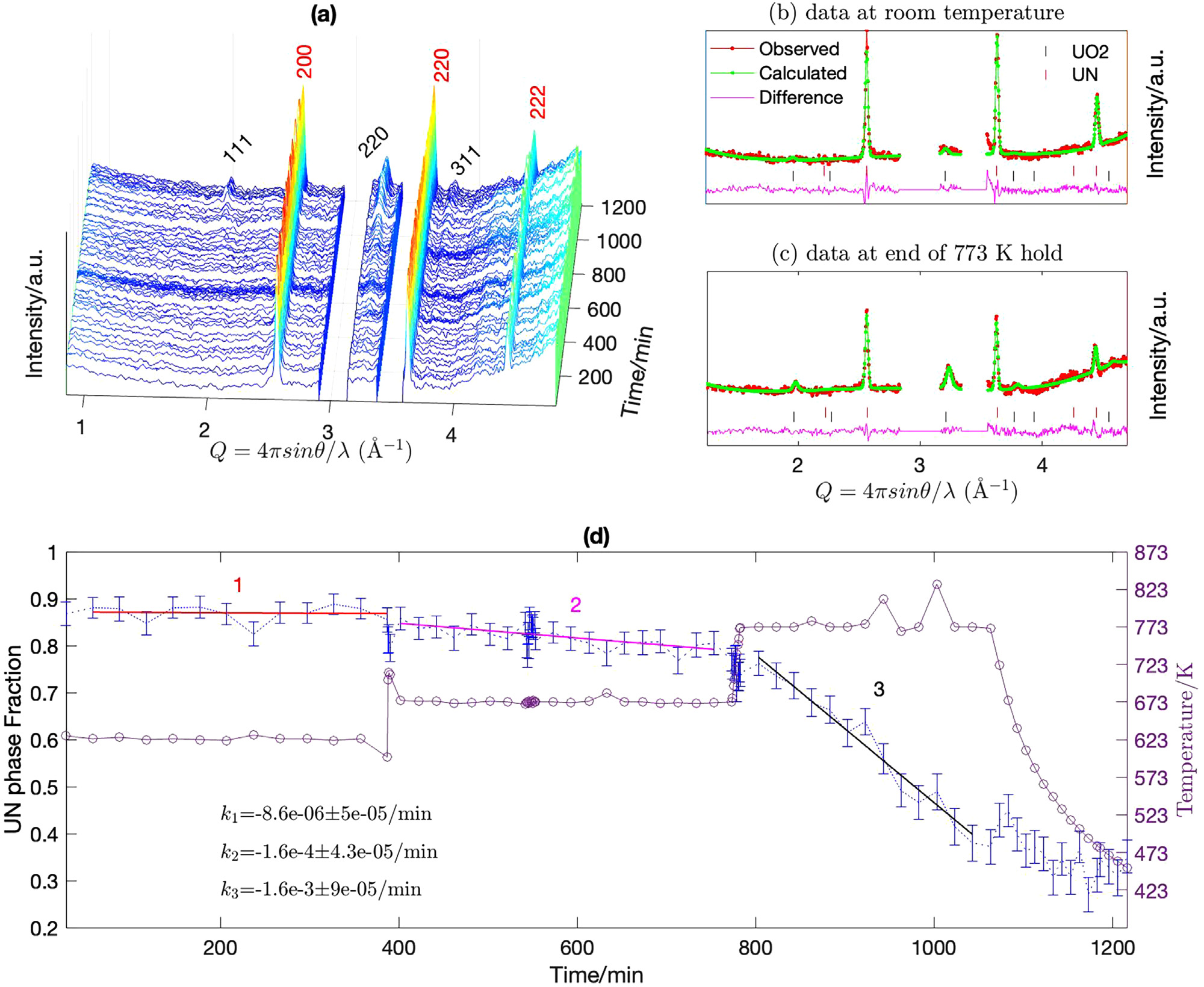}
\caption{In situ neutron diffraction data for the hydrolysis of UN pellets in D$_{2}$O steam: (a) waterfall plot of in situ neutron diffraction from the 623 K isothermal segment to the end of cooling, (b) and (c) Rietveld-refined patterns at different corrosion stages, and (d) variation of the UN phase mass fraction with temperature and time, with three linear segments fitted with slopes k$_{1}$, k$_{2}$ and k$_{3}$ \cite{Liu2023}.}\label{fig:23}
\end{figure}

Morphologically, intergranular hydrolysis was confirmed \cite{Lopes2017}. After steam exposure, an oxide phase precipitates at grain boundaries, UO$_{2}$ with an inner layer of U$_{2}$N$_{3}$, that is, the sandwich structure illustrated in Fig.~\ref{fig:14}, and the stress introduced by grain-boundary hydrolysis causes grains to detach from the matrix, triggering intergranular cracking and continuously exposing fresh surface \cite{Lopes2017}. This intergranular-cracking feature is consistent with the morphological observations of non-isothermal hydrolysis, as illustrated in Fig.~\ref{fig:21}, indicating that, whether isothermal or non-isothermal, steam degradation of pellets proceeds primarily by grain-boundary hydrolysis and intergranular cracking. In addition, the degradation rate is actually faster for larger grains, in sharp contrast to the non-isothermal finding that a larger grain size raises the onset temperature \cite{Lopes2017}. Large grains help to postpone the onset of reaction, but once the reaction starts they accelerate mechanical collapse. The reaction products themselves, NH$_{3}$ or OH radicals, also promote degradation: when they are periodically removed, the weight gain is linear, whereas without removal it accelerates exponentially \cite{Lopes2017}.

\begin{figure}[t!]
\centering
\includegraphics[width=0.95\textwidth,height=0.6\textheight,keepaspectratio]{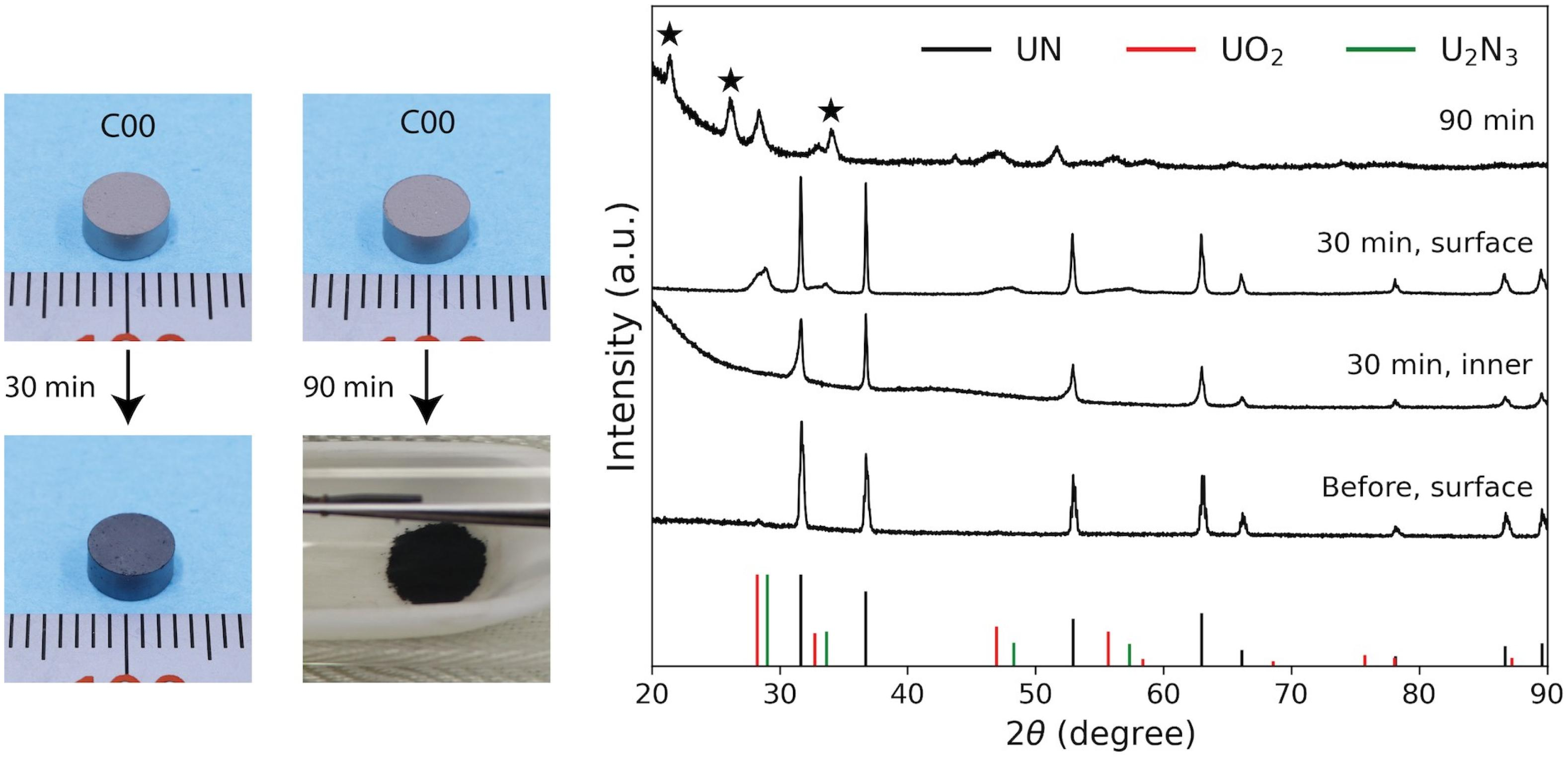}
\caption{Images and XRD patterns of a UN pellet before and after hydrolysis in flowing steam at 623 K for 30 and 90 min \cite{Shibasaki2026}.}\label{fig:24}
\end{figure}

As for the solid products, the final product of isothermal hydrolysis is dominated by UO$_{2}$, accompanied by an intermediate U$_{2}$N$_{3}$ layer, consistent with Eqs.~\eqref{for:3} and~\eqref{for:4}. A U$_{2}$N$_{3}$ intermediate layer 10--400 $\mu$m thick was observed between the UN and the oxide layer \cite{Antill1966}. The XRD study showed that the surface is first UN + U$_{2}$N$_{3}$ + UO$_{2}$, and later UO$_{2}$ + U$_{3}$O$_{8}$, as illustrated in Fig.~\ref{fig:24} \cite{Shibasaki2026}. It is worth noting, however, that even after sufficiently long high-temperature steam hydrolysis of high-density pellets, about 21\% of the original nitrogen remains in the solid phase, and XRD shows only UO$_{2}$. The residual nitrogen may therefore exist as U$_{2}$N$_{3}$ (UN$_{x}$O$_{y}$) or as dissolved nitrogen in the oxide lattice, in forms that are difficult to identify by conventional XRD \cite{Jolkkonen2017}. This is also the conclusion of the in situ neutron diffraction studies. Neutron diffraction shows that the only solid crystalline phase produced by the reaction of UN with steam is UO$_{2}$, with no U$_{2}$N$_{3}$ intermediate phase detected, as illustrated in Fig.~\ref{fig:23}, and the lattice constant shows no anomaly in the isothermal segments. Both follow non-protective linear kinetics, indicating that degradation is driven by spallation of the oxide layer after the gaseous products escape from the interface \cite{Liu2023,Stansby2024}.

As for the gaseous products, the nitrogen-bearing gaseous products of isothermal hydrolysis are dominated by NH$_{3}$ \cite{Antill1966,Jolkkonen2017}. Online MS  studies \cite{Jolkkonen2017} showed NH$_{3}$ to be the main nitrogen-bearing product, with no nitrogen oxides such as NO or NO$_{2}$ detected, nor any soluble nitrates. However, at low reaction rates almost no N$_{2}$ is produced, whereas the rapid reaction of porous pellets is often accompanied by a sudden release of N$_{2}$.

Table~\ref{tab:11} summarises the key results of these isothermal hydrolysis studies.

\begin{table}[b!]
\centering
\caption{Summary of studies of the isothermal hydrolysis of uranium nitride pellets in steam}\label{tab:11}
\resizebox{\textwidth}{!}{%
\begin{threeparttable}
\small
\begin{tabular}{l l l l l l l }
\toprule
Reference & Sample & Preparation and form & Atmosphere/pressure & Temperature & Activation energy & Solid products \\
\midrule
Ref.~\citenum{Antill1966} & UN pellet & sintered, >95\% TD & H$_2$O(1 atm) & 473-1273 K & --- & UO$_{2}$, 10--400 $\mu$m U$_{2}$N$_{3}$ layer at 1073 or 1273 K \\
Ref.~\citenum{Jolkkonen2017} & UN pellet & SPS, 77.6--97.7\% TD & Ar+0.5 bar H$_{2}$O & 573, 673 or 773 K & --- & UO$_{2}$ (residual nitrogen) \\
Ref.~\citenum{Lopes2017} & UN pellet & SPS, 95.72--99.88\% TD & H$_2$O(9 MPa) & 573 K & --- & grain-boundary UO$_{2}$ and U$_{2}$N$_{3}$ \\
Ref.~\citenum{Shivprasad2019} & UN pellet & --- & Ar+62--83\% H$_{2}$O & 623 K & --- & --- \\
Ref.~\citenum{Sooby2022} & UN pellet & SPS, 81.71--95.44\% TD & Ar+26.7--47.9\% H$_{2}$O & 673 or 773 K & --- & UO$_{2}$, UO$_{2+x}$ \\
Ref.~\citenum{Liu2023} & UN pellet & SPS, 94\% TD & Ar+D$_{2}$O(11 mg/min) & 623, 673 or 773 K & 50.6 kJ/mol & UO$_{2}$ only, no U$_{2}$N$_{3}$ \\
Ref.~\citenum{Stansby2024} & UN pellet & SPS, 97\% TD & He+15\% D$_{2}$O & 673-993 K & 50 kJ/mol & UO$_{2}$, no U$_{2}$N$_{3}$, no hydride \\
Ref.~\citenum{Shibasaki2026} & UN pellet & sintered, 92.0\% TD & H$_2$O(1 atm) & 623 K & --- & UO$_2$, intermediate U$_2$N$_3$, U$_3$O$_8$ at long times \\
\bottomrule
\end{tabular}
\end{threeparttable}
}
\end{table}

\subsection{Single Crystals}\label{sec:4.4}

The hydrolysis of UN single crystals in Ar + 20 torr H$_{2}$O at 673--1023 K was studied using OM and XRD. Single crystals are far less reactive than powders \cite{Dell1967}. OM showed that the initially smooth surface gradually roughens and develops large pores. XRD on polished cross-sections showed the same epitaxial sandwich layering as in air oxidation: an $\alpha$-U$_{2}$N$_{3}$ intermediate layer and an outer UO$_{2}$ layer on top of the UN matrix, with the epitaxial orientation relationships of U$_{2}$N$_{3}$ and UO$_{2}$ relative to UN almost exactly matching those in oxidation, as illustrated in Fig.~\ref{fig:14} \cite{Dell1967}. This is the structural origin of the shared U$_{2}$N$_{3}$ intermediate phase between steam hydrolysis and air oxidation, and it constitutes another essential difference beyond those described in Section~\ref{sec:4.1}. The epitaxially oriented bilayer of UO$_{2}$ and $\alpha$-U$_{2}$N$_{3}$ is the structural origin of the relatively high hydrolysis resistance of UN at low temperature, as it limits the transport of water or its dissociation products to the reaction interface \cite{Dell1967,Antill1966}.

\subsection{Surface Nitride-Modified Layers}\label{sec:4.5}

In contrast to the high-temperature steam hydrolysis of pellets, the corrosion of nitride-modified layers on uranium metal surfaces under steam and low water-vapour partial pressures is usually studied at low temperature, high vacuum or near-saturated steam pressure, with emphasis on their protective behaviour.

\begin{figure}[t!]
\centering
\includegraphics[width=0.85\textwidth,height=0.45\textheight,keepaspectratio]{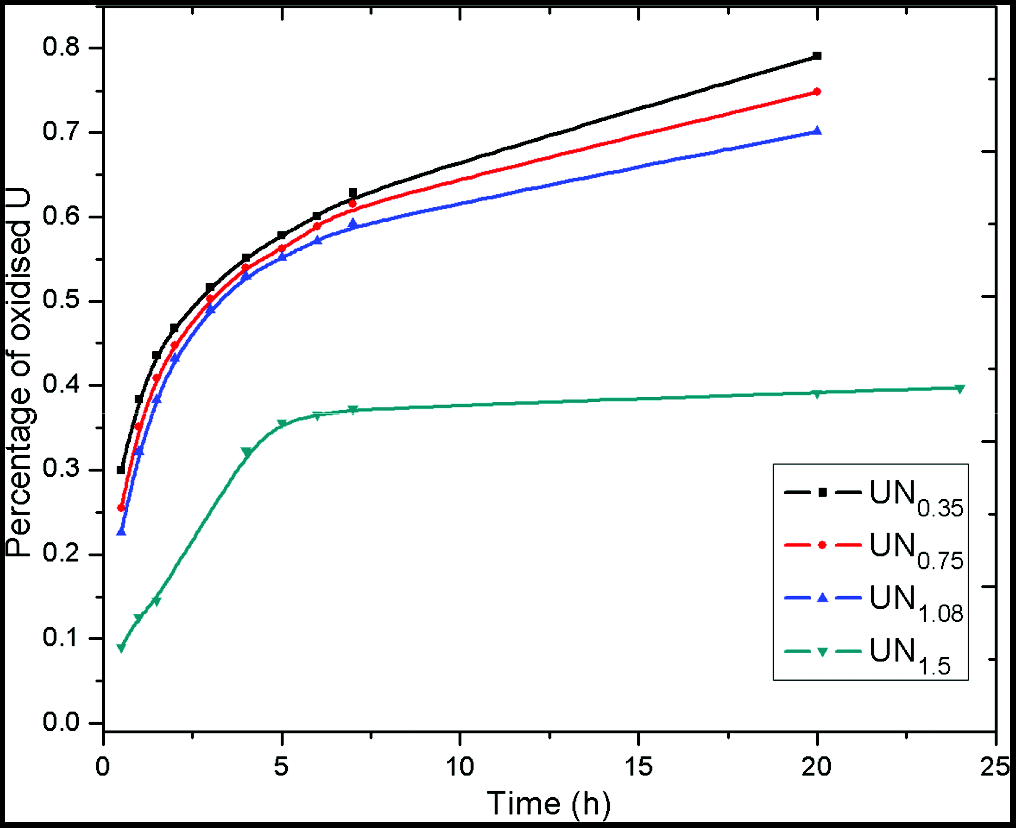}
\caption{Variation of the surface oxide content of UN$_x$-modified layers with different nitrogen contents with exposure time under ultra-low water-vapour partial pressure \cite{Chen2025}.}\label{fig:25}
\end{figure}

As for the microscopic kinetics, the corrosion of pulsed-laser-nitrided (UN$_{0.35}$, UN$_{0.75}$, UN$_{1.08}$, which are in fact U + UN mixed phases) and glow-discharge-plasma-nitrided (UN$_{1.5}$, that is, U$_{2}$N$_{3}$) modified layers at room temperature under an ultra-low water-vapour partial pressure of about $1.43\times10^{-9}$ mbar was studied by in situ XPS \cite{Chen2025}. The evolution of the oxide-layer content with exposure time, illustrated in Fig.~\ref{fig:25}, shows that the kinetics of the two types of nitride-modified layer are completely different. For the low-nitrogen layers (UN$_{0.35,0.75,1.08}$), the surface oxide content increases rapidly at first and then slows. The corrosion products are mainly UO$_{2-x}$N$_{y}$ and UO$_{2}$, among which the UO$_{2-x}$N$_{y}$ content increases with nitrogen content and the corrosion rate decreases markedly, with UO$_{2-x}$N$_{y}$ slowly converting to UO$_{2}$. The high-nitrogen layer (UN$_{1.5}$, that is, U$_{2}$N$_{3}$) rapidly forms U$_{2}$N$_{3+x}$O$_{y}$ and then remains stable for a long time, its oxide content being far lower than that of the low-nitrogen layers \cite{Chen2025}. This rule, that nitrogen-rich phases resist steam corrosion better than low-nitrogen phases, is consistent with the passivation behaviour of nitride-modified layers in air oxidation, described in Section~\ref{sec:3.3}.

Morphologically, laser-nitrided depleted uranium retained a silvery-white metallic lustre even after 48 h of accelerated corrosion in saturated water vapour at 338 K, with a surface oxygen content of only 6.11 wt\% (compared with 21.67 wt\% and a black surface oxide layer for un-nitrided depleted uranium) \cite{Ye2025}. The observations on laser-nitrided layers on a U-2.0Nb alloy showed that the untreated U-2.0Nb alloy blackened completely within one day, the laser-melted sample within two days, while the laser-nitrided U-2.0Nb alloy showed only slight localised corrosion spots after four days \cite{Chang2026}.

\begin{figure}[t!]
\centering
\includegraphics[width=0.95\textwidth,height=0.6\textheight,keepaspectratio]{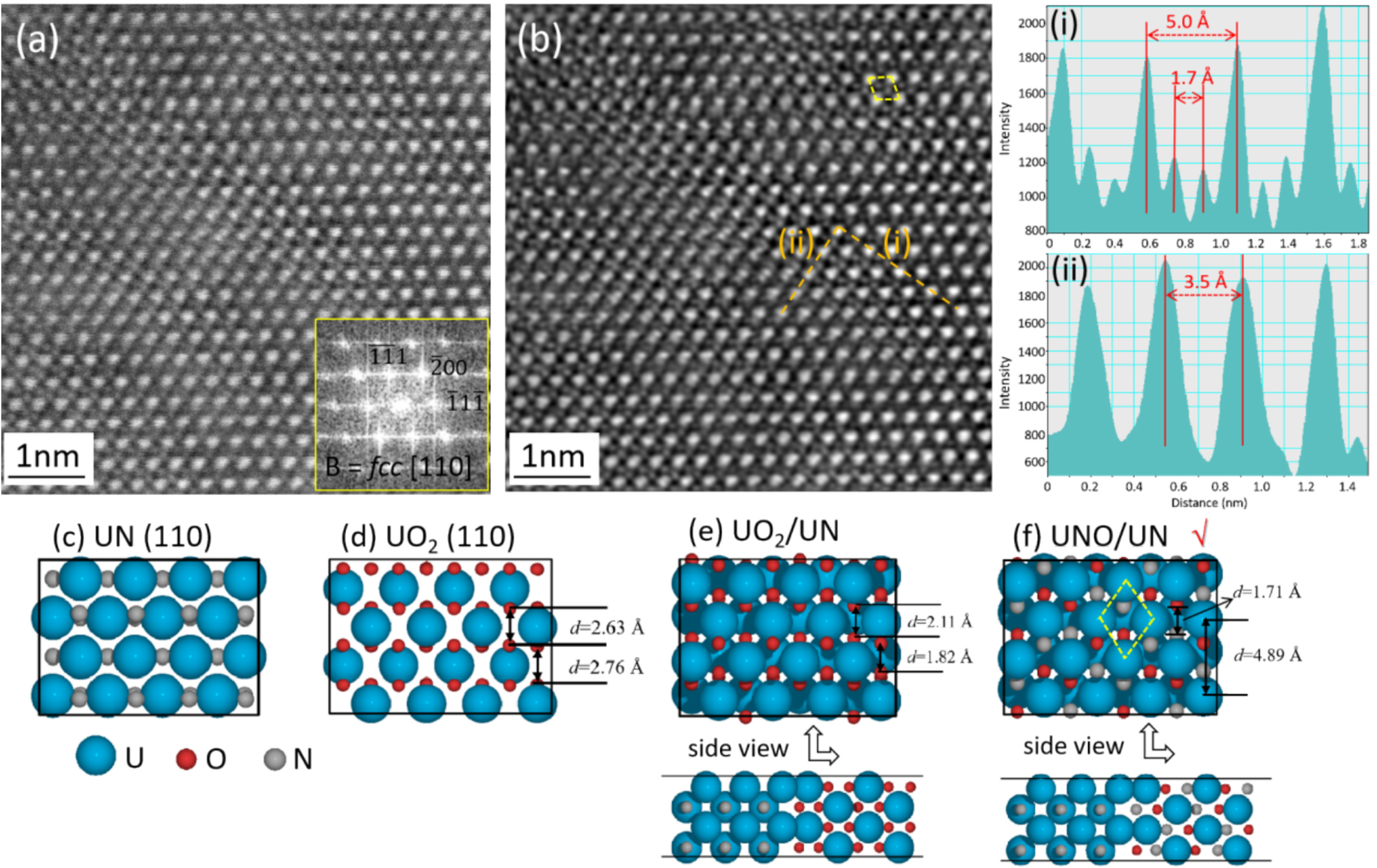}
\caption{Atomic-scale HAADF-STEM images of UN particles (a,b) and DFT-calculated configurations of UN(110), UO$_2$(110), UO$_2$/UN and UNO/UN (c--f) \cite{Chang2026}.}\label{fig:26}
\end{figure}

As for the solid products, the steam-corrosion products of the two types of nitride-modified layer are two U-N-O oxynitrides: UO$_{2-x}$N$_{y}$ for the low-nitrogen layers, slowly converting to UO$_{2}$, and U$_{2}$N$_{3+x}$O$_{y}$ for the high-nitrogen layer, stable over long times \cite{Chen2025}, consistent with the U-N-O ternary compounds in air oxidation, as illustrated in Fig.~\ref{fig:18}. HAADF-STEM revealed the formation of a UNO compound with a compressed UO$_{2}$-type lattice on the UN(110) surface, with an N/O ratio of about 1:1, and an N--O spacing of about 1.6--1.8 \AA, shorter than the O--O spacing in UO$_{2}$ (about 2.7 \AA). First-principles calculations confirmed that the interface between UNO and UN is thermodynamically stable, as illustrated in Fig.~\ref{fig:26} \cite{Chang2026}. This epitaxial coherent structure between UN and UNO suggests that the nitrogen-bearing oxide formed on the surface of the nitrogen-rich phase can act as a barrier to oxygen diffusion and suppress further oxidation \cite{Chang2026}.

Table~\ref{tab:12} summarises the key results of the steam-hydrolysis studies of nitride-modified layers.

\begin{table}[b!]
\centering
\caption{Summary of studies of the corrosion of nitride-modified layers on uranium surfaces in steam}\label{tab:12}
\resizebox{\textwidth}{!}{%
\begin{threeparttable}
\small
\begin{tabular}{l l l l l }
\toprule
Reference & Sample & Atmosphere/pressure & Temperature & Corrosion products/features \\
\midrule
Ref.~\citenum{Chen2025} & UN-modified layer (pulsed laser nitriding) & H$_2$O (ultra-low partial pressure) & room temperature & UO$_{2-x}$N$_{y}$ + UO$_{2}$ \\
Ref.~\citenum{Chen2025} & U$_2$N$_3$-modified layer (plasma nitriding) & H$_2$O (ultra-low partial pressure) & room temperature & U$_{2}$N$_{3+x}$O$_{y}$ + UO$_{2-x}$N$_{y}$ \\
Ref.~\citenum{Ye2025} & UN-modified layer (pulsed laser nitriding) & H$_2$O (saturated vapour pressure) & 338 K & surface oxygen 6.11 wt\% \\
Ref.~\citenum{Chang2026} & UN-modified layer (pulsed laser nitriding)$^a$ & N$_{2}$ + H$_2$O(1.1 atm N$_{2}$) & 353 K & oxide layer $\leq$300 nm, UN/UNO epitaxially coherent \\
\bottomrule
\end{tabular}
\begin{tablenotes}
\item[a] Nitride-modified layer on a U-2.0Nb alloy.
\end{tablenotes}
\end{threeparttable}
}
\end{table}

\subsection{Summary}\label{sec:4.6}

Bringing together the steam-hydrolysis studies of powders, microspheres, pellets, single crystals and nitride-modified layers, the kinetics show both commonalities and differences among the forms. The commonality is that the hydrolysis activation energy is on the whole lower than for air oxidation, 88 kJ/mol for powders, 59.0 kJ/mol for microspheres and about 50 kJ/mol for pellets by in situ neutron diffraction, and the nitrogen-bearing gaseous products are dominated by NH$_{3}$ \cite{Dell1967,RamaRao1991,Liu2023,Stansby2024}. The difference is that the hydrolysis onset temperature generally rises with densification of the sample. It is lowest for powders (about 523 K) and intermediate for pellets and microspheres, with the widest span for pellets (620--898 K) and about 640 K for microspheres, depending on density, impurities and criteria. Single crystals react mainly at the surface and give no comparable onset temperature. Nitride-modified layers undergo surface corrosion already at low temperature, from room temperature to 353 K \cite{Sugihara1969,RamaRao1991,Sooby2022,Turner2022,Xu2026,Dell1967,Chen2025}. It should be pointed out that the onset-temperature criteria used in the various studies are not uniform, so onset temperatures from different references should not be directly compared.

Morphologically, the mode of hydrolytic degradation of each form is closely related to specific surface area and grain boundaries: powders and microspheres pulverise directly. Pellets are dominated by grain-boundary hydrolysis and intergranular cracking, with grain detachment leading to fragmentation \cite{Lopes2017,Mishchenko2021a}. Single crystals retain the epitaxial sandwich layering, as illustrated in Fig.~\ref{fig:14} \cite{Dell1967}. Nitride-modified layers form an extremely thin surface oxide layer and macroscopically retain a silvery lustre \cite{Ye2025,Chang2026}.

As for the solid products, the final product is dominated by UO$_{2}$, with U$_{2}$N$_{3}$ generally serving as the intermediate phase. However, whether the U$_{2}$N$_{3}$ intermediate layer exists remains controversial. The early powder and single-crystal studies \cite{Dell1967,Sugihara1969} and the FIB-SEM observations \cite{Mishchenko2021a} all found a U$_{2}$N$_{3}$ intermediate layer in the products. The recent in situ neutron diffraction \cite{Liu2023,Stansby2024} and the XRD \cite{Sooby2022}, by contrast, detected no significant amount of U$_{2}$N$_{3}$. This was explained by noting that neutron diffraction is more sensitive to U$_{2}$N$_{3}$ than to UO$_{2}$, so if U$_{2}$N$_{3}$ were present it should be detectable \cite{Stansby2024}. Hence, if U$_{2}$N$_{3}$ forms during the steam hydrolysis of pellets, it exists only in an extremely thin interface layer or within an extremely short time window \cite{Stansby2024}. This difference very likely reflects the influence of sample form, powder or single crystal versus dense pellet, and steam flow rate on the residence time of the intermediate phase.

As for the gaseous products, the nitrogen-bearing gaseous products are dominated by NH$_{3}$, accompanied by H$_{2}$. N$_{2}$ is significant only in fast or high-temperature reactions or during the hydrolysis of U$_{2}$N$_{3}$, and a considerable fraction of the nitrogen remains in the solid phase \cite{Dell1967,Jolkkonen2017,Sooby2022}. This nitrogen retention behaviour poses a challenge to the feasibility of using hydrolysis as a route for $^{15}$N recovery, an alternative to voloxidation \cite{Jolkkonen2017}.

Overall, compared with air oxidation, steam hydrolysis differs in four essential respects. First, the final oxide is UO$_{2}$ rather than U$_{3}$O$_{8}$, determined by the low oxygen chemical potential of water. Second, the gaseous products are NH$_{3}$ and H$_{2}$ rather than N$_{2}$. Third, the hydrolysis activation energy is on the whole lower than for air oxidation, about 50 kJ/mol for pellets versus about 102 to 158 kJ/mol for pellet oxidation. Fourth, the two share the U$_{2}$N$_{3}$ intermediate phase and the epitaxial sandwich layering, but in hydrolysis U$_{2}$N$_{3}$ is more likely to be retained and nitrogen is harder to release completely \cite{Dell1967,Antill1966,Liu2023}.

\section{Corrosion in Liquid Water and Aqueous Solutions}\label{sec:5}

Liquid water and aqueous solutions correspond to practical scenarios such as fuel-coolant contact after in-reactor cladding breach, wet reprocessing of spent fuel and geological disposal repositories. They are the media in which the debate over the chemical stability of uranium nitrides is most intense, and the ones of greatest value for engineering assessment. This section discusses in turn corrosion in liquid water and high-pressure water, reactions in nitric acid and other acid, base and salt solutions, oxidative dissolution by the water radiolysis product H$_{2}$O$_{2}$, and electrochemical corrosion in neutral salt solutions.

\subsection{Liquid Water and High-pressure Water}\label{sec:5.1}

Liquid water and high-pressure water correspond to the direct contact between fuel and coolant after in-reactor cladding breach. The reaction involved is hydrolysis: the products are the same as those of steam hydrolysis in Section~\ref{sec:4} (UO$_{2}$ and U$_{2}$N$_{3}$), but the higher water activity and the greater ease with which the epitaxial protective layer is disrupted lower the critical hydrolysis temperature markedly relative to steam. Research in this area has the longest history. Newkirk at Hanford in the United States reported in 1959 a corrosion study of UN powder in boiling distilled water at 373 K, the earliest known corrosion study of uranium nitrides \cite{Newkirk1959}. The studies focus on powders, pellets and single crystals. These are discussed below by sample form, with comparison to steam hydrolysis in Section~\ref{sec:4}.

\subsubsection{Powders}\label{sec:5.1.1}

\begin{figure}[t!]
\centering
\includegraphics[width=0.85\textwidth,height=0.6\textheight,keepaspectratio]{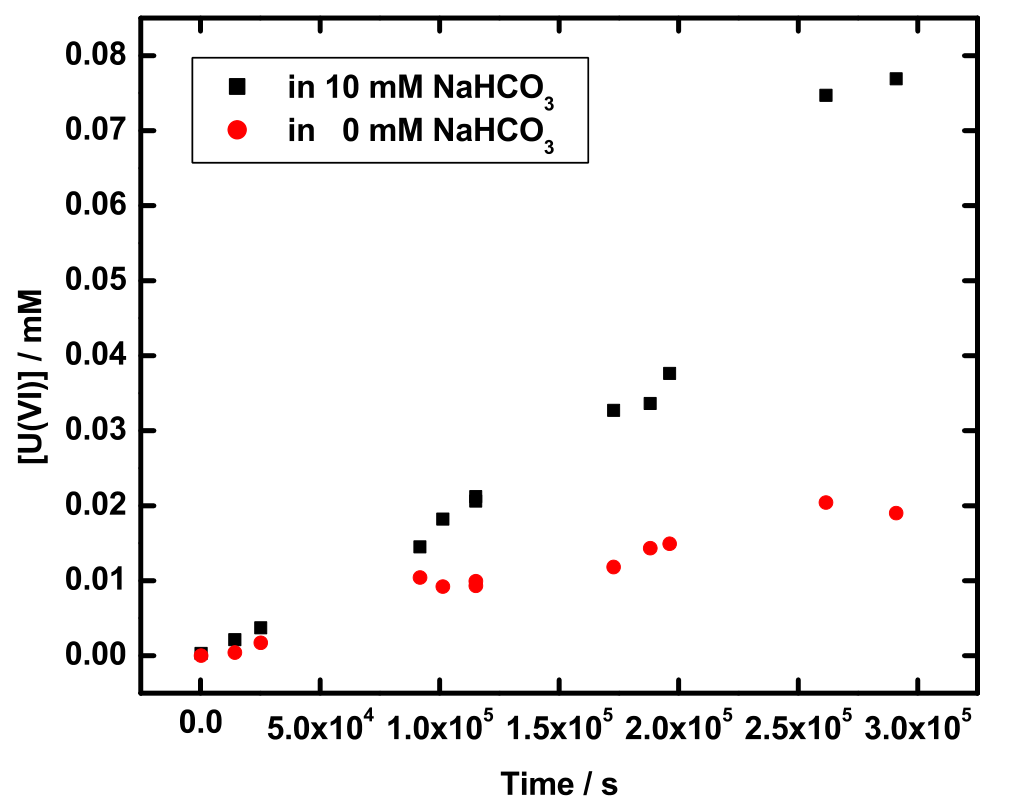}
\caption{Change in dissolved U(VI) concentration with time for UN powder in room-temperature pure water and 10 mM NaHCO$_{3}$ solution, showing an approximately linear increase \cite{ElJamal2023}.}\label{fig:27}
\end{figure}

The dissolution kinetics of UN powder in water at room temperature are summarised by a spectrophotometric study. When UN powder is suspended in pure water, the concentration of dissolved U(VI) increases approximately linearly with time but at an extremely slow rate, remaining below 0.02 mM after three days, as illustrated in Fig.~\ref{fig:27} \cite{ElJamal2023}. On heating, the kinetics become dominated by hydrolysis. In high-pressure water, UN powder begins to hydrolyse at about 453 K and reacts rapidly at 493 K \cite{Dell1967}. This critical temperature is markedly lower than the value of about 613 K found in steam, described in Section~\ref{sec:4}, owing to the higher water activity and stronger disruption of the epitaxial protective layer in water.

Morphologically, the behaviour of the powder at low and high temperature is completely different. Newkirk observed that UN powder in boiling distilled water at 373 K lost very little mass after 24 h and retained its NaCl structure, with no dissolved uranium detected in the filtrate and no significant change in pH, indicating that the powder is macroscopically stable at low temperature \cite{Newkirk1959}. By contrast, rapid hydrolysis and pulverisation of the powder was observed in water above 453 K \cite{Dell1967}. The difference between the two stems from temperature: at low temperature the epitaxial double-layer film on the surface protects the powder, whereas at high temperature this film is disrupted and the reaction accelerates into the particle interior.

The solid products of hydrolysis in water are a mixture of UO$_{2}$ and U$_{2}$N$_{3}$. Nitrogen escapes as NH$_{3}$ or remains in the solid phase, as U$_{2}$N$_{3}$ or dissolved nitrogen, and no N$_{2}$ is formed \cite{Dell1967}, consistent with the product pathway of steam hydrolysis in Section~\ref{sec:4}. The difference lies in the onset temperature: hydrolysis in liquid water begins at about 453 K, below the value of about 613 K for steam, although the products and the distribution of nitrogen are the same.

\subsubsection{Pellets}\label{sec:5.1.2}

Pellets are the central focus of corrosion studies in water, and the results from the different studies are summarised in Table~\ref{tab:13}.

\begin{table}[b!]
\centering
\caption{Summary of corrosion studies of UN pellets in liquid water/high-pressure water}\label{tab:13}
\resizebox{\textwidth}{!}{%
\begin{threeparttable}
\small
\begin{tabular}{l l l l l l l l }
\toprule
Reference & Sample & Preparation and form & Liquid water/high-pressure water & Temperature & Rate & Products & Characteristics \\
\midrule
Ref.~\citenum{Taylor1961} & UN pellet & bar-shaped & Liquid water & RT, 373 and 473 K (14 days) & no visible evidence at room temperature, 0.03--0.04\% weight gain at 373 K & --- & disintegration at 473 K \\
Ref.~\citenum{Keller1961} & UN pellet & dense & Liquid water (deionised, degassed) & 533 K (14 days) & --- & --- & corrosion is a surface reaction, good corrosion resistance \\
Ref.~\citenum{Keller1961b} & UN pellet & hot-pressed, 95--98\% TD & Liquid water (deionised, degassed) & 533 K (168 h) & mass loss as low as 77 mg/cm$^{2}$ & --- &  \\
Ref.~\citenum{Keller1963b} & UN pellet & --- & Liquid water & 573 K & --- & --- & corrosion resistant \\
Ref.~\citenum{Keller1963b} & U+UN or UN+U$_2$N$_3$ pellet & --- & Liquid water & 573 K & --- & --- & not corrosion resistant \\
Ref.~\citenum{Speidel1963} & UN pellet & hot isostatically pressed, 98\% TD & Liquid water (deionised, degassed) & 533 K (7 days) & 1.8 mg/cm$^{2}$ mass loss in 1 day, 3.8 mg/cm$^2$ in 3 days & --- & surface pitting and end fracture, microstructure unchanged \\
Ref.~\citenum{Antill1966} & UN pellet & --- & Liquid water (deoxygenated) & 353--573 K (24--95 h) & no significant reaction at 473 K, 4.4 mg/cm$^{2}$ mass loss at 523 K & UO$_{2}$ + U$_{2}$N$_{3}$ + liquid NH$_3$ & thin interference-coloured oxide film at 353 K, no significant reaction, pulverisation at 573 K \\
Ref.~\citenum{Dell1967} & UN pellet & --- & High-pressure water ($\leq$80 atm) & 473--573 K & hydrolysis begins at 473 K & U$_{2}$N$_{3}$ + UO$_{2}$ & fracture along grain boundaries \\
Ref.~\citenum{Allbutt1967} & UN pellet & --- & High-pressure water & 473--773 K & significant penetration at 473 K & --- & --- \\
Ref.~\citenum{Ferris1968} & UN pellet & $\sim$83\% TD & Liquid water & 363 K (24 h) & --- & --- & no reaction \\
Ref.~\citenum{Sunder1998} & UN pellet & --- & Liquid water (degassed) & RT or 365 K & 3 $\mu$mol m$^{-2}$ h$^{-1}$ at room temperature, $\geq$ 40 $\mu$mol m$^{-2}$ h$^{-1}$ at 365 K & UO$_{2}$ & oxide film forms rapidly on the surface \\
Ref.~\citenum{GonzalezFonseca2021} & UN pellet & SPS, 93.1\% TD & Liquid water & 373 K (6 h) & no weight change & --- & intact \\
Ref.~\citenum{GonzalezFonseca2021} & UN pellet & SPS, 90--94.3\% TD & High-pressure water (0.2--8.5 MPa) & 373--573 K (2--6 h) & --- & UN+UO$_{2}$ (473 K), UO$_{2}$ (573 K) + dissolved U ions & uniform distribution of oxygen toward the pellet edge at 373 K, disintegration at 473 and 573 K \\
\bottomrule
\end{tabular}
\end{threeparttable}
}
\end{table}

Kinetically, pellets behave like powders and display the same temperature sequence, extremely slow hydrolysis at room temperature giving way to rapid pulverisation and disintegration at high temperature. From ammonia release, Sunder and Miller estimated a corrosion rate of only about 3 $\mu$mol m$^{-2}$ h$^{-1}$ in degassed water at room temperature, rising to $\geq$ 40 $\mu$mol m$^{-2}$ h$^{-1}$ at 365 K \cite{Sunder1998}. In high-pressure water at 80 atm the pellet hydrolyses along grain boundaries and fractures from about 473 K onward \cite{Dell1967}. The sequence reported for liquid water at atmospheric pressure is more gradual: no significant reaction after 24 h at 473 K, a mass loss of 4.4 mg/cm$^{2}$ at 523 K and complete pulverisation at 573 K \cite{Antill1966}. This critical temperature is close to the value of about 453 K found for powders, described in Section~\ref{sec:5.1.1}, and markedly lower than for steam hydrolysis, described in Section~\ref{sec:4}.

\begin{figure}[t!]
\centering
\includegraphics[width=0.85\textwidth,height=0.6\textheight,keepaspectratio]{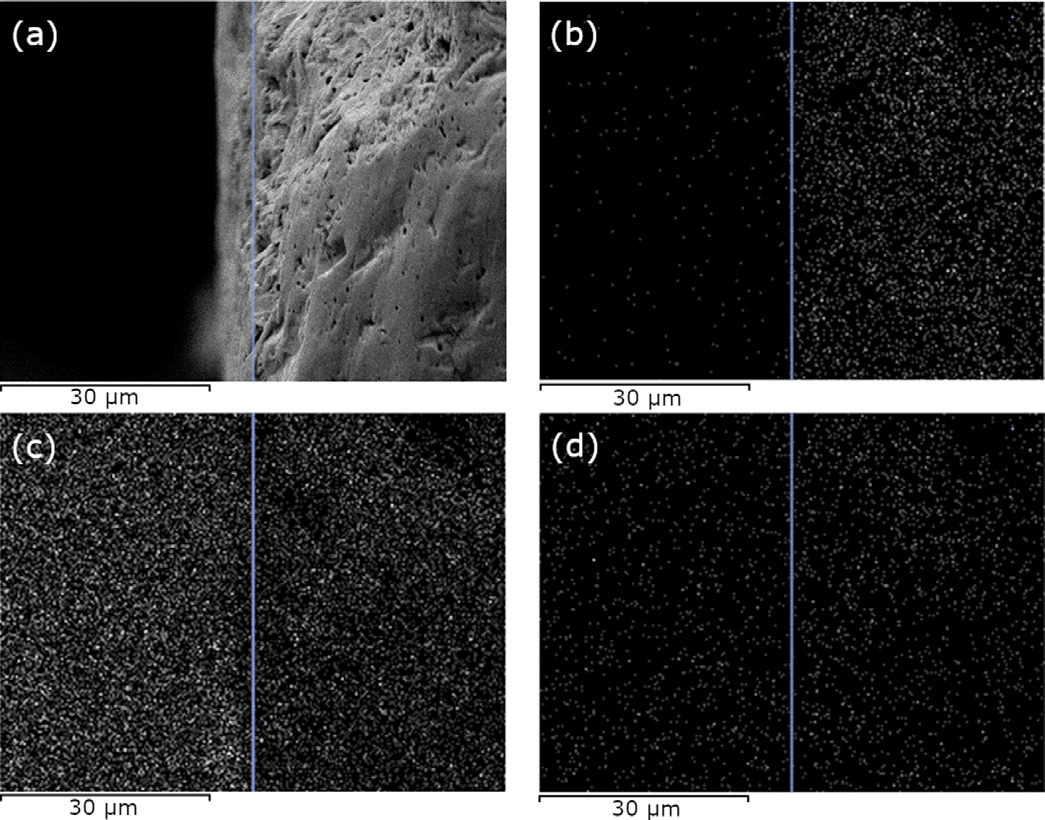}
\caption{SEM image (a) of a UN pellet after 6 h in water at 373 K, and the elemental distributions of N (b), C (c) and O (d) \cite{GonzalezFonseca2021}.}\label{fig:28}
\end{figure}

Morphologically, a clear picture is provided by a study of high-density SPS UN pellets. In water at 373 K the pellet remains intact after 6 h with no change in mass, and SEM/EDX shows oxygen distributed uniformly at the pellet edge with no large-scale reaction, as illustrated in Fig.~\ref{fig:28} \cite{GonzalezFonseca2021}. At 473 K and 573 K, by contrast, the pellet disintegrates completely into powder \cite{GonzalezFonseca2021}. This degradation mode of hydrolysis along grain boundaries is also consistent with the observation that hydrolysis begins at about 473 K and propagates along grain boundaries, causing fracture \cite{Dell1967}.

With regard to solid products, the XPS results of Sunder and Miller provide direct evidence for a surface passive layer: a freshly fractured UN surface is rapidly converted to UO$_{2}$ on contact with liquid water or water vapour at room temperature (the U 4f$_{7/2}$ binding energy of 379.4 eV is consistent with UO$_{2}$), and this nanometre-thick UO$_{2}$ film explains the macroscopic stability of the pellet at low temperature \cite{Sunder1998}. The products after high-temperature disintegration are UO$_{2}$ at 573 K or a UN + UO$_{2}$ mixture at 473 K \cite{GonzalezFonseca2021}. As for liquid products, NH$_{3}$ was detected \cite{Antill1966}, consistent with powder hydrolysis, described in Section~\ref{sec:5.1.1}.

\subsubsection{Single Crystals}\label{sec:5.1.3}

The critical temperature of single crystals is higher than that of powders and pellets. An arc-melted single crystal lost 6.7\% in one day in water at 563 K, and the polycrystalline material fragmented into many particles \cite{Speidel1963}. Single crystals do not hydrolyse appreciably below 503 K but react rapidly at 553 K, causing the crystal to fragment \cite{Dell1967,Bugl1964b}. Microscopy shows that hydrolysis progressively roughens the initially smooth surface and produces large pores \cite{Dell1967}. Because single crystals have the smallest specific surface area and no grain boundaries or open porosity, hydrolysis is dominated by surface reactions, and the onset temperature is therefore the highest.

As for hydrolysis products, the same sandwich epitaxial layering as in oxidation was observed: above the UN matrix there are, in order, a U$_{2}$N$_{3}$ intermediate layer and an outer UO$_{2}$ layer, with an epitaxial orientation relationship almost identical to that in oxidation \cite{Dell1967}. This is consistent with the behaviour of powders and pellets, and also with the product pathway of steam hydrolysis, described in Section~\ref{sec:4.4} \cite{Dell1967}.

\subsection{Nitric Acid and Other Acid, Base and Salt Solutions}\label{sec:5.2}

Nitric acid dissolution is the core step of wet reprocessing of spent fuel and a key consideration for the $^{15}$N recovery route from uranium nitrides. A systematic study by Ferris of UN pellets of about 83\% TD in 0.5--15.8 M HNO$_{3}$ showed that UN reacts with nitric acid to give a yellow uranyl nitrate solution and a gaseous mixture of N$_{2}$, N$_{2}$O, NO and NO$_{2}$, with NO$_{2}$ appearing only at acid concentrations of at least 6 M. The overall reaction can be written as \cite{Ferris1968}:

\begin{equation}\label{for:6}
\mathrm{UN} + \mathrm{HNO}_3 \rightarrow \mathrm{UO}_2(\mathrm{NO}_3)_2(\mathrm{aq}) + \mathrm{N}_2/\mathrm{N}_2\mathrm{O}/\mathrm{NO}(\mathrm{g}) + \mathrm{NO}_2(\mathrm{g}) \tag{6}
\end{equation}

The reaction rate depends strongly on acid concentration: in 0.1 M HNO$_{3}$ UN is almost inert at 80 $^{\circ}$C, in 0.5 M the reaction is complete in about 90 minutes, and in 4 M in about 0.5 h. Each mole of UN consumes about 3 equivalents of H$^{+}$, and almost no NH$_{4}$$^{+}$ is formed. The distribution of gaseous nitrogen species varies with acid concentration: the N$_{2}$ concentration decreases with increasing acid concentration, the N$_{2}$O concentration generally increases, and NO reaches a maximum at about 6 M.

A similar study by Bradley Sears on UN powder confirmed the gaseous products above and pointed out that NH$_{4}$$^{+}$ is the key intermediate state in the oxidation of nitrogen in UN to N$_{2}$, being converted stepwise to N$_{2}$ through oxidants such as NO$_{3}$$^{-}$, NO$_{2}$$^{-}$ and NO. The liquid products contain UO$_{2}$$^{2+}$, NH$_{4}$$^{+}$ and NO$_{2}$$^{-}$, with no solid residue \cite{BradleySears1970}. Infrared spectroscopy on the gaseous products of the reaction of UN powder with 3--16 M HNO$_{3}$ showed that N$_{2}$O arises mainly from the oxidation of UN, NO$_{2}$ mainly from the reduction of HNO$_{3}$, and that the amount of NO released depends on the atmosphere and acid concentration \cite{Kulyukhin2015}.

It is worth emphasising that UN is fairly inert in most non-oxidising acid, base and salt solutions. Systematic tests showed that UN does not react in water at 90 $^{\circ}$C, 3--12 M HCl, 1 M H$_{2}$SO$_{4}$, 1 M NaOH, 1 M NaNO$_{3}$ or 5 M NH$_{4}$NO$_{3}$, and reacts only in 1--2.5 M Al(NO$_{3}$)$_{3}$, in which hydrolysis lowers the pH to 2 or below, slowly at 1 M but rapidly at 2.5 M to give a yellow solution \cite{Ferris1968}. The dissolution study in NaHCO$_{3}$ solution likewise showed that U(VI) is released from UN extremely slowly, below 0.02 mM within three days, further confirming the inertness of UN in non-oxidising salt solutions \cite{ElJamal2023}. This means that wet dissolution of UN is essentially a process dominated by oxidising acids, namely nitric acid: ordinary acids, bases and salts cannot dissolve UN effectively, which has important implications for the choice of reprocessing route and for $^{15}$N recovery.

\subsection{Water Radiolysis Product H$_{2}$O$_{2}$}\label{sec:5.3}

In a strong radiation field, water is radiolytically decomposed to produce strongly oxidising species such as H$_{2}$O$_{2}$ and OH*, which can oxidise sparingly soluble U(IV) to readily soluble U(VI). This is a key driving force for matrix dissolution of the fuel under geological disposal or accident scenarios. Using XRR, the corrosion rates of nanocrystalline films of UO$_{2}$, UN and U$_{2}$N$_{3}$ in 0.1 M H$_{2}$O$_{2}$ were compared, obtaining 0.083(3), 0.020(4) and 0.47(8) \AA/s (i.e. 0.033, 0.010 and 0.19 mg cm$^{-2}$ h$^{-1}$) \cite{Bright2019}.

\begin{figure}[t!]
\centering
\includegraphics[width=0.85\textwidth,height=0.5\textheight,keepaspectratio]{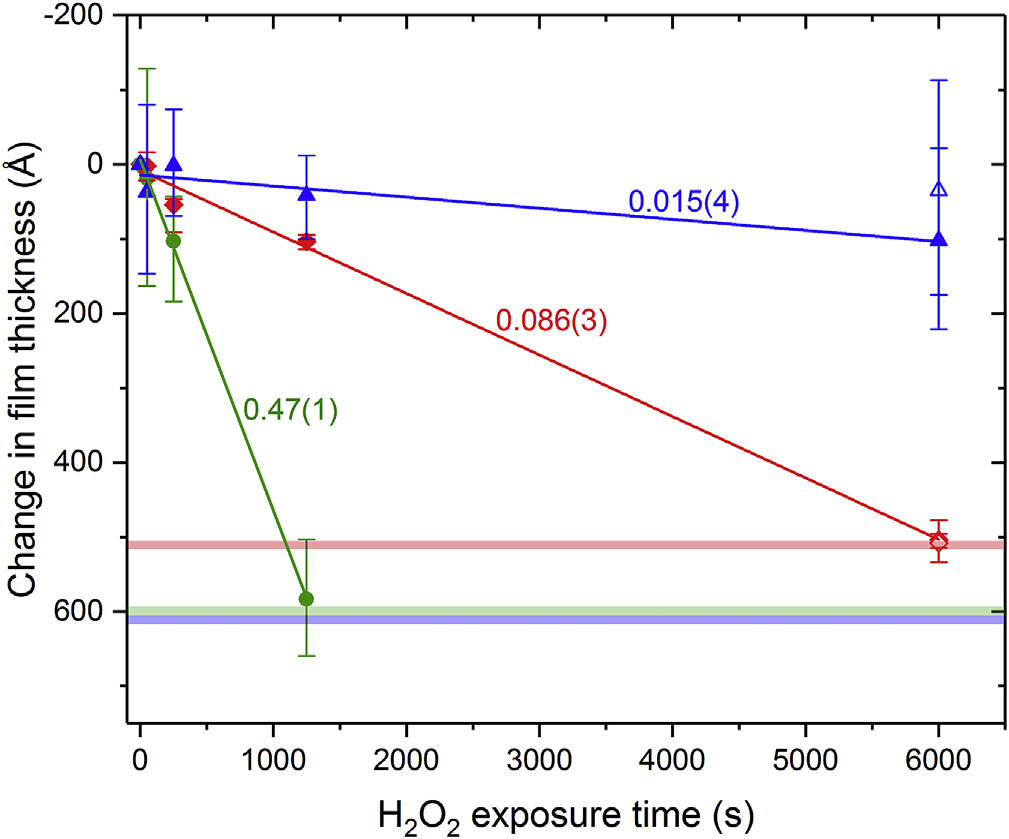}
\caption{Evolution of the total XRR thickness of UO$_{2}$, UN and U$_{2}$N$_{3}$ films in 0.1 M H$_{2}$O$_{2}$ as a function of exposure time: solid points are single exposures, open points are the cumulative time after four exposures, and the slope of the linear fit gives the corrosion rate, slowest for UN and fastest for U$_{2}$N$_{3}$ \cite{Bright2019}.}\label{fig:29}
\end{figure}

This result is unexpected: UN corrodes more slowly than UO$_{2}$ in H$_{2}$O$_{2}$, contrary to the literature conclusion that UN corrodes faster than UO$_{2}$ in pure water. This was attributed to the fact that the thickness of the stable UO$_{2}$ oxide layer on the UN surface remains essentially unchanged during H$_{2}$O$_{2}$ exposure, implying that the oxidation of UN to UO$_{2}$$^{2+}$ involves a rate-limiting step unique to the UO$_{2}$/U$_{2}$N$_{3}$ system. U$_{2}$N$_{3}$, in contrast, corrodes fastest and does so uniformly throughout, as illustrated in Fig.~\ref{fig:29}.

\begin{figure}[t!]
\centering
\includegraphics[width=0.85\textwidth,height=0.6\textheight,keepaspectratio]{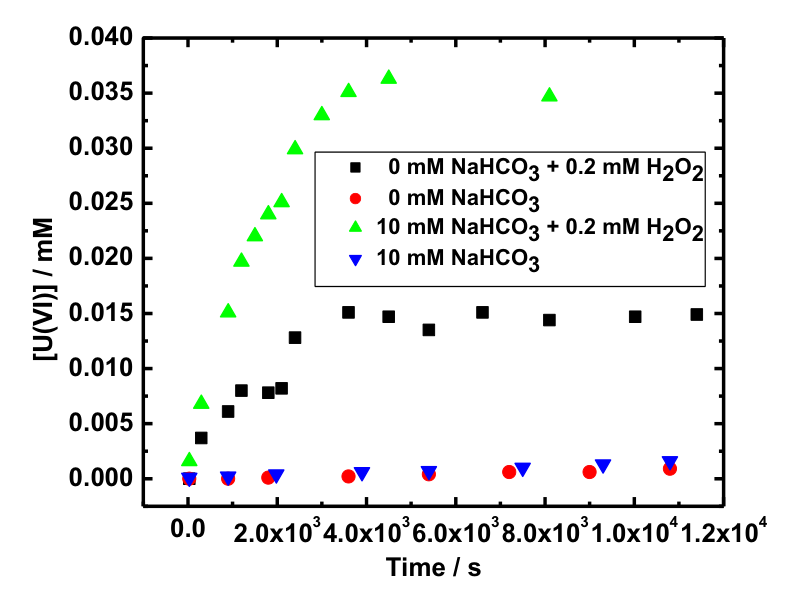}
\caption{Change in dissolved U(VI) concentration with time for UN powder in pure water and 10 mM NaHCO$_{3}$ solution, with and without 0.2 mM H$_{2}$O$_{2}$ \cite{ElJamal2023}.}\label{fig:30}
\end{figure}

Spectrophotometry was further used to quantify the hydrolysis and H$_{2}$O$_{2}$ oxidative dissolution of UN powder in aqueous solution \cite{ElJamal2023}. In pure water and 10 mM NaHCO$_{3}$ the U(VI) concentration increases approximately linearly, with faster dissolution in the presence of HCO$_{3}$$^{-}$, as illustrated in Fig.~\ref{fig:27}. H$_{2}$O$_{2}$ markedly accelerates uranium dissolution, and HCO$_{3}$$^{-}$ promotes it further, as illustrated in Fig.~\ref{fig:30}. Although UN is highly reactive toward H$_{2}$O$_{2}$ (second only to UO$_{2.0}$), its dissolution yield (dissolved uranium / consumed H$_{2}$O$_{2}$) is the lowest among all the fuels compared (UO$_{2}$, UC, U$_{3}$Si$_{2}$) and decreases with increasing initial H$_{2}$O$_{2}$ concentration. The low dissolution yield was attributed to the catalytic decomposition of H$_{2}$O$_{2}$ by the UO$_{2}$ oxide layer that forms on the UN surface. Overall, although UN is not inert under radiolytic oxidation conditions, its low dissolution yield and the self-limiting protection provided by the catalytic decomposition of H$_{2}$O$_{2}$ at the surface passive layer stand in sharp contrast to its high reactivity in pure water.

\subsection{Neutral Salt Solutions}\label{sec:5.4}

Electrochemical testing provides a quantitative criterion for the corrosion resistance of uranium nitrides from both thermodynamic and kinetic standpoints. Electrochemical methods were used to study the corrosion of a pulsed-laser-nitrided modified layer (UN) in NaCl solution: nitrogen doping raises the corrosion potential and markedly reduces the corrosion current density, and vacuum thermal oxidation further improves the corrosion resistance \cite{Zhong2020}. Electrochemical tests on laser-nitrided layers of different nitrogen contents (UN$_{0}$, UN$_{0.35}$, UN$_{0.75}$, UN$_{1.08}$) in neutral chloride solution showed that, relative to metallic uranium (UN$_{0}$), the nitride layers have a higher equilibrium corrosion potential and a lower corrosion current density, with UN$_{0.35}$ being the best \cite{Chen2019}. SEM showed severe corrosion of metallic uranium, no obvious corrosion of UN$_{0.35,0.75}$, and widening of surface cracks in UN$_{1.08}$ caused by excess nitrogen \cite{Chen2019}. These results show that moderate nitriding markedly improves the corrosion resistance of uranium in neutral salt solutions, but that an excessively high nitrogen content instead weakens the protection by introducing cracks and stress. This forms an interesting complement, at the level of surface integrity, to the rule that nitrogen-rich phases are more corrosion resistant in steam or water-vapour corrosion, described in Section~\ref{sec:4.6}.

\subsection{Summary}\label{sec:5.5}

Hydrolysis in liquid water and steam hydrolysis in Section~\ref{sec:4} are essentially the same type of reaction. The solid products are both UO$_{2}$ and U$_{2}$N$_{3}$. Nitrogen is released as NH$_{3}$ or retained in the solid phase. The surface develops an epitaxial sandwich layering, UN/U$_{2}$N$_{3}$/UO$_{2}$. Both show the temperature sequence of passivation at low temperatures and disintegration at high temperatures. The key difference between the two lies in the critical temperature. Hydrolysis begins in liquid water at about 453 K for powders, 473 K for pellets and 503 K for single crystals. These values are markedly lower than the corresponding temperatures in steam, about 523 to 613 K for powders and 696 to 898 K for pellets, as described in Section~\ref{sec:4}, owing to the higher water activity and stronger disruption of the epitaxial protective layer in water. In addition, in liquid water the nitrogen enters the liquid phase as dissolved NH$_{3}$ together with a small amount of dissolved U(VI), whereas in steam the nitrogen is released as gaseous NH$_{3}$ and H$_{2}$.

Among the aqueous media, oxidising acids such as nitric acid are effective for dissolving UN, forming uranyl and nitrogen-oxide gases, Eq.~\eqref{for:6}, whereas HCl, H$_{2}$SO$_{4}$, NaOH and neutral salt solutions are essentially inert. Although the water radiolysis product H$_{2}$O$_{2}$ markedly accelerates uranium dissolution, the dissolution yield of UN is the lowest among the candidate fuels, exhibiting self-limiting protection. Nitride-modified layers show excellent corrosion resistance in neutral salt solutions by raising the corrosion potential and lowering the corrosion current density. Together, these conclusions support the engineering judgement stated in Section~\ref{sec:1}: the core obstacle to UN as a fuel for water-cooled reactors lies in its hydrolysis in high-temperature water and steam, whereas as a protective layer for metallic uranium its low-temperature passivation and resistance to salt corrosion are its principal value.

\section{Corrosion in Hydrogen Atmospheres}\label{sec:6}

Corrosion in hydrogen atmospheres involves two interrelated yet mechanistically distinct aspects. The first is the solubility of hydrogen in UN fuel and the fuel's compatibility with it, which determine how the fuel behaves when hydrogen serves as a coolant or cladding atmosphere. The second is the ability of nitride-modified layers on metallic uranium surfaces to resist hydrogen corrosion, the key performance criterion for nitride layers as protective coatings. In addition, hydrogen is one of the products of steam hydrolysis, and the influence of hydrogen present in reducing steam on hydrolysis is discussed together with these aspects.

\subsection{Hydrogen Behaviour of Pellets}\label{sec:6.1}

Using equilibrium vacuum fusion analysis, Speidel and Keller measured a hydrogen solubility below 0.5 ppm in high-density (96\% TD) UN at 773 and 1073 K. The dense samples showed no visible effect and no change in microstructure when cycled over the temperature range in which metallic uranium hydrides. With the micro-Sieverts method, the solubility of porous sintered UN pellets (74\% TD) was measured to be about 9--20 ppm at 573--1073 K, decreasing with increasing temperature \cite{Keller1961,Keller1961b,Speidel1963}. Notably, samples containing free uranium absorbed hydrogen almost completely and were converted to powder within 30 min at 553 K under 1 atm of hydrogen \cite{Speidel1963}.

Hydrogen is not only a corrosive medium but also one of the products of steam hydrolysis, described in Section~\ref{sec:4}. The influence of reducing steam (Ar + 31.7\% H$_{2}$O + 100 ppm H$_{2}$) on the oxidation onset temperature and rate of UN pellets was studied systematically \cite{Sooby2022}. For high-density samples, adding 100 ppm H$_{2}$ had no appreciable effect on the oxidation onset temperature during heating, similar to the behaviour in pure steam, whereas low-density samples benefited from the reducing atmosphere: the oxidation kinetics were markedly suppressed and XRD indicated a lower degree of oxidation under reducing steam. This shows that trace hydrogen has a limited influence on the steam hydrolysis of dense UN but can slow the reaction of porous samples. Consistent with this, in the study of UN hydrolysis, an N$_{2}$ carrier gas raises the NH$_{3}$ yield and suppresses the dissolution of nitrogen into the solid phase, suggesting that inert or reducing components in the atmosphere can influence the hydrolysis pathway \cite{Sugihara1969}.

\subsection{Hydrogen-Corrosion Protection by Nitride-Modified Layers on Uranium Surfaces}\label{sec:6.2}

\begin{figure}[t!]
\centering
\includegraphics[width=0.85\textwidth,height=0.5\textheight,keepaspectratio]{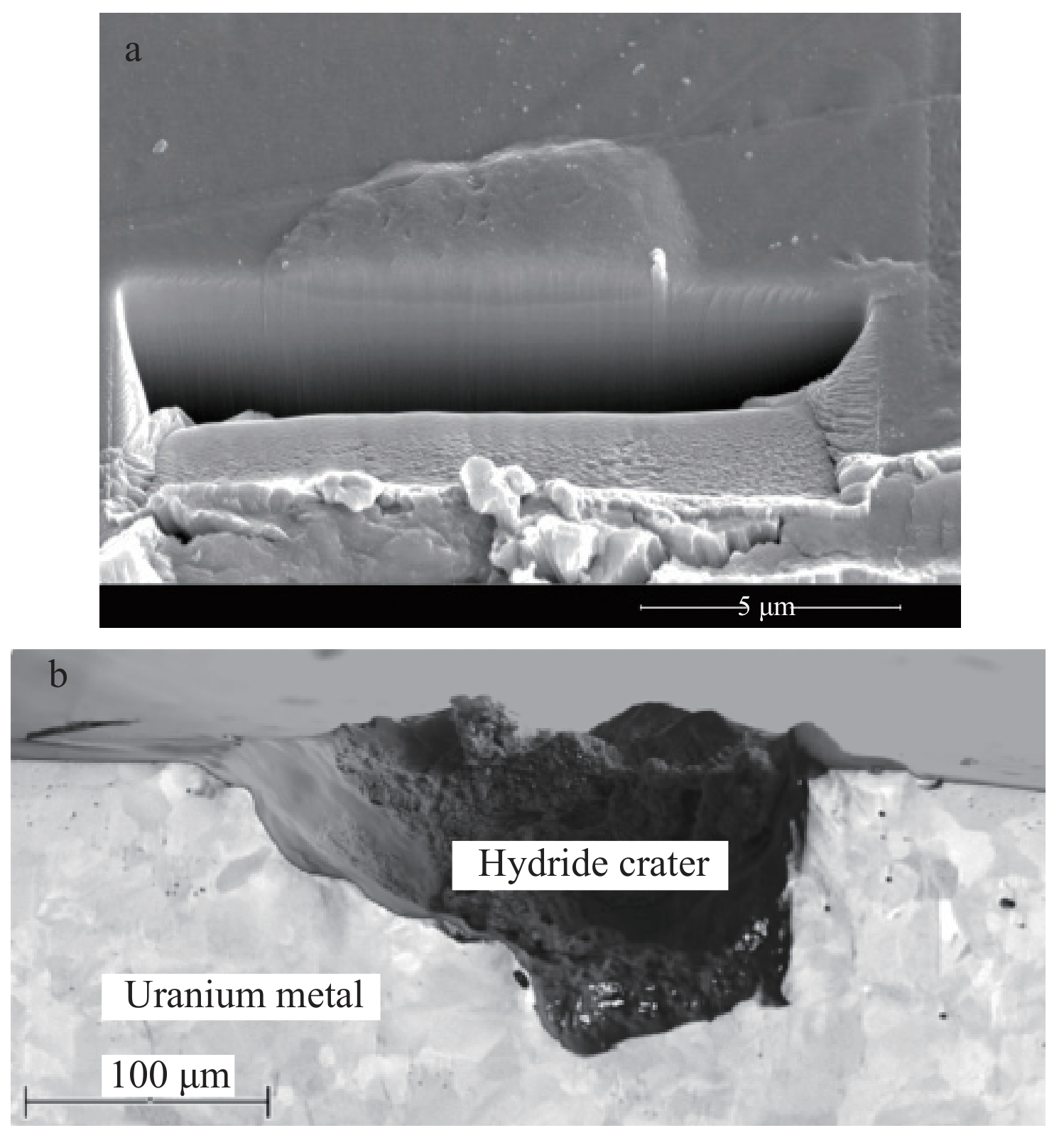}
\caption{SEM morphology of (a) Type 1 and (b) Type 2 nucleation sites.}\label{fig:31}
\end{figure}

Metallic uranium reacts with hydrogen to form powdery UH$_{3}$, a serious failure mode during its storage and service. Wang pointed out that the uranium hydriding reaction (2U + 3H$_{2}$ $\rightarrow$ 2UH$_{3}$) is exothermic with a low barrier at room temperature and proceeds through four stages: an incubation period, nucleation and growth of hydrogen corrosion pits, bulk reaction, and complete conversion. Hydrogen corrosion pits fall into two categories: Type 1 pits nucleate at high density but cease to grow once formed, whereas Type 2 pits nucleate at low density but grow rapidly into relatively deep corrosion pits, as illustrated in Fig.~\ref{fig:31}. The main hazard of hydrogen corrosion arises from the Type 2 pits \cite{Wang2024}. Whether constructing a nitride layer on the uranium surface can suppress hydrogen corrosion is the key to evaluating the protective performance of nitride-modified layers.

\begin{figure}[t!]
\centering
\includegraphics[width=0.85\textwidth,height=0.45\textheight,keepaspectratio]{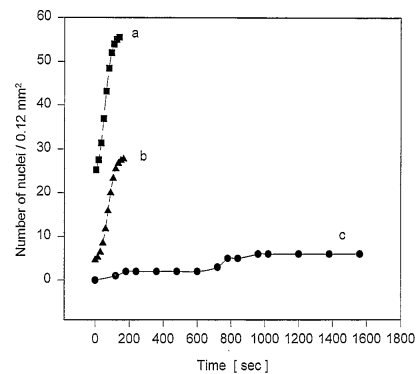}
\caption{Number of hydride nucleation sites as a function of time in hydrogen for (a) untreated uranium, (b) nitrogen-ion-implanted and (c) plasma-nitrided samples \cite{Raveh1996}.}\label{fig:32}
\end{figure}

Using a hot-stage microscope, the hydriding of untreated uranium, nitrogen-ion-implanted and RF plasma-nitrided samples at 373 K under 1000 mbar H$_{2}$ was compared \cite{Raveh1996}. Untreated uranium developed a large number of hydride nuclei within seconds and its surface was completely covered after about 4 min, whereas the plasma-nitrided sample showed only a single nucleation site after 4 min, and nucleation remained strongly suppressed even at higher temperatures, as illustrated in Fig.~\ref{fig:32} \cite{Raveh1996}. Optical microscopy combined with image analysis established the stages of hydrogen-corrosion kinetics for a UV$_{0.2}$ alloy at 398 K under 5000 Pa H$_{2}$ \cite{Ayral1992}. The unmodified sample formed a large number of UH$_{3}$ nucleation sites (about 3$\times$10$^{5}$ cm$^{-2}$) within about 30 min, growing to 5--10 $\mu$m. After nitrogen ion implantation, the nucleation-site density at a low dose (about 3$\times$10$^{4}$ cm$^{-2}$) was reduced by an order of magnitude. At a high dose (above 10$^{17}$ ion cm$^{-2}$) the corrosion mechanism changed from nucleation and growth to a pitting type, with corrosion pits (about 200 cm$^{-2}$) appearing after an incubation period and expanding radially at a constant rate of about 4 $\mu$m/min \cite{Ayral1992}. A hot-stage microscope together with image analysis was used to quantitatively compare the hydrogen-corrosion nucleation kinetics of pure uranium and N$^{+}$-implanted samples at 373 K under 1000 mbar H$_{2}$ \cite{Arkush2002}. The nucleation rate followed a sigmoidal evolution, and both the nucleation rate and the saturation nucleation number of the implanted sample (45 keV, 6$\times$10$^{17}$ cm$^{-2}$) were significantly lower than those of the unimplanted sample \cite{Arkush2002}.

\begin{figure}[t!]
\centering
\includegraphics[width=0.95\textwidth,height=0.6\textheight,keepaspectratio]{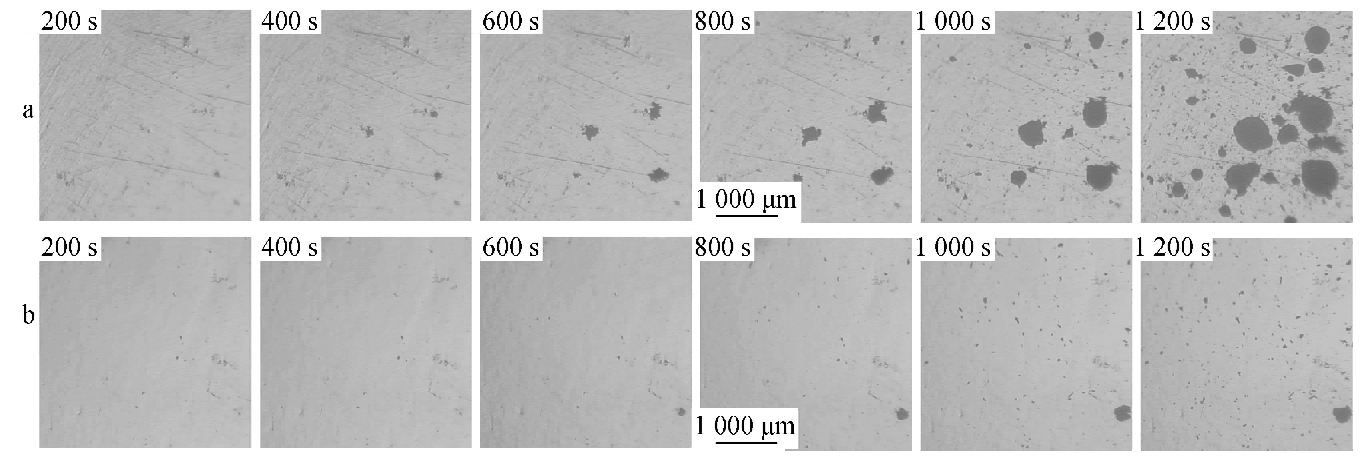}
\caption{Surface morphology during hydrogen corrosion of (a) a thin-oxide sample and (b) a nitrided sample \cite{Bin2012}.}\label{fig:33}
\end{figure}

In addition to kinetics, the structure and morphology of the nitride layer also determine its hydrogen-blocking effectiveness. A nitride layer about 250 nm thick, composed mainly of U$_{2}$N$_{3}$, was prepared on uranium surfaces by glow discharge plasma nitriding, and its structure and hydrogen-corrosion behaviour were studied by combining AES depth profiling with XRD \cite{Bin2012}. AES showed that the nitride layer consists of four sublayers: a partially oxidised surface layer, a compound layer of stable U/N ratio (U/N $\approx$ 0.65), a transition layer of gradually decreasing nitrogen content, and a diffusion layer in which nitrogen diffuses into the metallic uranium matrix. The interfaces between them are gradual and the bonding is firm. A comparison of hydrogen corrosion at 373 K under 2.15$\times$10$^{4}$ Pa H$_{2}$ showed that the thin-oxide sample developed a large number of Type 2 hydrogen corrosion pits (nucleation occurring preferentially at scratches, inclusions, pores and other defects), whereas the nitrided sample showed mainly Type 1 pits that appeared late (after about 800 s) and grew slowly, as illustrated in Fig.~\ref{fig:33} \cite{Bin2012}. Hydrides beneath an N$^{+}$-implanted layer were also observed to spread in the form of blisters and to break through the implanted layer only at surface defects, a behaviour attributed to the fact that the graded transition layer between the implanted layer and the metal does not crack: a natural oxide film cracks because its lattice mismatch with uranium exceeds 30\%, and the cracks become the main channel for hydrogen ingress, whereas the implanted layer remains continuously adherent and nucleates only at pre-existing defects \cite{Arkush2002}. This is consistent with the gradient transition layer that blocks hydrogen corrosion \cite{Bin2012}.

On the basis of the above kinetic and morphological observations, the hydrogen-blocking mechanism was attributed to two factors: the enthalpy change of the reaction between uranium nitride and hydrogen is far smaller than that for metallic uranium, and the inward stress of the dense nitride layer increases the strain energy for nucleation and growth of hydrides beneath the layer, thereby suppressing the growth of hydrogen corrosion pits \cite{Bin2012}. Notably, mainly Type 1 hydrogen corrosion pits were observed, opposite to the Type 2 pits observed in the samples of Raveh et al. \cite{Raveh1996}. This difference was attributed to the thicker nitride layer (1 $\mu$m) and shorter reaction time (about 8 min) of those samples, so that longer times were required for hydrogen to diffuse within the layer and accumulate beneath it. The hydrogen-blocking effects of the different nitriding approaches are summarised in Table~\ref{tab:14}.

\begin{table}[b!]
\centering
\caption{Summary of studies on hydrogen-corrosion protection by nitride-modified layers on uranium surfaces}\label{tab:14}
\resizebox{\textwidth}{!}{%
\begin{threeparttable}
\small
\begin{tabular}{l l l l l l l }
\toprule
Reference & Nitriding method & Phase & Layer thickness & Temperature & H$_{2}$ pressure & Kinetic/morphological features \\
\midrule
Ref.~\citenum{Ayral1992} & ion implantation & UN+U$_{2}$N$_{3}$ & $\sim$100 nm & 398 K & 5000 Pa & low dose reduces nucleation density, high dose converts to pitting, about 4 $\mu$m/min \\
Ref.~\citenum{Raveh1996} & RF plasma or ion implantation & U$_{2}$N$_{3}$ & $\sim$1 $\mu$m & 373 K & 1000 mbar & only 1 nucleation site in 4 min \\
Ref.~\citenum{Arkush2002} & ion implantation & U$_{2}$N$_{3}$+UN & $\sim$60 nm & 373 K & 1000 mbar & nucleation rate and saturation nucleation number markedly reduced, hydrides growing as blisters beneath the implanted layer \\
Ref.~\citenum{Bin2012} & glow-discharge plasma & U$_{2}$N$_{3}$ & $\sim$250 nm & 373 K & 2.15$\times$10$^{4}$ Pa & only Type 1 pits, appearing late, about 800 s \\
\bottomrule
\end{tabular}
\end{threeparttable}
}
\end{table}

\subsection{Summary}\label{sec:6.3}

The behaviour in hydrogen atmospheres can be summarised as follows. UN has a very low intrinsic hydrogen solubility and is highly compatible with hydrogen. Nitride-modified layers on metallic uranium surfaces, especially the plasma-nitrided U$_{2}$N$_{3}$ layer, markedly suppress hydride nucleation and growth by lowering the rate of hydrogen chemisorption, blocking hydrogen diffusion and reducing surface defects. They thus degrade hydrogen corrosion from a rapid, surface-covering type to a delayed pitting type, which is one of the most important protective functions of nitride layers. In steam-hydrolysis systems, hydrogen is one of the products and its trace presence (reducing steam) mainly inhibits the oxidation of porous samples. These findings together support the prospect of engineering nitride-modified layers for use in hydrogen-containing environments.

\section{Theoretical and Computational Studies}\label{sec:7}

Experimental studies (Sections~\ref{sec:3}--\ref{sec:6}) have established a macroscopic picture of the kinetics and product evolution of oxidation, hydrolysis and hydriding of uranium nitrides in oxygen, water and hydrogen. However, the initial stages (surface adsorption and dissociation, oxygen uptake at defects, and the formation and transformation of nitrogen-containing oxides) occur on atomic length scales and over femtosecond-to-second time windows that conventional experimental techniques cannot readily capture. Theoretical and computational simulations start from the electronic structure and provide quantitative, mechanistic support for these processes. This section first discusses the computational methods, then examines the interactions of uranium nitrides with oxygen, water and hydrogen in turn, organised by medium, and finally summarises the findings.

\subsection{Computational Methods}\label{sec:7.1}

To the best of our knowledge, computational studies of the corrosion of uranium nitrides can be broadly divided into four classes of methods spanning length and time scales from the electronic to the particulate. Static density functional theory (DFT) is the workhorse: it yields energies and structures for adsorption, dissociation, diffusion and phase transformations by solving the Kohn--Sham equations \cite{Hohenberg1964,Kohn1965}. The exchange-correlation functional is most often treated within the generalized gradient approximation (GGA), with the Perdew--Wang (PW91) \cite{Perdew1992} and Perdew--Burke--Ernzerhof (PBE) \cite{Perdew1996} forms being the most common, and calculations are mostly carried out with the plane-wave code VASP \cite{Kresse1996}. Because the U 5f electrons of UN are strongly correlated, most studies apply the Hubbard correction of DFT+$U$ \cite{Liechtenstein1995,Dudarev1998}. However, the adopted $U$ values are widely scattered between 1.9 and 4.0 eV, and the treatment of magnetic ordering (ferromagnetic FM, antiferromagnetic AFM, nonmagnetic NM) is likewise inconsistent. The latter has been shown to directly affect the predicted onset of surface corrosion \cite{Sikorski2021}. Spin-orbit coupling (SOC) is ignored in most studies within the scalar-relativistic approximation, and only a few include it explicitly and assess its influence \cite{Qiu2026}. Likewise, only a few works consider the van der Waals (vdW) dispersion correction \cite{Klimes2011,Bo2016,Bo2017,Yang2025a,Qiu2026}, even though it directly affects the adsorption energies of weakly bound molecular states. Ab initio molecular dynamics (AIMD) introduces temperature at the electronic-structure level and is used for hydrogen diffusion (Section~\ref{sec:7.4}) and for the lattice response under high-temperature oxidation \cite{Tang2026,Yaw2025}.

Classical molecular dynamics (MD) describes interatomic interactions with empirical potentials, such as the embedded atom method (EAM) \cite{Daw1984}, and the Lennard-Jones (LJ) potential. It is mostly implemented with the LAMMPS code \cite{Thompson2022} and can simulate larger systems over longer times. Its accuracy, however, is limited by the potential, described in Section~\ref{sec:7.2.5} \cite{Galashev2025,Galashev2025a}. Thermodynamic modelling, in turn, provides macroscopic quantities such as equilibrium solubilities \cite{Lyubimov2014}. This section is organised by corrosive medium, corresponding one-to-one with Sections~\ref{sec:3} to~\ref{sec:6}. The oxygen section, Section~\ref{sec:7.2}, has the most literature and is further subdivided by reaction progress.

\subsection{Interaction with Oxygen}\label{sec:7.2}

Oxygen is the most ubiquitous corrosive medium for uranium nitrides, corresponding to the air or oxygen oxidation of Section~\ref{sec:3}. This section is divided by reaction progress into five subsections: adsorption and dissociation, penetration and solution, the influence of grain boundaries, oxidation products and oxidation kinetics.

\subsubsection{Adsorption, Dissociation and Surface Diffusion}\label{sec:7.2.1}

The first step of the interaction of oxygen with UN surfaces is adsorption, after which O$_{2}$ dissociates into O atoms that diffuse across the surface. The adsorption energy is defined as the difference in total energy of the system before and after adsorption:

\begin{equation}\label{for:7}
E_{\mathrm{ads}} =  E(\mathrm{slab}+X)-E(\mathrm{slab}) - E_{\rm ref}(X)  \tag{7}
\end{equation}

where $X$ is the adsorbate, O, H, OH, O$_{2}$, H$_{2}$ or H$_{2}$O, $E(\mathrm{slab}+X)$ and $E(\mathrm{slab})$ are the total energies of the system after adsorption and of the clean surface, respectively, and $E_{\rm ref}(X)$ is the energy of the reference state of the adsorbate. The choice of reference state directly determines the numerical value of the adsorption energy. For an O atom, one may take the total energy of a free O atom, half the total energy of a free O molecule, or define the oxygen chemical potential from the energy difference between H$_{2}$O and H$_{2}$, i.e. $E(\mathrm{H}_2\mathrm{O})-E(\mathrm{H}_2)$, so as to avoid the overbinding error of standard DFT for the O$_{2}$ molecule \cite{Chen2020,Yang2025a,Qiu2026}. For an H atom, one may take the total energy of a free H atom or half the total energy of a free H$_2$ molecule. For OH and other molecules, the total energy of the free molecule is used. This discrepancy is the primary reason why adsorption energies from different studies cannot be directly compared, as noted below Table~\ref{tab:15}.

Dissociation and diffusion barriers are both measured by the energy difference between the initial state and the transition state, in the general form

\begin{equation}\label{for:8}
E_{\mathrm{a}} = E_{\mathrm{TS}} - E_{\mathrm{IS}} \tag{8}
\end{equation}

where $E_{\mathrm{IS}}$ is the initial state, the molecular adsorption state before dissociation, or a stable adsorption site on the surface, and $E_{\mathrm{TS}}$ is the saddle-point energy along the minimum-energy path, usually obtained by the climbing-image nudged elastic band (CI-NEB) method \cite{Henkelman2000} or by potential-energy-surface scans. During O$_{2}$ dissociation, if the dissociated state is lower in energy and no transition state exists, the dissociation is spontaneous. Surface diffusion refers to the barrier that an O atom must surmount to migrate between adjacent stable adsorption sites on the surface. Representative results are summarised in Table~\ref{tab:15}.

\begin{table}[b!]
\centering
\caption{Adsorption and Dissociation of Molecular Oxygen on UN Surfaces}\label{tab:15}
\resizebox{\textwidth}{!}{%
\begin{threeparttable}
\small
\begin{tabular}{l l l l l l }
\toprule
Reference & Surface & Adsorbate & Method & Adsorption energy (most stable site) & Dissociation \\
\midrule
Ref.~\citenum{Zhukovskii2009a} & UN(001) & O$_{2}$ & PW91 & $-$8.4 eV (dissociated configuration, O atoms at U top sites) & Spontaneous \\
Ref.~\citenum{Li2014} & UN(001) & O$_{2}$ & PW91 & Weak molecular adsorption & --- \\
Ref.~\citenum{Nie2015} & UN(001) & O$_{2}$ & PW91 & $-$8.496 eV (hollow site) & Spontaneous \\
Ref.~\citenum{Zergoug2015} & UN(001) & O$_{2}$ & PBE & --- & Spontaneous \\
Ref.~\citenum{Chen2020} & UN(001) & O$_{2}$ & PBE+$U$(2.5 eV) & $-$8.11 eV (dissociated configuration, O atoms at hollow sites) & Spontaneous \\
Ref.~\citenum{Liu2023a} & UN(001) & O$_{2}$ & PBE+$U$(2.0 eV) & $-$9.26 eV (parallel at top site) & Spontaneous \\
Ref.~\citenum{Yang2025a} & UN(001) & O$_2$ & PBE & $-$8.65 eV (hollow site) & Spontaneous \\
Ref.~\citenum{Zhang2026} & UN(100)/(110)/(111) & O$_{2}$ & PBE+$U$(4.0 eV) & \makecell[l]{$-$4.05 eV ((100), hollow site)\\$-$4.81 eV ((110), U-U bridge site)\\$-$5.03 eV ((111), hollow site)} & Partially dissociation \\
\bottomrule
\end{tabular}
\begin{tablenotes}
\item[] Note: the signs of the adsorption energies follow the convention of Eq.~\eqref{for:7}. The reference states and functionals of the adsorption energies differ between studies, described in Section~\ref{sec:7.1}, so the tabulated values should be compared only in order of magnitude and should not be subtracted directly.
\end{tablenotes}
\end{threeparttable}
}
\end{table}

\begin{figure}[t!]
\centering
\includegraphics[width=0.85\textwidth,height=0.6\textheight,keepaspectratio]{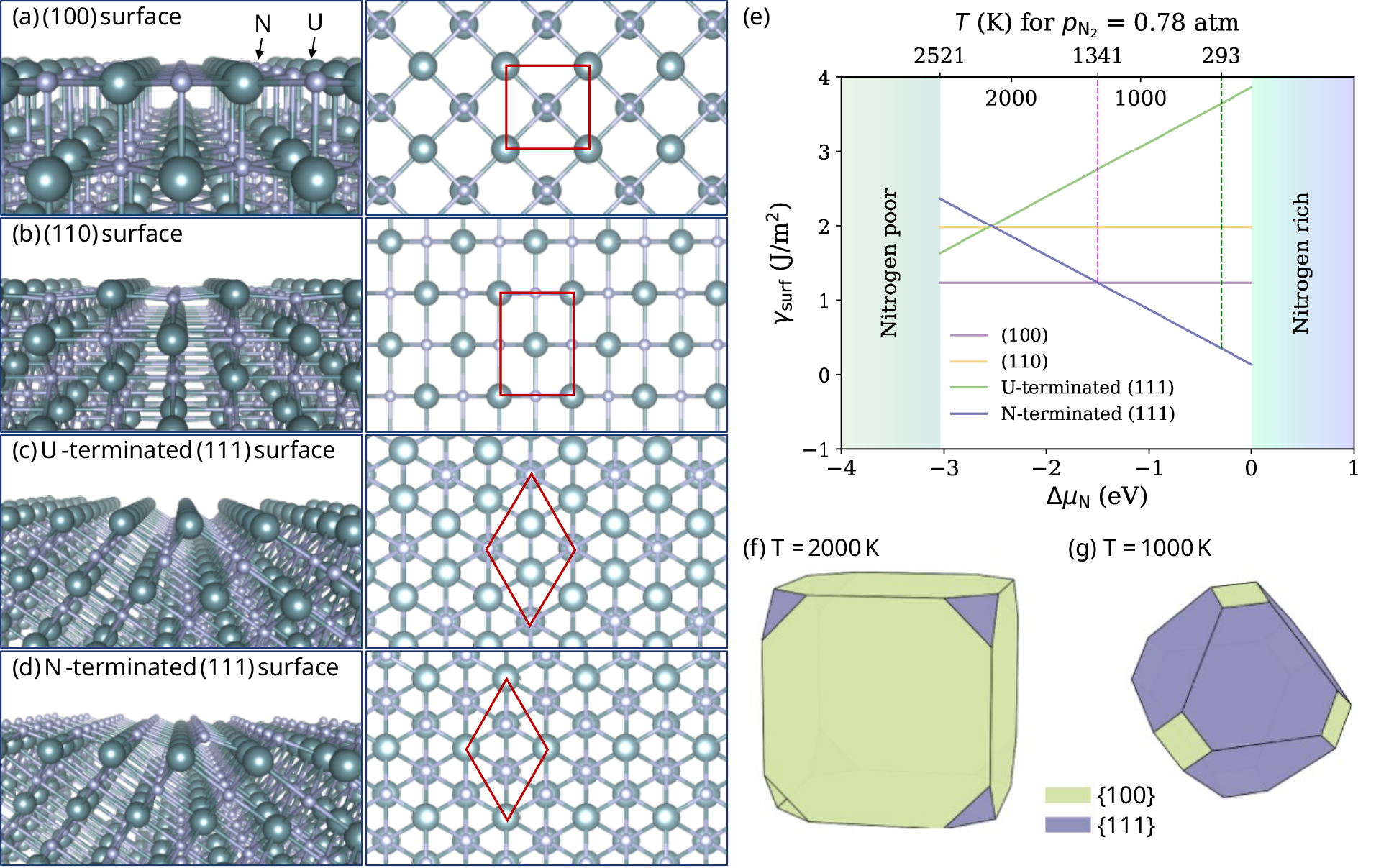}
\caption{Atomic structures and surface energies of the low-index faces of UN: (a) (100), (b) (110), (c) U-terminated (111) and (d) N-terminated (111) surface models, and (e) surface free energy as a function of the nitrogen chemical potential, upper axis: temperature at 0.78 atm nitrogen partial pressure, and (f) and (g) equilibrium crystal morphologies at 2000 K and 1000 K \cite{Qiu2026}.}\label{fig:34}
\end{figure}

Before discussing O$_{2}$ adsorption, the exposed crystal faces of UN must first be clarified. UN adopts the rock-salt structure, stacking along the [100] and [110] directions in a -UN-UN- sequence. Cleavage then yields two equivalent stoichiometric surfaces, the (100) and (110) faces. The (111) direction, by contrast, stacks in an alternating -U-N-U-N- sequence and is polar, so cleavage gives two non-stoichiometric (111) terminations, the U- and N-terminated faces, as illustrated in Fig.~\ref{fig:34} \cite{Qiu2026}. These three low-index faces dominate the XRD patterns of UN samples of every form, including powders, microspheres, pellets and thin films \cite{Qiu2026}. Surface stability varies with the nitrogen chemical potential, temperature and nitrogen partial pressure: under N-poor conditions, high temperature and low nitrogen partial pressure, the stoichiometric (100) face is most stable, whereas under N-rich conditions, low temperature and high nitrogen partial pressure, the N-terminated (111) face is more stable, with a transition at 1341 K under 0.78 atm nitrogen partial pressure. At room temperature the surface energy of the N-terminated (111) face is only 0.36 J/m$^{2}$, far below the 1.24 J/m$^{2}$ of the (100) face \cite{Qiu2026}. Correspondingly, the equilibrium morphology is a {100}-dominated cube at 2000 K and changes to a {111}-dominated octahedron at 1000 K \cite{Qiu2026}. This is consistent with the sample type. UN thin films deposited at room temperature (about 600 \AA) show a (111) preferential orientation and excellent resistance to H$_{2}$O$_{2}$ corrosion \cite{Bright2019}. Powders (about 1923 K), microspheres (about 1973 K) and pellets (1573--2073 K) synthesised at high temperature all lack the (111) preference \cite{Yaw2025,Costa2021,Xu2026}.

Table~\ref{tab:15} shows that O$_{2}$ dissociation on UN surfaces is nearly spontaneous: on the (100) face, O$_{2}$ dissociates spontaneously at the hollow or N top site, and only the U top site requires surmounting a barrier of $\sim$0.3 eV \cite{Zhukovskii2009a}. On the (110) and (111) faces it is likewise dissociative chemisorption \cite{Zhang2026}. The adsorption energy for complete dissociation is about $-$8 to $-$9 eV, relative to gas-phase O$_{2}$, whereas the $-$4 to $-$5 eV peak corresponds to a partially dissociated state in which the O--O bond is stretched into a peroxide-like O$_{2}$$^{2-}$ \cite{Zhang2026}. Dissociation depends neither on the crystal face \cite{Qiu2026,Zhang2026} nor on defects such as N or U vacancies \cite{Zergoug2015,Liu2023a}, so dissociation is not the rate-limiting step of oxidation, consistent with the experimental picture of Section~\ref{sec:3} of rapid surface passivation followed by diffusion-controlled oxidation.

\begin{table}[b!]
\centering
\caption{Adsorption, Dissociation and Surface Diffusion of Oxygen Atoms on UN (and UN$_{2}$) Surfaces}\label{tab:16}
\resizebox{\textwidth}{!}{%
\begin{threeparttable}
\small
\begin{tabular}{l l l l l l }
\toprule
Reference & Surface & Adsorbate & Method & Adsorption energy (most stable site) & Surface diffusion barrier \\
\midrule
Ref.~\citenum{Zhukovskii2009} & UN(001) & O & PW91 & $-$6.9 eV (U top site) & --- \\
Ref.~\citenum{Bocharov2013} & UN(001)/(110) & O & PW91 & \makecell[l]{$-$4.87 eV ((001) U top site)\\$-$5.21 eV ((110) U top site)} & \makecell[l]{0.36 eV ((001) path 2, higher on (110))\\\\} \\
Ref.~\citenum{Zergoug2014} & UN$_{2}$(100) & O & PBE & \makecell[l]{$-$7.795 eV (bridge site, U-term. (100))\\\\$-$6.139 (top site, N-term. (100))} & --- \\
 &  &  & PBE+$U$ & \makecell[l]{$-$7.283 eV (bridge site, U-term. (100))\\\\$-$6.257 (top site, N-term. (100))} &  \\
Ref.~\citenum{Nie2015} & UN(001) & O & PW91 & $-$7.694 eV (hollow site) & $\sim$0.5 eV \\
Ref.~\citenum{Zergoug2015} & UN(001) & O & PBE & $-$7.51 eV (bridge site) & --- \\
Ref.~\citenum{Bo2016} & UN(001) & O & PBE+$U$(1.9 eV) & -4.67 eV (hollow site) & --- \\
Ref.~\citenum{Bo2017} & UN(110) & O & PBE+$U$(1.9 eV) & -5.92 eV (N top site) & --- \\
Ref.~\citenum{Zergoug2018} & UN(001) & O & PBE & $-$7.403 eV (bridge site) & --- \\
Ref.~\citenum{Sikorski2019} & UN(001) & O & PBE+$U$(1.9 eV) & -7.48 eV (hollow site) &  \\
Ref.~\citenum{Chen2020} & UN(001) & O & PBE+$U$(2.5 eV) & $-$1.59 eV (hollow site) & 0.16 eV \\
Ref.~\citenum{Liu2023a} & UN(001) & O & PBE+$U$(2.0 eV) & $-$4.52 eV (bridge site) & --- \\
Ref.~\citenum{Yang2025a} & UN(001) & O & PBE & $-$1.92 eV (hollow site) & --- \\
Ref.~\citenum{Liu2026} & UN(001)/(110)/(111) & O & PBE+$U$(2.4 eV) & \makecell[l]{$-$5.947 eV ((001) B site)\\$-$6.518 eV ((110) B site)\\$-$2.787 eV ((111) B site)\\} & --- \\
 & UN$_2$ (100)/(110)/(111) & O & PBE & \makecell[l]{$-$4.817 eV ((001) B site)\\$-$1.284 eV ((110) T1 site)\\$-$1.101 eV ((111) B-U site)} &  \\
Ref.~\citenum{Qiu2026} & UN(100)/(111) & O & PBE+$U$(3.0 eV) & \makecell[l]{+0.68 eV (N-term. (111) U top site)\\$-$1.57 eV ((100) hollow site)} & --- \\
Ref.~\citenum{Zhang2026} & UN(100)/(110)/(111) & O & PBE+$U$(4.0 eV) & \makecell[l]{$-$6.97 eV ((100) hollow site)\\$-$8.22 eV ((110) bridge site)\\$-$5.09 eV ((111) U top site)} & --- \\
\bottomrule
\end{tabular}
\begin{tablenotes}
\item[] Note: the signs of the adsorption energies follow the convention of Eq.~\eqref{for:7}. The reference states and functionals differ between studies, described in Section~\ref{sec:7.1}, so the tabulated values should be compared only in order of magnitude and should not be subtracted directly. In particular, the (111) adsorption energy depends on the termination model. The value of $-$5.09 eV (favourable) is obtained with a stoichiometric model taking $\tfrac{1}{2}E(\mathrm{O}_2)$ as the reference \cite{Zhang2026}, whereas the value of +0.68 eV (forbidden) is obtained with a non-stoichiometric N-terminated model taking $E(\mathrm{H}_2\mathrm{O})-E(\mathrm{H}_2)$ as the reference \cite{Qiu2026}.
\end{tablenotes}
\end{threeparttable}
}
\end{table}

\begin{figure}[t!]
\centering
\includegraphics[width=0.85\textwidth,height=0.6\textheight,keepaspectratio]{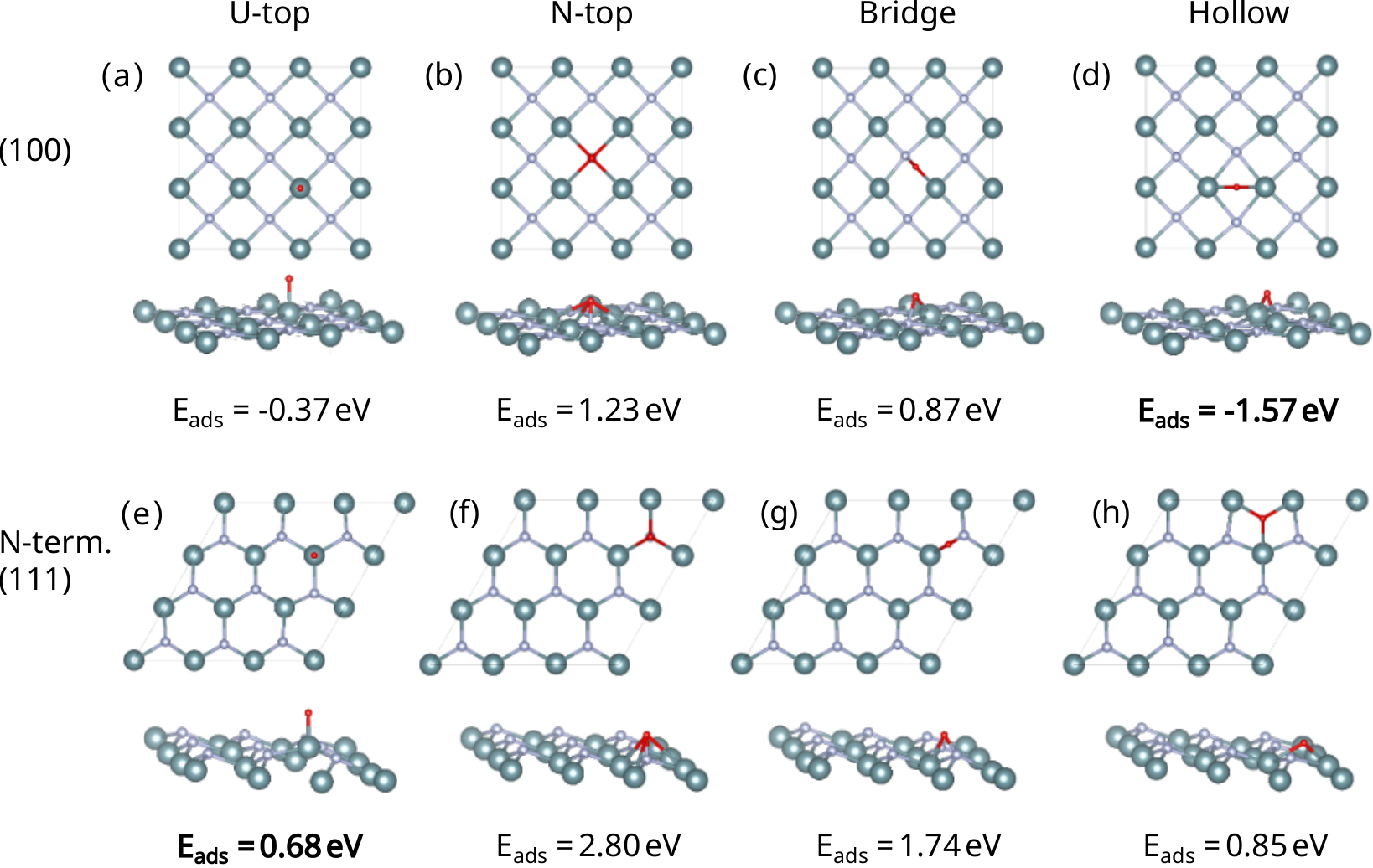}
\caption{Adsorption configurations and adsorption energies of an O atom at the high-symmetry sites of the UN (100) and N-terminated (111) surfaces: (a)--(d) the U top, N top, bridge and hollow sites of the (100) face, and (e)--(h) the corresponding sites of the N-terminated (111) face. The hollow-site adsorption on (100) is the most stable, $-$1.57 eV, whereas all adsorption energies on the (111) face are positive, most stable U top site, +0.68 eV \cite{Qiu2026}.}\label{fig:35}
\end{figure}

For O-atom adsorption on UN surfaces, Table~\ref{tab:16} shows that the dissociated O atom is strongly chemisorbed on UN(100), with the hollow site as the most stable position. On the (110) surface adsorption is even stronger, more negative adsorption energy, with the bridge site as the most stable configuration. On the N-terminated (111) surface the most stable configuration is the U top site \cite{Qiu2026,Zhang2026}, which becomes thermodynamically forbidden (adsorption energy +0.68 eV, Fig.~\ref{fig:35}) if the reference state $E(\mathrm{H}_2\mathrm{O})-E(\mathrm{H}_2)$ is adopted. The crystallographic texture can accordingly serve as a means of intrinsic oxidation-resistance design \cite{Qiu2026}. Together with the discussion of preparation conditions above, the (111) texture can be realised simply by low-temperature deposition, so exposing the (111) face through controlled processing could practically exploit its intrinsic oxidation resistance.

Data on O-atom diffusion on UN surfaces are relatively scarce. Overall, the surface diffusion barrier is very low (0.16-0.5 eV), and surface oxygen is highly mobile, providing the kinetic basis for the rapid formation of a complete surface oxygen layer \cite{Nie2015,Bocharov2013}.

Coverage has a marked effect on O adsorption. Because of the attractive lateral interactions between O atoms, O atoms tend to cluster at high local coverage, with up to four O atoms coordinating a single U atom \cite{Liu2023a}. As coverage increases, surface U atoms are progressively lifted out of the surface plane: when three O atoms coordinate one U atom, the vertical displacement of that U atom already exceeds 1 \AA, a precursor to the detachment of U atoms from the surface as oxides and the formation of uranium cavities \cite{Liu2023a}. Doping and coverage are coupled: at 1 ML oxygen coverage, Y doping induces significant surface reconstruction and promotes O penetration, which is instead detrimental to surface stability \cite{Yang2025a}. This is an exceptional case of Y doping in surface reactions. At lower coverage Y, like Zr, raises the O penetration barrier, described in Section~\ref{sec:7.2.2}, and Y is likewise disadvantageous at grain boundaries, described in Section~\ref{sec:7.2.3}.

A surface-reaction analysis combined with microkinetics gives a time and temperature picture of oxidation onset \cite{Chen2020}. The chemisorption activity of O$_{2}$ on UN surfaces is far higher than that of the other ambient gases N$_{2}$, H$_{2}$O and H$_{2}$. At room temperature the surface is mostly covered by N$_{2}$, indicating that atmospheric N$_{2}$ affords some protection to UN. Once the temperature exceeds 350 K, the surface becomes fully occupied by O within a short time ranging from several hours to 10$^{-6}$ s, and O diffusion into the subsurface layer occurs only after the surface has reached full oxygen coverage \cite{Chen2020}. This kinetically confirms the conclusion that O$_{2}$ dissociation is not rate-limiting, and that the surface oxygen coverage and subsequent diffusion govern the oxidation process.

Defects markedly alter O adsorption. An N vacancy lowers the coordination number of neighbouring U atoms and enhances O adsorption by about 0.25 eV \cite{Liu2023a}, and the N-vacancy surface was likewise confirmed as the strongest adsorption site \cite{Zergoug2015,Liu2026}. Dopant elements act in the opposite direction: Zr and Y lower the adsorption stability of O and increase surface inertness \cite{Yang2025a}, at coverages not exceeding 0.75 ML.

For the sub-stoichiometric dinitride UN$_{2}$, O adsorption is generally weaker than on UN: Using the same reference state for the various faces of UN$_{2}$ and UN, the bridge-site adsorption energy on UN$_{2}$(001), $-$4.817 eV, is weaker than that on UN(001), $-$5.947 eV, and the same holds for the (110) and (111) faces \cite{Liu2026}. Earlier calculations on UN$_{2}$(100) also confirmed the bridge site as the most stable adsorption site \cite{Zergoug2014}. The weaker O adsorption on the sub-stoichiometric dinitride is consistent with its better oxidation resistance, described in Section~\ref{sec:7.2.4}.

\subsubsection{Penetration and Solution}\label{sec:7.2.2}

After oxygen molecules dissociate and diffuse across the surface, O atoms must enter the subsurface or the bulk for oxidation to proceed. The penetration barrier is the migration barrier for an O atom to cross the surface from its stable adsorbed state into the subsurface or the bulk, still obtained as the transition state along the entry path according to Eq.~\eqref{for:8}. The diffusion barrier of O atoms in the bulk is defined in the same way. The incorporation energy describes the energy cost of an O atom occupying a lattice vacancy, usually an N vacancy:

\begin{equation}\label{for:9}
E_{\mathrm{inc}} = E(\mathrm{O@}V) - E(V) - E_{\mathrm{ref}}(\mathrm{O}) \tag{9}
\end{equation}

where $E(\mathrm{O@}V)$ is the energy of the system after O occupies the vacancy, $E(V)$ is the energy of the vacancy-containing system, and $E_{\mathrm{ref}}(\mathrm{O})$ is the energy of the oxygen reference state, described in Section~\ref{sec:7.2.1}. A negative incorporation energy means that O occupancy of the vacancy is energetically favourable. The solution energy accounts for the energy cost of creating a vacancy in a perfect crystal, that is, the vacancy formation energy $E^{f}(V)$:

\begin{equation}\label{for:10}
E_{\mathrm{sol}} = E_{\mathrm{inc}}+E^{f}(V). \tag{10}
\end{equation}

The solubility describes the maximum equilibrium solid-solution content of O in the lattice and is provided by thermodynamic modelling. Representative results are summarised in Table~\ref{tab:17}.

\begin{table}[b!]
\centering
\caption{Penetration, Incorporation and Solution of Oxygen Below the UN Surface}\label{tab:17}
\resizebox{\textwidth}{!}{%
\begin{threeparttable}
\small
\begin{tabular}{l l l l l }
\toprule
Reference & Surface/bulk & Method & Process & Key values \\
\midrule
Ref.~\citenum{Kotomin2008} & UN & PW91 & O incorporation and diffusion & \makecell[l]{incorporation energy of O into an N vacancy, $-$9.24 eV, solution energy $-$0.13 eV\\incorporation energy of O at an interstitial defect, $-$5.78 eV, diffusion barrier 2.84 eV} \\
Ref.~\citenum{Bocharov2011a} & UN (001) & PW91 & \makecell[l]{O incorporation\\} & incorporation energy of O into a surface N vacancy, $-$6.126 eV, solution energy $-$2.480 eV, incorporation energy into a subsurface N vacancy, $-$6.428 eV, solution energy $-$2.093 eV \\
Ref.~\citenum{Bocharov2013} & UN(001)/(110) & PW91 & O incorporation and penetration & \makecell[l]{incorporation energy negative on (001), $\sim$0.4 eV higher on (110)\\barrier of 0.5 eV for adsorbed O atoms penetrating into surface vacancies} \\
Ref.~\citenum{Zergoug2014} & UN$_2$ (001) & PBE(+$U$) & O incorporation into subsurface interstitials & incorporation energy $-$3.573 eV (PBE)/$-$3.618 (PBE+$U$) \\
Ref.~\citenum{Lyubimov2014} & UN & Thermodynamic modelling & O solution & solubility 0.0008--0.0092 at.\% (900--1400 K), increasing 4--5 times when carbon is present \\
Ref.~\citenum{Nie2015} & UN (001) & PW91 & O penetration from surface to subsurface & penetration barrier 2.86 eV \\
Ref.~\citenum{Jin2018} & U$_2$N$_3$ & PBE+$U$(2.51 eV) & O incorporation and diffusion & oxygen incorporation energy negative, increasing with O content, O diffusion barrier 2.87 eV, decreasing with increasing O content \\
Ref.~\citenum{Chen2020} & UN (001) & PBE+$U$(2.5 eV) & O penetration from surface to subsurface & penetration barrier 1.87 eV for N substitution or 2.36 eV for interstitials, penetration only after full O coverage \\
Ref.~\citenum{Yang2025a} & UN(001) & PBE & O penetration from surface to subsurface & penetration barrier 1.76 eV for N substitution or 2.50 eV for interstitials \\
Ref.~\citenum{Liu2026} & UN (001) & PBE+$U$(2.4 eV) & O diffusion from surface adsorption to vacancies & diffusion barrier 0.698 eV \\
 & UN$_2$ (001) & PBE & O diffusion from surface adsorption to vacancies & diffusion barrier 0.38 eV \\
\bottomrule
\end{tabular}
\end{threeparttable}
}
\end{table}

\begin{figure}[t!]
\centering
\includegraphics[width=0.85\textwidth,height=0.45\textheight,keepaspectratio]{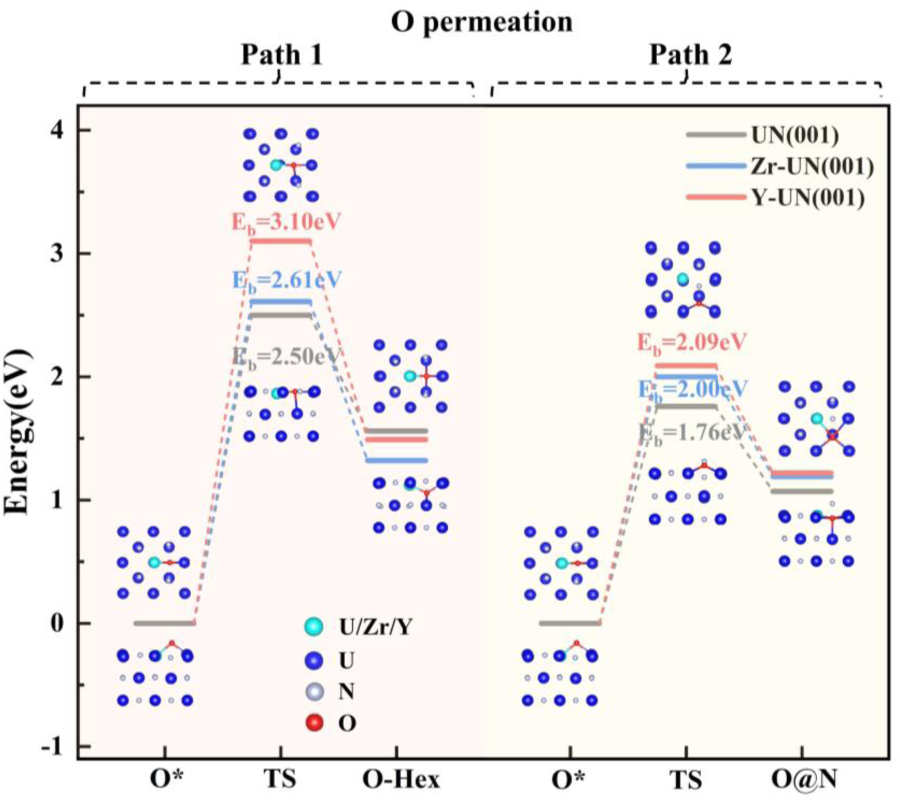}
\caption{Two paths for subsurface penetration of O atoms on the clean, Zr-doped and Y-doped UN(001) surfaces: path 1 enters a neighbouring octahedral interstitial site, and path 2 substitutes a surface N atom \cite{Yang2025a}.}\label{fig:36}
\end{figure}

For UN, oxygen entry into the bulk is facile at the surface but hindered in the interior. The surface diffusion barrier of O is only about 0.5 eV, whereas the barrier to penetration from the surface into the subsurface through the intact lattice is as high as 2.36--2.86 eV, along the interstitial path. The path substituting a surface N atom is slightly lower, from 1.76 to 1.87 eV, as illustrated in Fig.~\ref{fig:36}. Moreover, O diffusion into the subsurface layer requires the surface first to reach full oxygen coverage \cite{Nie2015,Chen2020,Yang2025a}. Zr and Y doping significantly raises the barriers of both penetration paths and suppresses O penetration into the matrix \cite{Yang2025a}. This conclusion applies to the usual low-coverage surfaces, since under 1 ML oxygen coverage the surface reconstruction induced by Y doping instead opens a channel for O penetration, described in Section~\ref{sec:7.2.1}. N vacancies, however, markedly lower the entry threshold: the incorporation energy of O into an N vacancy is $-$6.1 to $-$9.2 eV and the solution energy is $-$0.13 to $-$2.5 eV, and the diffusion barrier along the N-vacancy or O-substitutional defect path is only about 0.70 eV \cite{Kotomin2008,Bocharov2011a,Bocharov2013,Liu2026}. Real oxidation therefore does not proceed by slow penetration through the intact lattice but is dominated by defect channels such as surface and subsurface N vacancies, consistent with the experimental conclusion of Section~\ref{sec:3} of rapid surface passivation followed by diffusion-controlled oxidation along defects and interfaces. The extremely low equilibrium solubility, on the order of 0.001 to 0.01 at.\%, likewise indicates that continuous oxygen uptake relies on kinetic channels rather than thermodynamic solid solution \cite{Lyubimov2014}.

The oxidation behaviour of the nitrogen-rich phases differs from that of UN. In $\alpha$-U$_{2}$N$_{3}$ the incorporation energy of O is negative (about $-$6.26 eV, increasing as the O content rises), but the diffusion barrier of O between interstitial sites in the N layer is as high as 2.87 eV. Even when it drops with increasing O content to 1.53 eV in the U layer, it remains far above the defect path in UN \cite{Jin2018}. The $\alpha$-U$_{2}$N$_{3}$ layer can therefore block O diffusion toward the deeper uranium, possibly the atomic-scale origin of the excellent oxidation resistance of nitrogen-rich nitride layers, corresponding to U$_{2}$N$_{3}$ as the intermediate protective layer in the sandwich model of Fig.~\ref{fig:14}. For the more nitrogen-rich UN$_{2}$, the surface adsorption of O is weaker than on UN, described in Section~\ref{sec:7.2.1}, but the subsurface interstitial incorporation energy is still negative ($-$3.57 eV), and the diffusion barrier along an N vacancy is 0.38 eV, so the oxidation-resistance advantage of UN$_{2}$ resides mainly in its weaker surface adsorption rather than in hindered bulk diffusion \cite{Zergoug2014,Liu2026}.

\subsubsection{Influence of Grain Boundaries}\label{sec:7.2.3}

Grain boundaries are short-circuit paths for inward oxygen transport and also sites where dopant elements segregate and modulate corrosion resistance. The energetics of O incorporation into N vacancies and of vacancy formation was extended to the $\Sigma$ (310)[001] tilt grain boundary, defining the incorporation and solution energies of O in a pre-existing N vacancy \cite{Bocharov2013}. The results show that the O incorporation energy at the grain boundary is lower than at the surface and, even more so, than in the bulk \cite{Kotomin2008}. Grain boundaries are therefore likewise favourable entry channels for oxygen \cite{Bocharov2013}. It is worth noting that the diffusion barrier of O along grain boundaries has not yet been computed, so the quantitative description of grain boundaries as fast diffusion channels for oxygen remains incomplete.

The effect of dopant elements on grain-boundary oxidation can be gauged by the segregation energy. A negative segregation energy indicates that the atom tends to segregate to the grain boundary:

\begin{equation}\label{for:11}
E_{\mathrm{seg}}(X) = E_{\mathrm{GB}}^{X} - E_{\mathrm{bulk}}^{X} \tag{11}
\end{equation}

where $E_{\mathrm{GB}}^{X}$ and $E_{\mathrm{bulk}}^{X}$ are the system energies when X is placed at a grain-boundary site and at a bulk reference site, respectively. Calculations on Al-, Cr- or Ni-doped $\Sigma$5(210) grain boundaries showed that Al lowers the segregation energy of O and promotes O enrichment \cite{Wang2023a}. Ni resists oxidation but causes embrittlement. Cr both reduces O segregation and strengthens the cohesion of oxidised grain boundaries. A similar criterion was reached for Zr and Y. Zr segregates along the grain boundary, strengthening the relatively weak $\Sigma$5(210) boundary and delaying oxidation, whereas Y promotes O segregation along the boundary and weakens its stability \cite{Yang2025a}. Overall, the sign of a dopant's segregation energy and its dual effect on oxygen segregation and grain-boundary cohesion determine whether it can improve the grain-boundary corrosion resistance of UN, providing an atomic-scale criterion for microalloying as a route to improved UN corrosion resistance.

\subsubsection{Oxidation Products and Ternary U-N-O Phases}\label{sec:7.2.4}

U-N-O ternary compounds are the signature intermediate phases that distinguish the oxidation of uranium nitrides from ordinary metal oxidation, described in Section~\ref{sec:3}. First-principles calculations provide a theoretical explanation on three fronts. Regarding stability, oxygen lowers the nitrogen-vacancy formation energy in UN$_{2}$, and progressively substituting N with O yields a series of U-N-O ternary compounds that are energetically and mechanically stable, some of which are difficult to distinguish from UN$_{2}$ by XRD. This explains the experimental contradiction whereby XRD shows only nitrides while AES and XPS reveal nitrogen-containing oxides \cite{Wang2016}. The diagram of uranium oxidation states (U$^{6+}$--U$^{5+}$$\rightarrow$U$^{5+}$--U$^{4+}$) constructed on this basis confirms that UN$_{x}$O$_{y}$ is a narrow-gap semiconductor \cite{Wang2019}. Regarding phase design, high-temperature structure searching systematically screened the U-N-O ternary system and predicted five new ternary phases, among which $P4/nmm$-UNO combines stability, a high melting point, high thermal conductivity and good corrosion resistance, offering a candidate phase for avoiding the unfavourable $\alpha$-U$_{2}$N$_{3}$ phase in UN-UO$_{2}$ composite fuels \cite{Di2024}. Regarding defect and corrosion mechanisms, DFT+U was used to determine the most stable configuration of CaF$_{2}$-type U$_{4}$N$_{4}$O$_{4}$, with an N/O layered arrangement and a phonon spectrum free of imaginary frequencies \cite{Zhu2025}. Its elastic modulus is superior to that of UO$_{2}$ and close to that of UN$_{2}$, and the introduction of oxygen raises the nitrogen-vacancy formation energy from 0.35 eV in UN$_{2}$ to 1.94 eV, suppressing nitrogen-vacancy formation. On this basis, CI-NEB calculations further show that the surface oxygen adsorption energy of U$_{4}$N$_{4}$O$_{4}$(001) is only $-$0.62 eV, far weaker than $-$4.2 eV on UN$_{2}$ and $-$1.8 eV on UO$_{2}$, so O$_{2}$ molecules cannot adsorb stably. The in-plane migration barrier of oxygen vacancies is about 0.65 eV, and interstitial oxygen migrates by an indirect exchange mechanism that does not disrupt the nitrogen sublattice, with a barrier of about 0.84 eV. Together these reveal, from the three aspects of difficult defect formation, restricted diffusion and weak surface adsorption, the atomic-scale origin of the corrosion resistance of U-N-O ternary phases \cite{Zhu2026,Song2027}.

\subsubsection{Classical Molecular Dynamics Simulations of Oxidation}\label{sec:7.2.5}

\begin{figure}[t!]
\centering
\includegraphics[width=0.85\textwidth,height=0.6\textheight,keepaspectratio]{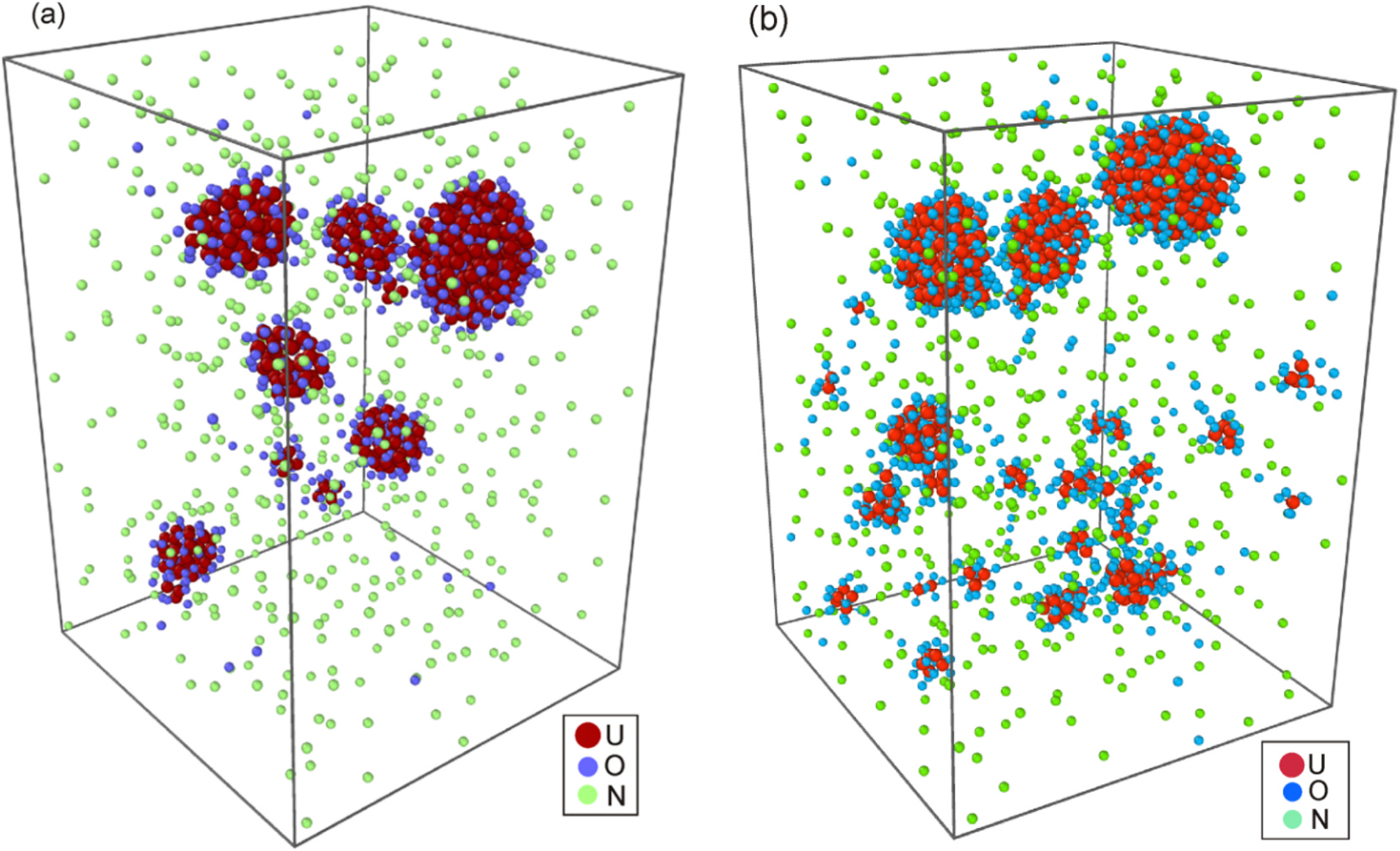}
\caption{Configurations of the U-O oxide clusters formed after oxidation of initially amorphous (a) and crystalline (b) UN particles at 923 K in an Ar-O atmosphere. The amorphous particle forms larger oxide clusters \cite{Galashev2025a}.}\label{fig:37}
\end{figure}

The DFT calculations described above are mostly zero-temperature, ideal-surface models and cannot describe larger-scale oxidation behaviour such as particle fragmentation and oxide agglomeration. Empirical potentials, combining EAM and LJ, were used in LAMMPS to simulate the oxidation of UN particles in an Ar-O atmosphere \cite{Galashev2025}. Oxidation starts at the particle surface. Amorphous particles oxidise at lower temperatures than crystalline ones and are accompanied by more severe fragmentation. The many-body U-N bonds suppress nitrogen release. At 923 K the formation of U-O bonds and the agglomeration of oxide clusters in crystalline and amorphous particles were further compared, as illustrated in Fig.~\ref{fig:37} \cite{Galashev2025a}. Such simulations extend the view from surface atoms to particles and powders, but their conclusions are limited by the accuracy of the empirical potentials, and a quantitative link with DFT remains to be established.

\subsection{Interaction with Water}\label{sec:7.3}

Water adsorption and dissociation are the initial steps of steam hydrolysis, described in Section~\ref{sec:4}, and of liquid-water corrosion, described in Section~\ref{sec:5}. Table~\ref{tab:18} summarises the adsorption energies and dissociation barriers of H$_{2}$O and OH on UN surfaces.

\begin{table}[b!]
\centering
\caption{Adsorption and Dissociation of H$_2$O and OH on UN Surfaces}\label{tab:18}
\resizebox{\textwidth}{!}{%
\begin{threeparttable}
\small
\begin{tabular}{l l l l l l }
\toprule
Reference & Surface & Adsorbate & Method & Adsorption energy (most stable site) & Dissociation barrier \\
\midrule
Ref.~\citenum{Li2014} & UN(001) & H$_{2}$O & PW91 & Weak adsorption &  \\
Ref.~\citenum{Bo2016} & UN(001) & H$_{2}$O & PBE+$U$(1.9 eV) & $-$0.88 eV (bridge site) & 0.72/0.78/0.85 eV \\
 &  & OH & PBE+$U$(1.9 eV) & $-$5.38 eV (U top site) & 1.51/1.80 eV \\
Ref.~\citenum{Bo2017} & UN(110) & H$_{2}$O & PBE+$U$(1.9 eV) & $-$0.90 eV (U-N bridge site) & about 0 eV \\
 &  & OH & PBE+$U$(1.9 eV) & $-$6.43 eV (U-U bridge site) & 1.63 eV \\
Ref.~\citenum{Chen2020} & UN(001) & H$_{2}$O & PBE+$U$(2.5 eV) & $-$0.48 eV (U top site) & 0.77 eV \\
 &  & OH & PBE+$U$(2.5 eV) & 1.39 eV (hollow site) & 1.20 eV \\
Ref.~\citenum{Liu2023a} & UN(001) & H$_{2}$O & PBE+$U$(2.0 eV) & $-$0.40 eV (U-U bridge site) & --- \\
Ref.~\citenum{Sikorski2019} & UN(100) and (110) & H$_{2}$O & PBE+$U$(1.9 eV) & --- & --- \\
Ref.~\citenum{Sikorski2021} & UN(001) & OH & DFT+$U$(2.0 eV) & -4.41 to -5.23 eV (FM, AFM, NM) & --- \\
Ref.~\citenum{Yang2025a} & UN(001) & H$_{2}$O & PBE & $-$0.96 eV (T1 site) & 0.81 eV \\
 &  & OH & PBE & $-$1.79 eV (hollow site) & 1.23 eV \\
\bottomrule
\end{tabular}
\begin{tablenotes}
\item[] Note: the reference states and functionals of the adsorption energies differ between studies, described in Section~\ref{sec:7.1}, so the tabulated values should be compared only in order of magnitude. The OH adsorption energies of Ref.~\citenum{Bo2017} are referenced to the free OH radical, whereas Ref.~\citenum{Yang2025a} used H$_{2}$O as the reference.
\end{tablenotes}
\end{threeparttable}
}
\end{table}

\begin{figure}[t!]
\centering
\includegraphics[width=0.85\textwidth,height=0.6\textheight,keepaspectratio]{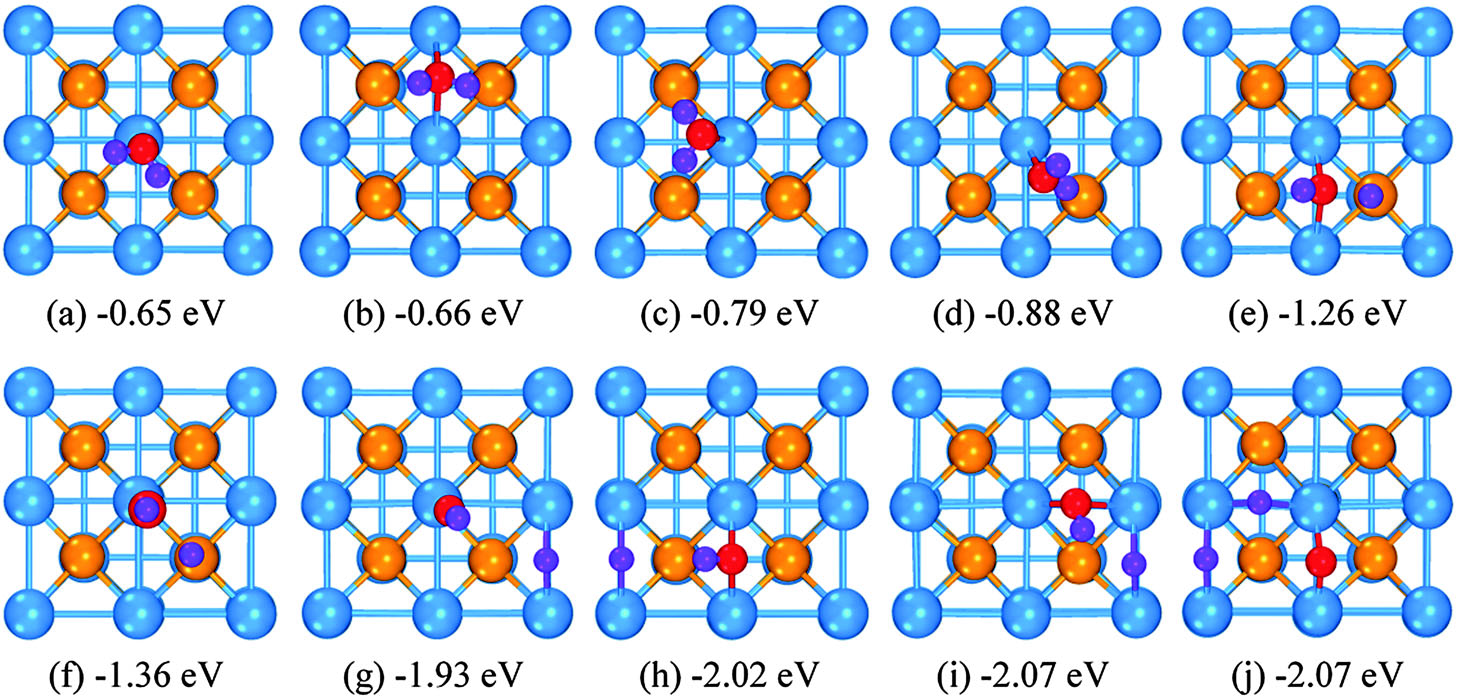}
\caption{(a)--(d) Molecular, (e)--(i) partially dissociated and (j) completely dissociated adsorption configurations of H$_2$O on the UN(001) surface, with the adsorption energies annotated in the figure \cite{Bo2016}.}\label{fig:38}
\end{figure}

From Table~\ref{tab:18}, the molecular adsorption of H$_{2}$O is weak chemisorption ($-$0.40 to $-$0.96 eV), involving U--O bonds and N--H hydrogen bonds, whereas dissociative adsorption (OH+H) is considerably more stable ($-$2.07 to $-$4.46 eV, Fig.~\ref{fig:38}), so water tends to dissociate as soon as it contacts a UN surface \cite{Bo2016,Bo2017,Chen2020,Liu2023a,Yang2025a}. The barrier of the first step of dissociation into OH+H is very low (0.72--0.85 eV on (001), nearly zero on (110)), explaining the experimental observation that UN hydrolyses readily at room temperature with NH$_{3}$ and H$_{2}$ among the products, described in Section~\ref{sec:4}. Coverage has little effect on molecular adsorption, but the stability of dissociative adsorption decreases with increasing coverage \cite{Bo2016}. The crystal face influences the dissociation barrier: the first-step dissociation barrier on the (110) face is significantly lower than on (001), and water adsorption on (110) increases the surface-bulk spacing \cite{Bo2016,Bo2017,Sikorski2019}. Doping with Zr and Y lowers the surface adsorption stability and raises the H$_{2}$O dissociation barrier (the first step increases from 0.81 eV to 1.4/1.34 eV), enhancing hydrolytic inertness \cite{Yang2025a}.

The stable surface sites of the OH groups produced by dissociation vary with the crystal face. On (001) the OH group occupies the U top site, $-$5.38 eV, referenced to the free OH radical \cite{Bo2016}, and on (110) the U bridge site, $-$6.43 eV \cite{Bo2017}. Moreover, the magnetic ordering (FM/AFM/NM) of the (100) face changes the OH adsorption energy ($-$4.41 to $-$5.23 eV) \cite{Bo2016,Bo2017,Sikorski2021}. The second-step dissociation barrier of OH$\rightarrow$O+H is higher (1.51/1.80 eV on (001), 1.63 eV on (110)), indicating that complete dehydrogenation is relatively difficult \cite{Bo2016,Bo2017}.

In addition to stepwise dissociation, various inter-adsorbate reactions also occur on the surface \cite{Chen2020}. The formation of H$_{2}$ is the net output of hydrolysis: the barrier of OH + H $\rightarrow$ O + H$_{2}$ is only 0.25 eV, and that of 2H $\rightarrow$ H$_{2}$ is 0.43 eV \cite{Chen2020}. A barrier of only 0.36 or 0.61 eV was likewise given for H* + OH* forming H$_{2}$ \cite{Bo2016}. Furthermore, the disproportionation reaction 2OH $\leftrightarrow$ H$_{2}$O + O has a barrier of about 0.71 eV, showing that surface OH species can interconvert \cite{Chen2020}. These low-barrier inter-adsorbate reactions make NH$_{3}$ and H$_{2}$ the dominant hydrolysis products, with OH existing only as an intermediate state, consistent with the experiments of Section~\ref{sec:4}.

After complete dissociation of water molecules, O and H can adsorb on the surface, diffuse across it, and penetrate and dissolve into the subsurface. The adsorption, diffusion, penetration and solution of O have been described in Section~\ref{sec:7.2.2}. Studies of H are discussed in Section~\ref{sec:7.4}.

\subsection{Interaction with Hydrogen}\label{sec:7.4}

Hydrogen is both a hydrogen-corrosion medium and a hydrolysis product, described in Section~\ref{sec:6}. The reaction of metallic uranium with hydrogen to form the hydride is a serious failure mode in its storage \cite{Wang2024}, and whether a nitride layer can block hydrogen depends on the diffusion behaviour of hydrogen within it. This section discusses, in turn, the adsorption and dissociation of H$_{2}$, the adsorption and surface diffusion of H, and the bulk diffusion of H.

H$_{2}$ molecules barely adsorb on UN surfaces ($-$0.03 eV), and their dissociation into two H atoms requires surmounting a barrier of 0.74 eV, which is the reverse of the 0.43 eV recombination barrier of the reaction 2H* $\leftrightarrow$ H$_{2}$(g) \cite{Chen2020}. The evolution of H$_{2}$ during hydrolysis, described in Section~\ref{sec:7.3}, indicates that H tends to leave the surface in the form of H$_{2}$ \cite{Bo2016,Sikorski2019}. In a comparison across media, H$_{2}$ has the lowest reactivity \cite{Chen2020}.

The H atoms produced by dissociation are weakly chemisorbed on UN surfaces ($-$0.35 to $-$0.75 eV, Table~\ref{tab:19}), far more weakly than O, described in Section~\ref{sec:7.2.1} \cite{Bo2016,Bo2017,Chen2020,Yang2025a}. Doping with Zr and Y further weakens H adsorption (from $-$0.50 eV to $-$0.04/$-$0.15 eV) and increases surface inertness \cite{Yang2025a}. The surface diffusion barrier of H is relatively high (about 1.55 eV on UN(110) \cite{Bo2017}), in contrast to the surface diffusion of O (about 0.5 eV, see Section~\ref{sec:7.2.1}).

\begin{table}[b!]
\centering
\caption{Adsorption of H on UN Surfaces}\label{tab:19}
\resizebox{\textwidth}{!}{%
\begin{threeparttable}
\small
\begin{tabular}{l l l l l }
\toprule
Reference & Surface & Adsorbate & Method & Adsorption energy (most stable site) \\
\midrule
Ref.~\citenum{Li2014a} & UN(001) & H & revised PBE+$U$(4.0 eV) & Weak adsorption \\
Ref.~\citenum{Bo2016} & UN(001) & H & PBE+$U$(1.9 eV) & $-$0.42 eV (hollow site) \\
Ref.~\citenum{Bo2017} & UN(110) & H & PBE+$U$(1.9 eV) & $-$0.75 eV (U-U bridge site) \\
Ref.~\citenum{Chen2020} & UN(001) & H & PBE+$U$(2.5 eV) & $-$0.35 eV (bridge site) \\
Ref.~\citenum{Yang2025a} & UN(001) & H & PBE & $-$0.50 eV (hollow site) \\
\bottomrule
\end{tabular}
\begin{tablenotes}
\item[] Note: the H-atom adsorption energies are referenced to a free H atom or to $\tfrac{1}{2}$H$_{2}$. The reference states differ between studies.
\end{tablenotes}
\end{threeparttable}
}
\end{table}

The bulk diffusion of H is revealed by AIMD studies: in both nitrides H is trapped at tetrahedral interstitial sites, and diffusion requires thermally activated interstitial hopping with barriers on the order of 1 eV, namely 1.43 eV in UN (first nearest-neighbour path) and 1.23 eV in $\alpha$-U$_{2}$N$_{3}$ at low concentration (second nearest-neighbour path) \cite{Tang2026}. Barriers of this magnitude contrast sharply with the rapid hydriding of metallic uranium even at room temperature. Nitride layers can therefore delay the arrival of hydrogen at the matrix, constituting one atomic-scale basis for the hydrogen-blocking action of nitride-modified layers, complementary to the explanation in Section~\ref{sec:6} based on reaction-enthalpy differences and internal stresses.

\subsection{Summary}\label{sec:7.5}

This section has reviewed, from the electronic and atomic scale, the interactions of uranium nitrides with oxygen, water and hydrogen, in mutual agreement with the experimental picture of Sections~\ref{sec:3} to~\ref{sec:6}. For oxygen, O$_{2}$ dissociation is nearly spontaneous and O adsorbs strongly at U sites. The surface diffusion barrier is low whereas the penetration barrier through the intact surface is high, so real oxidation is dominated by defect channels such as N vacancies. Grain boundaries are the preferential path for oxygen, and the segregation energy of dopant elements determines their effect on grain-boundary oxidation, Zr being beneficial overall, whereas Y, although it suppresses surface reactions and favours oxide-layer adhesion, is detrimental at high oxygen coverage and at grain boundaries. U-N-O ternary phases can be predicted and designed. For water, the low dissociation barrier of H$_{2}$O and the ready evolution of H$_{2}$ explain the high activity of low-temperature hydrolysis. For hydrogen, the interstitial diffusion barriers of H in UN and $\alpha$-U$_{2}$N$_{3}$ are on the order of 1 eV and are dominated by trapping, which is the atomic-scale origin of the hydrogen-blocking action of nitride layers.

\section{Summary and Outlook}\label{sec:8}

This review, with oxidation and corrosion as its central theme, systematically surveys the behaviour of uranium nitrides, centred on UN and also covering U$_2$N$_3$ and UN$_{2-x}$, in corrosive media including the gas phase, steam, liquid water and aqueous solutions, and hydrogen. It spans sample forms from powders, microspheres and pellets to single crystals, thin films and nitride-modified layers, and demonstrates that electronic- and atomic-scale theory and computation are mutually consistent with the macroscopic experimental picture.

In air or oxygen, the oxidation of uranium nitrides exhibits a clear temperature sequence: in non-isothermal oxidation the weight-gain curve is generally sigmoidal and the onset temperature rises overall with sample densification. In isothermal oxidation at elevated temperatures the curve form and the activation energy vary with sample form and the data are highly scattered. Room-temperature and low-oxygen-partial-pressure oxidation is self-limiting through a thin, dense passive layer. The gaseous product of oxidation is N$_2$. Under ample oxygen supply, the final solid product of high-temperature oxidation is U$_3$O$_8$, for UN, or UO$_2$, for U$_2$N$_3$, whereas at room temperature and low oxygen partial pressure oxidation stops at UO$_2$ or U-N-O ternary compounds. The intermediate phases generally involve U$_2$N$_3$ and U-N-O ternary compounds, accompanied by pronounced nitrogen retention. On this basis, a layered structure model of the oxide scale is proposed that extends beyond the classical sandwich model, UN/U$_2$N$_3$/UO$_2$, and is composed of these U-N-O ternary compounds.

In water and steam, hydrolysis and oxidation share the U$_2$N$_3$ intermediate phase and epitaxial layering, but the low oxygen chemical potential of water dictates that the final product is UO$_2$ and that the gaseous products are mainly NH$_3$ and H$_2$, with more pronounced nitrogen retention. The activation energy of hydrolysis is overall lower than that of oxidation in air, the onset temperature rises with densification, and the critical temperature in liquid water is far lower than in steam. Hydrolysis in liquid water and in steam together exhibit a temperature sequence of passivation at low temperatures and disintegration at high temperatures. In aqueous solutions, nitric acid is an effective medium for dissolving UN. Under H$_2$O$_2$ oxidation UN exhibits a uniquely low dissolution yield and self-limiting protection. In neutral salt solutions the nitride-modified layer shows excellent corrosion resistance.

In hydrogen, UN has an intrinsically very low hydrogen solubility and is highly compatible with hydrogen. The nitride-modified layer on metallic uranium surfaces markedly suppresses the nucleation and growth of hydrides by reducing hydrogen chemisorption, blocking hydrogen diffusion and reducing surface defects, thereby reducing hydrogen corrosion from a rapid, coverage-type mode to a delayed, pitting-type mode.

Taken together, the reactions in the various corrosive media can be unified into the following picture. The oxygen and water chemical potential determines the chemical form of the final oxides and gaseous products. The U$_2$N$_3$ intermediate phase and U-N-O ternary compounds run through all media. The specific surface area, porosity and grain boundaries determine reaction onset and the mode of degradation. Defect channels such as N vacancies govern the sustained ingress of oxygen. The surface passive layer dictates long-term behaviour. Theory and computation further show that O$_2$ dissociation is nearly spontaneous, surface diffusion is facile while bulk penetration is difficult, the grain-boundary segregation energy of dopant elements can serve as a criterion for corrosion resistance, and U-N-O ternary phases can be predicted and designed. These insights together underpin the engineering judgement put forward in the Introduction: the core obstacle to using UN as a water-cooled-reactor fuel lies in high-temperature hydrolysis by water and steam, whereas as a protective layer on metallic uranium its low-temperature passivation and hydrogen-blocking performance are precisely where its value lies.

Although the above picture is already fairly complete, several key controversies remain in the study of the oxidation and corrosion of uranium nitrides.

\begin{enumerate}
\item The intermediate-phase problem. The intermediate phase of non-isothermal oxidation of UN remains unsettled: the micro-kinetics revealed by in situ XRD and the macroscopic kinetics are mutually inconsistent, and there is no consensus on whether the intermediate product is UO$_3$ or a ternary compound of UO$_{2+x}$ and $\alpha$-U$_2$(N,O)$_{3+x}$. The existence of the U$_2$N$_3$ intermediate layer during hydrolysis is likewise in doubt: early studies on powders and single crystals and FIB-SEM observations on pellets support a U$_2$N$_3$ intermediate layer, whereas in situ neutron diffraction and XRD have not detected significant amounts of U$_2$N$_3$. Notably, neutron diffraction has so far been applied only to the in situ study of hydrolysis, yet its bulk-quantification capability and sensitivity to light elements are equally applicable to oxidation. Extending in situ neutron diffraction to oxidation in air or oxygen is a key route to simultaneously resolving the intermediate-phase controversies in both oxidation and hydrolysis.
\item Isothermal kinetic form and activation energy. The form of the weight-gain curve for isothermal oxidation and hydrolysis varies with sample form, and the activation-energy data are highly scattered, with no unified rate expression yet established. In the future it will be necessary to unify the onset-temperature criterion and the degree-of-conversion interval, to perform systematic measurements under standardised sample-form and density conditions, and to establish a rate expression that couples form with mechanism.
\item Composition and location of hydrides in hydrogen corrosion. Recent studies on metallic uranium systems have directly observed UH$_3$ nanoparticles dispersed in a non-adherent corrosion layer and have proposed a coexisting UH$_3$ core-UO$_2$ shell model, providing evidence for an interface-hydride-catalysed U-H$_2$O corrosion mechanism \cite{Pu2023}. In uranium nitride and nitride-modified-layer systems, however, direct atomic-scale evidence is still lacking for the phase of the hydride, $\alpha$-UH$_3$ or $\beta$-UH$_3$, its stoichiometry and its spatial location. Clarifying the composition and location of the hydrides through isotope tracing and atomic-scale characterisation is a prerequisite for deepening our understanding of the hydrogen-blocking mechanism. Atom probe tomography (APT) can provide atomically resolved three-dimensional composition distributions of H, O and N at interfaces and grain boundaries, directly serving the localisation of intermediate phases and hydrides. Electron probe microanalysis (EPMA) can quantify micro-region composition and verify the distribution of U-N-O ternary phases and dopant elements.
\item Theoretical studies are too heavily concentrated on first-principles calculations, and the resulting theoretical predictions need to be directly connected to experiments. On the one hand, molecular beam epitaxy (MBE) can prepare single-crystal or single-orientation films with well-defined crystal planes. Combined with scanning tunnelling microscopy (STM), it enables in situ study of the initial adsorption, dissociation and nucleation of oxygen, water and hydrogen on specific crystal planes, for direct comparison with theory. On the other hand, peridynamics describes mechanical behaviour through integral equations and naturally handles discontinuous processes such as fracture and spallation, making it suitable for simulating degradation phenomena such as oxide-layer cracking, intergranular cracking and particle fragmentation \cite{Silling2000}. Phase-field methods excel at describing interface evolution and phase transformations and can upscale the interface energies and diffusion data provided by first-principles calculations to the mesoscopic or macroscopic scale, simulating oxide-layer growth, the evolution of the U$_2$N$_3$ intermediate layer and ternary-phase nucleation \cite{Chen2002}, thereby bridging atomic-scale computation with experimental macroscopic kinetics. The introduction of both is expected to complete the simulation chain from the electronic scale to the particle or engineering scale, providing a complete cross-scale framework for the quantitative prediction of the oxidation and corrosion of uranium nitrides.
\end{enumerate}

\section*{Acknowledgement}

This work was supported by the National Natural Science Foundation of China (Grant No. U2430211) and the Science Challenge Project of China (No. TZ2025009). We are grateful to Dr. Jinfan Chen, Dr. Rui Song, Dr. Zhong Long, Dr. Huoping Zhong, Dr. Xiaofang Wang, and Dr. Yongbin Zhang for their insightful discussions.

\end{document}